\documentclass[a4paper,fleqn]{cas-dc}
\ExplSyntaxOn
\cs_set:Npn \__first_footerline: {}
\ExplSyntaxOff
\usepackage[T1]{fontenc}
\usepackage{times}  

\usepackage{float}
\usepackage{tabularx}

\usepackage{threeparttable} 
\usepackage{siunitx}
\usepackage{subcaption}
\usepackage{adjustbox}
\usepackage{wrapfig}
\usepackage[
    style=numeric,
    sorting=none,
    sortcites=true,
    giveninits=true,
    maxbibnames=99,
    backend=biber
]{biblatex}
\DeclareCiteCommand{\citeblue}[\mkbibbrackets]
  {\usebibmacro{prenote}}
  {\usebibmacro{citeindex}%
   \iffieldundef{doi}
     {\printtext[bibhyperref]{\textcolor{blue}{\printfield{labelnumber}}}}
     {\href{https://doi.org/\thefield{doi}}{\textcolor{blue}{\printfield{labelnumber}}}}}
  {\multicitedelim}
  {\usebibmacro{postnote}}
  
\DeclareCiteCommand{\customcite}
  {\usebibmacro{prenote}}
  {\href{https://doi.org/\thefield{doi}}{\textcolor{blue}{(\printnames{labelname}, \printfield{year})}}}
  {\multicitedelim}
  {\usebibmacro{postnote}}

\newcommand{\blueeqref}[1]{\hyperref[#1]{\textcolor{blue}{\ref*{#1}}}}
\usepackage{xspace}
\usepackage{etoolbox}
\newcommand{\tsc}[1]{\csdef{#1}{\textsc{\lowercase{#1}}\xspace}}
\tsc{WGM} \tsc{QE} \tsc{EP} \tsc{PMS} \tsc{BEC} \tsc{DE}
\usepackage{caption}
\DeclareCaptionFont{rm}{\rmfamily}
\ExplSyntaxOn
\newcommand{\figcapwidth}[1]{\dim_set:Nn \l_fig_width_dim {#1}}
\ExplSyntaxOff
\makeatletter
\newcommand{\figstarpos}[1]{\def\@dbflt##1{\@xdblfloat{##1}[#1]}}
\newcommand{\tableinfigureorder}{\def\ftype@table{\ftype@figure}}
\makeatother

\let\printorcid\relax
\begin{document}
\let\WriteBookmarks\relax
\def\floatpagepagefraction{1}
\def\textpagefraction{.001}
\shorttitle{\normalsize \textrm{Dual-layer Bayesian Inference of Geotechnical Properties during Microtunneling: A Latent Variable Modeling Approach}}
\shortauthors{H. Peng et~al.}

\title [mode=title]{Dual-Layer Bayesian Inverse Inference of Geotechnical Properties during Microtunneling: A Latent Variable Modeling Approach}


\author[1]{Honglai Peng}
\cormark[1]

\author[2]{Rodrigo Borela}

\author[3]{Kimberlie Staheli}

\author[4]{J. David Frost}

\affiliation[1]{organization={School of Computational Science and Engineering \& School of Civil and Environmental Engineering, Georgia Institute of Technology}, 
                city={Atlanta}, 
                state={GA}, 
                country={United States}}

\affiliation[2]{organization={School of Computing Instruction, Georgia Institute of Technology}, 
                city={Atlanta}, 
                state={GA}, 
                country={United States}}

\affiliation[3]{organization={Staheli Trenchless Consultants, Inc.}, 
                state={WA}, 
                country={United States}}

\affiliation[4]{organization={School of Civil and Environmental Engineering, Georgia Institute of Technology}, 
                city={Atlanta}, 
                state={GA}, 
                country={United States}}


\begin{abstract}
Lubrication is widely used in microtunneling to reduce pipe–soil interface friction, which fundamentally alters force transfer mechanisms during tunneling. Measurements collected by microtunnel boring machines (MTBMs), such as jacking force, provide valuable information about subsurface conditions. However, reliable geotechnical-property characterization in lubricated drives remains challenging due to unobserved lubrication effects. The measured jacking force entangles the face resistance, the pipe–soil friction, and the lubrication effect, allowing different parameter combinations to reproduce similar observations and making the inverse problem ill-posed. This study develops a generalizable dual-layer Bayesian inverse inference framework that models the lubrication effect as a latent variable to characterize subsurface conditions through the inference of native soil properties in lubricated microtunneling. Two likelihood functions are formulated, one on the frictional resistance and one on the total jacking force, which together constrain the inversion and separate native soil resistance from lubrication effects. Two latent-variable strategies are proposed for the lubrication effect: non-pooling, which treats each location independently to capture localized variability, and partial pooling, which introduces shared group-level parameters to provide statistical regularization. The framework is first evaluated using synthetic data, where it recovers the known soil parameters and latent lubrication forces. Then, field evaluations on two documented microtunneling projects demonstrate stable and physically consistent inference of soil properties informed by the observations, with accurate jacking force reconstruction. This study advances subsurface characterization for lubricated microtunneling with a generalizable probabilistic framework, with potential to support construction decision-making and risk management.
\end{abstract}

\begin{highlights}
\item A generalizable dual-layer Bayesian inverse framework infers native soil properties.
\item Lubrication effects are modeled as latent variables under two pooling strategies.
\item Friction and total-force likelihoods separate soil resistance from lubrication.
\item Synthetic tests recover the known soil parameters and latent lubrication forces.
\item Two lubricated microtunneling projects show stable, observation-informed inference.
\end{highlights}


\maketitle
\section{Introduction}
\begin{table*}[!t]
\centering
{\fontfamily{ptm}\selectfont
\scriptsize
\renewcommand{\arraystretch}{1.17}
\setlength{\extrarowheight}{0.6pt}
\setlength{\tabcolsep}{2.5pt}
\fbox{%
\begin{minipage}{0.97\textwidth}

\textbf{Nomenclature}

\vspace{0.4em}

\begin{tabularx}{\textwidth}{@{}p{0.10\textwidth}X p{0.10\textwidth}X@{}}

\multicolumn{2}{@{}l}{\textit{Abbreviations}} &
\multicolumn{2}{l}{\textit{Deterministic forward model}} \\

COV & Coefficient of variation &
$F_T$ & Measured total jacking force \\

HMC & Hamiltonian Monte Carlo &
$F(\theta)$ & Soil resistance predicted by the deterministic forward model \\

LLM & Large language model &
$F_{\text{face}}$ & Total face resistance \\

LOO & Leave-one-out cross-validation &
$F_{\text{friction}}$ & Total frictional resistance along the pipe--soil interface \\

MCMC & Markov chain Monte Carlo &
$F_{\text{friction}}'$ & Observed frictional resistance, $F_T-F_{\text{face}}$ ($F_{\text{fric}}'$ in Fig.~\blueeqref{flowchart}) \\

MTBM & Microtunnel boring machine &
$F_{\text{lub}}$ & Lubrication force \\

MVN & Multivariate normal &
$f_{\text{face}}$ & Unit face resistance \\

nRMSE & Normalized root mean square error &
$f_{\text{friction}}$ & Unit skin friction resistance \\

NUTS & No-U-Turn Sampler &
$\epsilon$ & Measurement error \\

PINN & Physics-informed neural network &
$\mu_{\epsilon},\delta_{\epsilon}$ & Mean and standard deviation of the measurement error \\[0.3em]

PPC & Posterior predictive check &
\multicolumn{2}{l}{\textit{Geometry and distance variables}} \\

Q--Q & Quantile--quantile &
$X$ & Jacking distance \\

STL & Seasonal--trend decomposition using Loess &
$D_{\text{TBM}}$ & Diameter of the MTBM cutterhead \\[0.3em]

\multicolumn{2}{@{}l}{\textit{Soil parameters and initial distributions}} &
$D_p$ & Pipe diameter \\

$\theta$ & Vector of soil parameters, $[N_0,\phi,\mu,\gamma]$ &
$L_p$ & Pipe length \\[0.3em]

$\theta_{\log}$ & Log-transformed soil parameters &
\multicolumn{2}{l}{\textit{Latent lubrication and Bayesian inference}} \\

$N_0$ & Empirical face resistance factor &
$F_{\text{lub},i}$ & Lubrication force at location $i$ \\

$\phi$ & Residual friction angle of the soil &
$\beta$ & Lubrication coefficient under complete pooling \\

$\mu$ & Residual interface friction coefficient between pipe and soil &
$\nu,\sigma$ & Mean and standard deviation of the log lubrication force \\

$\gamma$ & Total unit weight of the soil &
$i$ & Index of the observation location \\

$\psi$ & Soil parameters governing frictional resistance, $\{\phi,\mu,\gamma\}$ &
$n$ & Number of observation locations \\

$\boldsymbol{\eta},\boldsymbol{\Lambda}$ & Mean vector and covariance matrix in log space &
$elpd_{\text{loo}}$ & Expected log pointwise predictive density \\

\end{tabularx}

\vspace{0.3em}
\end{minipage}
}
}
\end{table*}

Microtunneling is a trenchless construction technology that has become increasingly important in geotechnical engineering for installing pipelines beneath existing infrastructure while minimizing surface disruption, reducing environmental impact, and maintaining precise alignment. Slurry-supported microtunnel boring machines (MTBMs) provide continuous face support by maintaining slurry pressure in the excavation chamber to balance earth and groundwater pressures and limit surface settlement. Lubrication systems are commonly used in microtunneling to enhance tunneling performance by reducing pipe--soil interface friction \citeblue{french2010microtunneling}. Bentonite slurry is injected into the annular space between the pipe string and the surrounding ground as the drive advances \citeblue{wadood2025monitoring}. Field records from two drives in silty sand linked differences in skin friction to the normalized volume of bentonite injected \citeblue{o2020interpretation}. Direct shear tests on lubricated interfaces further showed that the increase in friction when jacking resumes depends on both the bentonite content and the duration of the stoppage \citeblue{mccabe2025stoppages}. Consequently, within a relatively homogeneous soil layer, changes in the measured jacking force can reflect changes in lubrication effectiveness.

During construction, MTBMs continuously record operational measurements such as jacking force, torque, and steering pressure along the drive, while site investigations provide information on soil stratigraphy and properties at discrete locations. High measurement uncertainty, noise from operational disturbances, limited data relative to the spatial variability of the ground, and the unobserved effect of lubrication on jacking force complicate the interpretation of machine records. Geotechnical site investigation data are typically multivariate, spatially sparse, and incomplete \citeblue{phoon2019managing}.

Despite these limitations, operational measurements can reveal changes in the ground between investigation locations. In horizontal directional drilling, measurements acquired during drilling have been used to identify lithology as the drill advances \citeblue{liu2026mwd}. In shield tunneling, borehole data and machine operating parameters have been combined to forecast geological profiles ahead of the tunnel face \citeblue{pan2025geology}. Bayesian methods have also been used to interpret machine data through physical models. In shield tunneling, for example, Bayesian filtering has been coupled with a physical model to forecast chamber pressure during excavation \citeblue{yin2026chamber}. In microtunneling, probabilistic observational methods have been used to forecast jacking forces \citeblue{sheil2021prediction,sheil2022prediction,yu2024bayesian,yu2024prediction}. Sequential Bayesian inference has also been applied to estimate geotechnical properties directly from machine data in unlubricated drives \citeblue{peng2026sequential,peng2025mwd}.

Inferring native soil properties from jacking forces is an ill-posed inverse problem, as different combinations of soil parameters can produce the same force response. In lubricated drives, the reduction in pipe--soil friction attributable to lubrication is unobserved. The same measured forces can therefore reflect different combinations of native soil resistance and lubrication effectiveness, compounding the nonuniqueness of the inverse problem. To address this challenge, this study proposes a generalizable dual-layer Bayesian inverse inference framework that explicitly models the lubrication effect as a latent variable and infers it jointly with the soil parameters to characterize the subsurface conditions. The contributions of this work are summarized below:
\begin{itemize}
    \item We develop a generalizable dual-layer Bayesian inverse inference framework that explicitly models the lubrication effect as a latent variable, enabling its separation from native soil resistance and advancing the characterization of subsurface conditions through the inference of native soil properties in lubricated microtunneling.

    \item We propose two latent-variable strategies for the lubrication effect: a non-pooling strategy that treats each location independently to capture localized variability, and a partial pooling strategy that introduces shared group-level parameters to provide statistical regularization.

    \item We evaluate the framework on synthetic data with known ground truth, showing that it disentangles soil resistance from lubrication effects and recovers the soil parameters and the latent lubrication forces.

    \item We validate the framework using two documented microtunneling projects with different drive configurations, demonstrating stable, physically consistent inference of soil properties informed by the observations,  with accurate jacking force reconstruction, and confirming its applicability across projects.
\end{itemize}
The remainder of this paper is organized as follows. Section \blueeqref{HBI} presents the dual-layer Bayesian inverse inference framework, including the deterministic forward model, the latent variable modeling of the lubrication effect, and the likelihood formulation. Section \blueeqref{synthetic} evaluates the framework on synthetic data. Section \blueeqref{casestudies} applies it to two lubricated microtunneling projects and compares the two pooling strategies. Section \blueeqref{discussion} discusses the findings, limitations, and future directions, and Section \blueeqref{conclusions} concludes the study. Appendix~\blueeqref{ablation} reports ablation studies on the initial distributions, the dual-layer likelihood, and the pooling strategy, and Appendix~\blueeqref{parameter_distributions} shows the inferred parameter distributions.

\section{Dual-layer Bayesian Inverse Inference}\label{HBI}
\begin{figure}[htbp]
    \centering
    \includegraphics[width=0.97\linewidth]{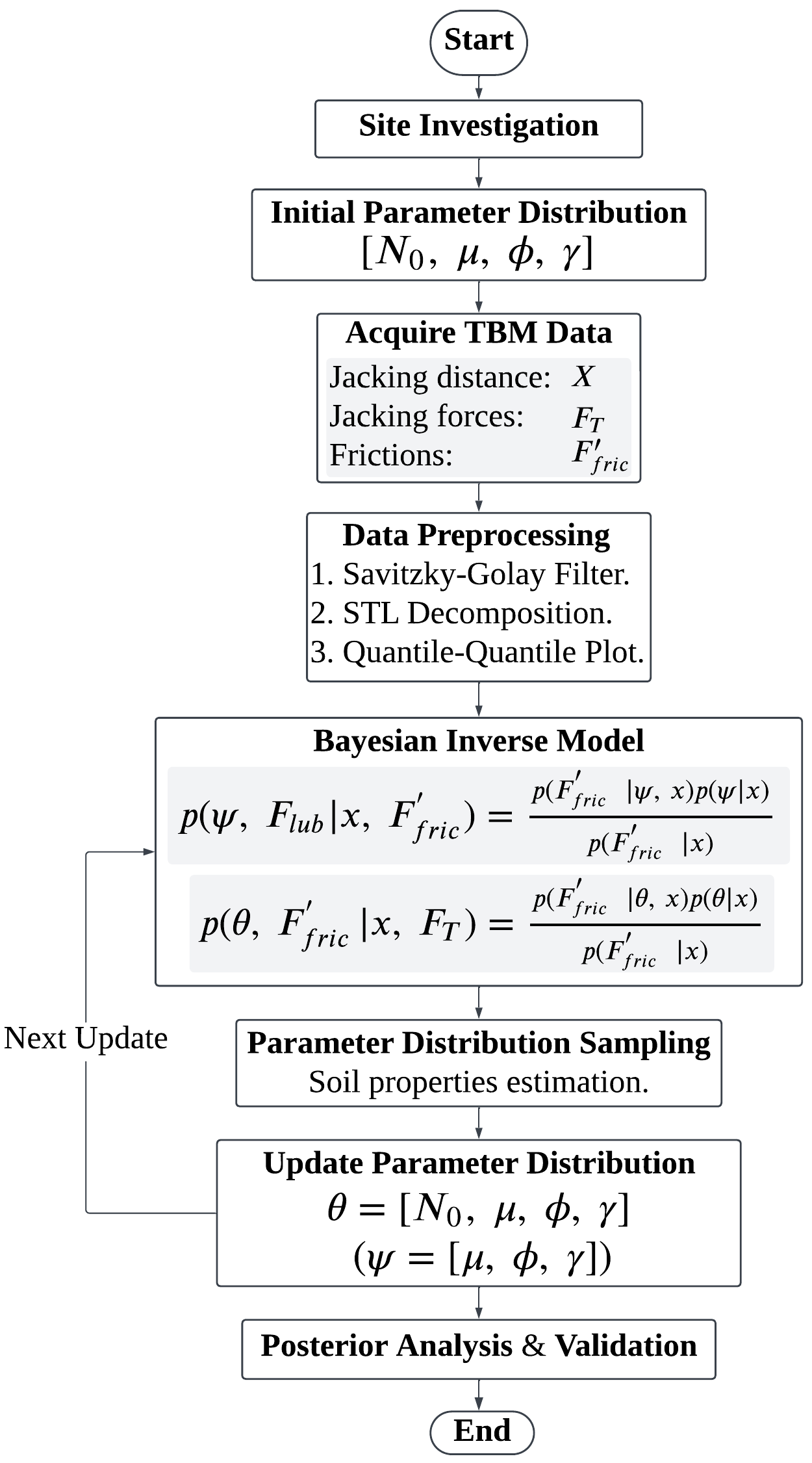}
    \caption{\normalsize \textrm{Workflow of the dual-layer Bayesian inverse inference framework.}}
    \label{flowchart}
\end{figure}

In this study, we propose a dual-layer Bayesian inverse inference framework that characterizes subsurface conditions continuously through the inference of native soil properties directly from machine data during lubricated microtunneling. The framework models the unobserved lubrication effect as a latent variable and infers it jointly with the soil parameters. Dual likelihood layers are formulated to constrain the inference: the friction layer links the latent lubrication force to the friction-related soil parameters, and the total jacking force layer further constrains the full parameter set through the total jacking force, which identifies the face resistance and enforces the complete force balance. Fig.~\blueeqref{flowchart} shows the complete workflow of the framework, which comprises construction of the initial parameter distributions, data preprocessing, Bayesian inverse modeling, the updated parameter distribution sampling, and analysis and validation of the inference results.
\begin{figure*}[h]
    \centering
    \includegraphics[width=0.97\linewidth]{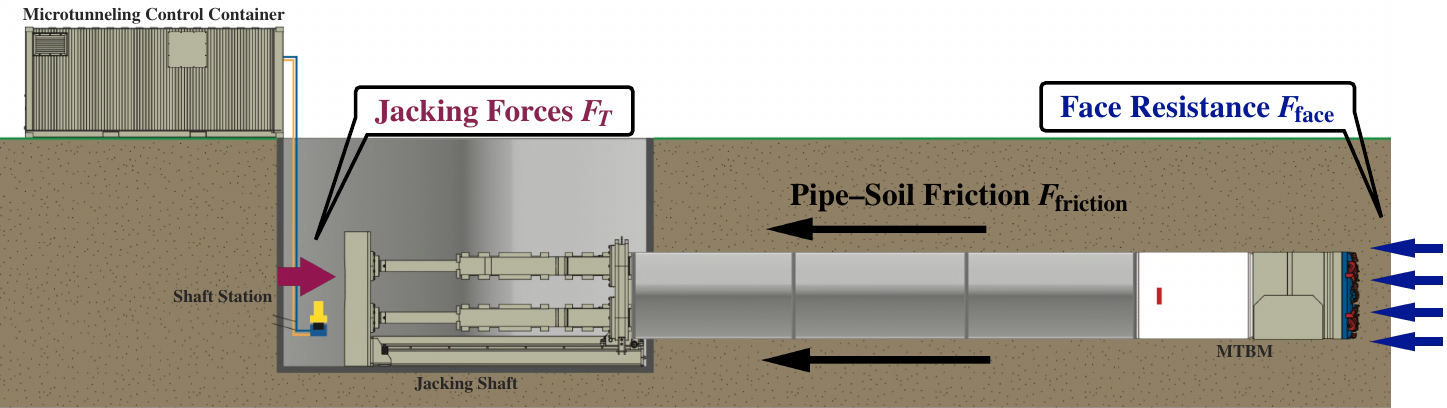}
    \caption{\normalsize \textrm{Overview of the force components in an unlubricated microtunneling drive.}}
    \label{unlubricated microtunnel overview}
\end{figure*}
\subsection{Deterministic Forward Modeling}\label{deterministic}
As illustrated in Fig.~\blueeqref{unlubricated microtunnel overview}, the soil resistance in an unlubricated drive consists of two components, the face resistance and the pipe--soil friction \citeblue{peng2026sequential}:
\begin{equation}\label{1}
F(\theta) = F_{\text{face}} + F_{\text{friction}}
\end{equation}
where $F(\theta)$ is the soil resistance predicted by the deterministic forward model from the soil parameters $\theta$, $F_{\text{face}}$ is the total face resistance acting at the MTBM head, and $F_{\text{friction}}$ is the total frictional resistance mobilized along the pipe--soil interface. 

In a lubricated drive, lubrication is applied to reduce the resistance at the pipe--soil interface, and the resulting reduction is unobserved. We propose to represent this reduction as an explicit lubrication force $F_{\text{lub}}$, and the measured total jacking force is expressed as:
\begin{equation}\label{2}
F_T = F(\theta) - F_{\text{lub}} + \epsilon
\end{equation}
where $F_T$ denotes the measured total jacking force, $F_{\text{lub}}$ represents the lubrication force, and the residual term $\epsilon$ represents the measurement errors.

The measurement errors $\epsilon$ in Eq. \blueeqref{2} are assumed to be statistically independent across observations. These errors may arise from various sources during tunneling data acquisition, including electromagnetic interference from nearby equipment, mechanical vibrations caused by adjacent construction activities, sensor sensitivity affected by temperature fluctuations, and signal transmission losses in the data logging system. The measurement errors are modeled as normally distributed with mean $\mu_{\epsilon}$ and a standard deviation $\delta_{\epsilon}$, following established practices \citeblue{beck1998updating,jaynes2003probability,box2011bayesian,o2020interpretation}.

The total face resistance force exerted at the tunnel face is defined by Eq. \blueeqref{3}, where the unit face resistance is multiplied by the cross-sectional area of the MTBM cutterhead:
\begin{equation}\label{3}
F_{\text{face}} = f_{\text{face}} \cdot \pi \left( \frac{D_{\text{TBM}}}{2} \right)^2
\end{equation}
To estimate the unit face resistance $f_{\text{face}}$, empirical formulations have been proposed by JMTA \citeblue{japan2000pipe} and Shou et al. \citeblue{shou2010frictional}, as expressed in Eq. \blueeqref{4}:
\begin{equation}\label{4}
f_{\text{face}} = 10.0 \times 1.32 \cdot \pi \cdot D_{\text{TBM}} \cdot N_0
\end{equation}
where $f_{\text{face}}$ is the unit face resistance $(\text{kN}/\text{m}^2)$, $D_{\text{TBM}}$ is the diameter of the MTBM cutterhead $(\text{m})$, and $N_0$ is an empirical coefficient reflecting soil type, with typical values of 1.0 for clayey soils, 2.5 for sandy soils, and 3.0 for gravelly soils.

The total frictional resistance along the pipe string is given by Eq. \blueeqref{5}, where the unit skin friction is multiplied by the pipe surface area:
\begin{equation}\label{5}
F_{\text{friction}} = f_{\text{friction}} \cdot \pi D_p L_p
\end{equation}
To estimate the unit skin friction resistance $f_{\text{friction}}$, the empirical expression has been proposed by Staheli \citeblue{staheli2006jacking}, as shown in Eq. \blueeqref{6}:
\begin{equation}\label{6}
f_{\text{friction}} = \mu \cdot \frac{\gamma \cdot \frac{D_p}{2} \cdot \cos \left( 45^\circ + \frac{\phi}{2} \right)}{\tan \phi}
\end{equation}
where $f_{\text{friction}}$ is the unit skin friction resistance $(\text{kN}/\text{m}^2)$, $\mu$ is the residual interface friction coefficient between the pipe and soil, $\gamma$ is the total unit weight of the soil $(\text{kN}/\text{m}^3)$, $\phi$ is the residual friction angle of the soil $(^\circ)$, $D_p$ is the pipe diameter $(\text{m})$, and $L_p$ is the pipe length $(\text{m})$.

\subsection{Data Preprocessing}
In this study, the input data are preprocessed using the pipeline developed by Peng et al. \citeblue{peng2026sequential}: the Savitzky–Golay filter suppresses high-frequency noise, Seasonal–Trend decomposition using Loess (STL) removes the trend and periodic components to extract the residuals, and Quantile–Quantile (Q–Q) plots of the residuals are used to identify and exclude outliers. This procedure ensures stable input quality for datasets that are often limited in size and prone to irregularities.

\subsection{Initial Parameters Distribution Construction}\label{prior}
In tunneling projects, field investigations (e.g., borehole tests) are conducted to characterize subsurface conditions and provide the domain knowledge to initialize the parameter distributions $P(\theta)$. Following common practice in geotechnical engineering \citeblue{li2016assessment,zheng2018embankment}, we model the parameters $\theta$ using lognormal distributions, reflecting that the parameters are strictly positive. The log-transformed parameters $\theta_{\log}$ are then jointly modeled as a multivariate normal (MVN) distribution, which captures both the uncertainty of each parameter and their mutual correlations:
\begin{equation}\label{7}
P(\theta_{\log}) = \text{MVN}(\boldsymbol{\eta}, \boldsymbol{\Lambda})
\end{equation}
where $\boldsymbol{\eta}$ and $\boldsymbol{\Lambda}$ are the mean vector and covariance matrix in log space. The vector $\theta$ contains the soil properties to be estimated in this study:
\begin{equation}\label{8}
\theta = [N_0,\ \phi,\ \mu,\ \gamma]
\end{equation}
where $N_0$ is the empirical face resistance factor, $\phi$ is the residual friction angle, $\mu$ is the residual interface friction coefficient, and $\gamma$ is the total unit weight.

\subsection{Latent Variable Modeling}\label{latent}
As discussed in Section \blueeqref{deterministic}, the lubrication force $F_{\text{lub}}$ cannot be directly observed during microtunneling, and the absence of direct measurements will introduce additional uncertainty into the inference of native soil properties. To address this limitation, we model the unobserved lubrication force $F_{\text{lub}}$ as a latent variable, which is inferred jointly with the four soil parameters $\boldsymbol{\theta} = [N_0,\ \phi,\ \mu,\ \gamma]$ defined in Eq. \blueeqref{8}. While the soil parameters have an established statistical description (Section \blueeqref{prior}), no such description exists for the lubrication force. We therefore consider three modeling strategies for $F_{\text{lub}}$: complete pooling, partial pooling, and non-pooling, each reflecting a different assumption regarding the spatial variability and dependence structure of the lubrication effect.

\begin{figure*}[h]
    \centering
\begin{subfigure}[t]{0.7\linewidth}
        \centering
        \includegraphics[width=\linewidth]{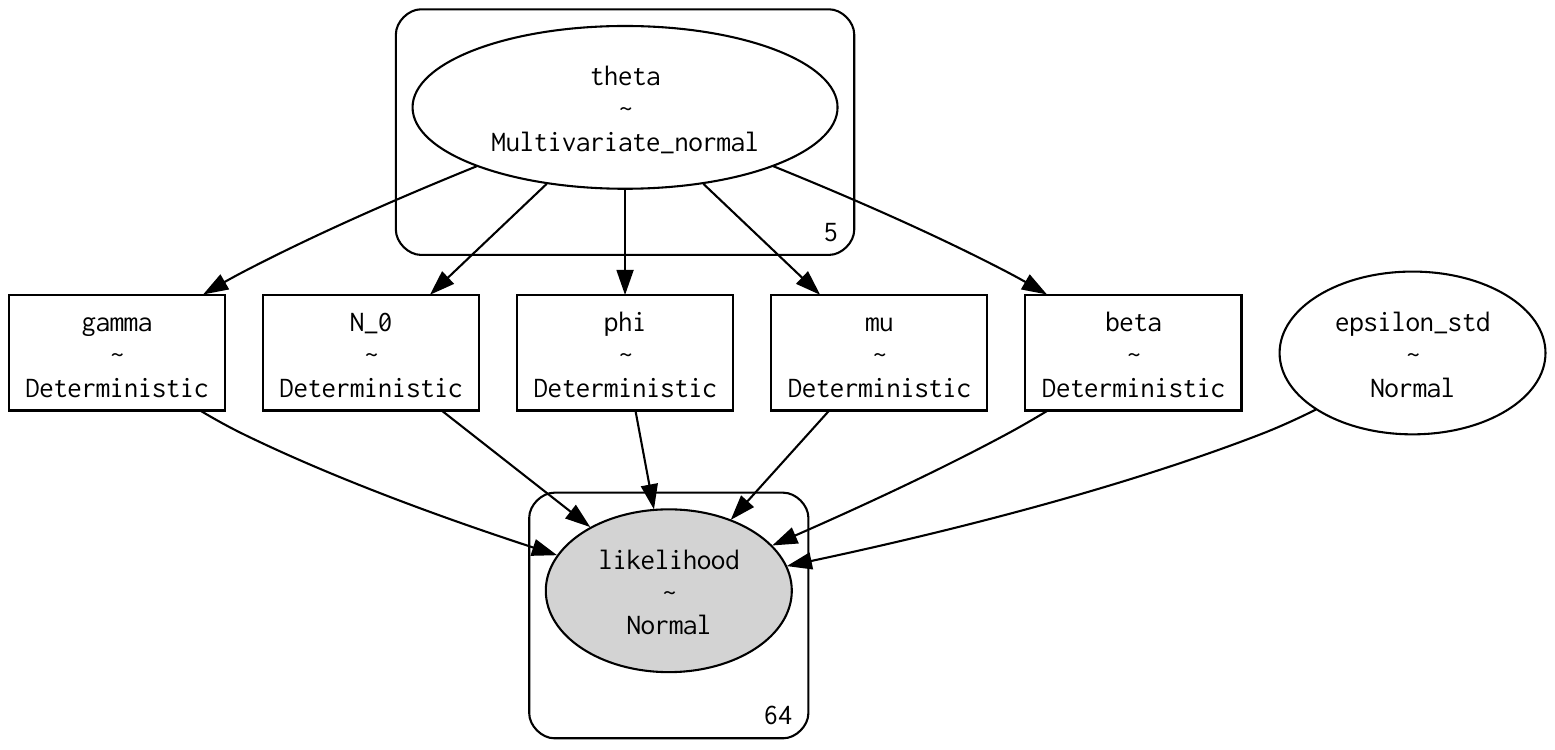}
        \phantomsubcaption
        \label{completepooling}
        {\small \textrm{(a)}}
    \end{subfigure}
    \vspace{-2em}
    \begin{subfigure}[t]{0.75\linewidth}
        \centering
        \includegraphics[width=\linewidth]{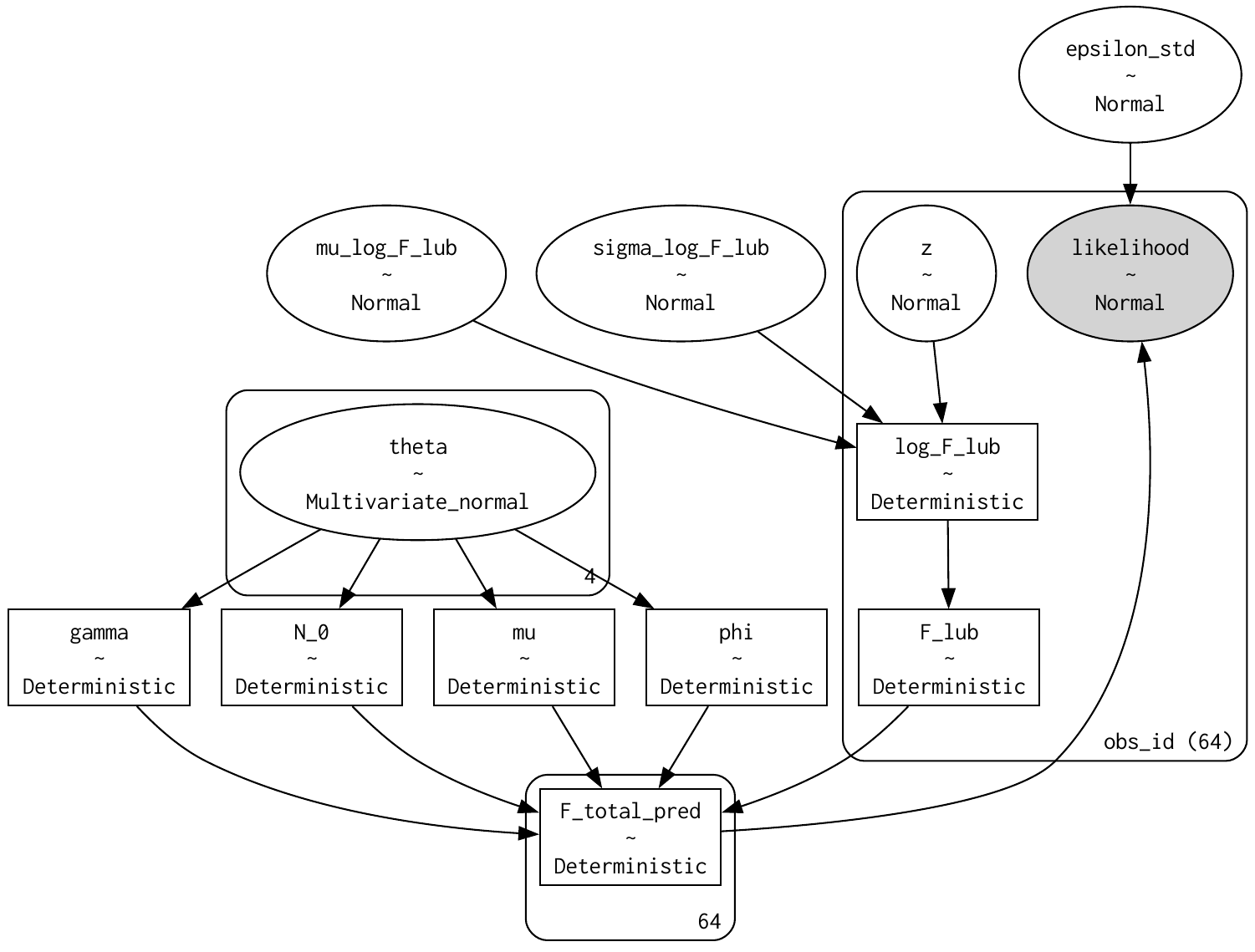}
        \phantomsubcaption
        \label{partialpooling}
        {\small \textrm{(b)} }
    \end{subfigure}
    \vspace{-1em}
      \begin{subfigure}[t]{0.7\linewidth}
        \centering
        \includegraphics[width=\linewidth]{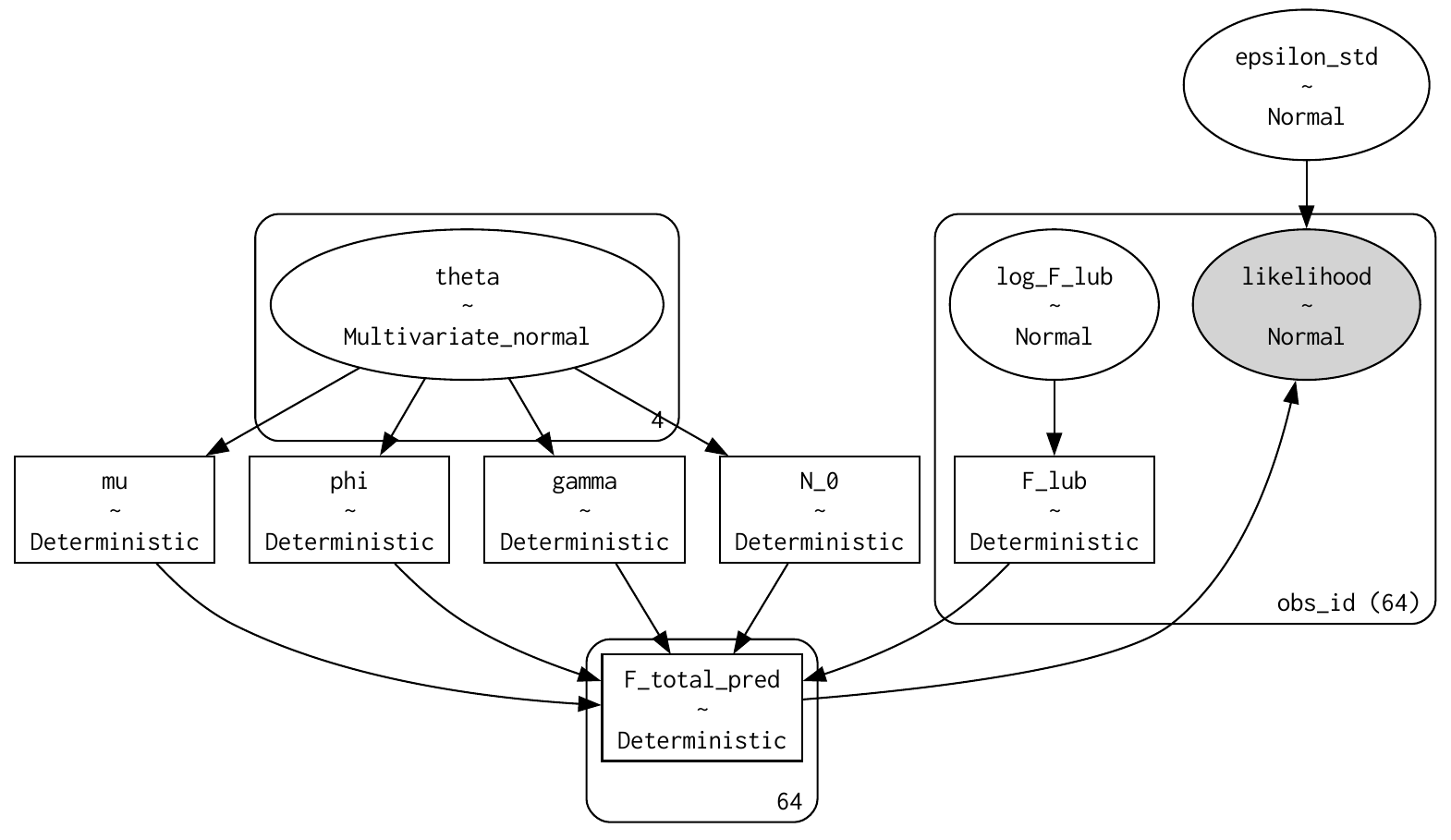}
        \phantomsubcaption
        \label{nonpooling}
        {\small \textrm{(c)}}
    \end{subfigure}
 \vspace{0.8em}
    \caption{\normalsize \textrm{Graphical representation of the pooling assumptions for the latent lubrication force: (a) complete pooling; (b) partial pooling; (c) non-pooling.}}
    \label{latent_variable_formulations}
\end{figure*}
\paragraph{Complete Pooling}
Under the complete pooling assumption, we model the lubrication force as:
\begin{equation}\label{9}
F_{\text{lub}} = \beta X
\end{equation}
where $\beta$ represents a fixed lubrication coefficient, and $X$ denotes the jacking distance. In this formulation, $F_{\text{lub}}$ is assumed to accumulate uniformly along the drive in the same manner as interface friction.

Under this assumption, the parameter vector is extended to $\boldsymbol{\theta} = [N_0,\ \phi,\ \mu,\ \gamma,\ \beta]$ where the lubrication coefficient $\beta$ is assumed to be constant across the entire drive, as illustrated in Fig. \blueeqref{completepooling}. That is, the entire alignment is modeled with a single set of soil properties and a fixed lubrication effect throughout the full drive length.

While this assumption is appropriate for the soil parameters due to relatively homogeneous soil conditions considered in this study, it does not reflect the operational nature of lubrication application in practice.
In microtunneling, lubrication is not a uniform process which instead is actively controlled by the operator, who adjusts the injection rate and pressure in response to real-time observations of jacking forces, ground behavior, and machine performance. The operator will apply more lubrication in zones of elevated resistance to the drive and reduce it in areas with sufficient flow. This dynamic decision-making process introduces more variability and uncertainties that cannot be captured by a single global coefficient $\beta$.

Moreover, unlike frictional forces that accumulate consistently along the pipe length, lubrication forces may not increase linearly with distance. Injection occurs at discrete ports along the drive, and the effectiveness of lubrication depends on factors such as soil permeability, injection volume, mixing efficiency, and fluid migration \citeblue{phillips2023soil}. These spatial and temporal variations make the assumption of a fixed and uniformly accumulating $F_{\text{lub}}$ unrealistic. As a result, the complete pooling assumption for modeling lubrication forces is inappropriate and is therefore not adopted in this study. Appendix~\blueeqref{pooling_comparison} confirms this on the Houser Way Tunnel data.

\paragraph{Partial Pooling}
In the partial pooling strategy, we assume that lubrication forces vary along the drive but are drawn from a common statistical distribution, as shown in Fig. \blueeqref{partialpooling}. Specifically, the $F_{\text{lub}}$ at each location $i$ is modeled in log space as:
\begin{equation}\label{10}
\log F_{\text{lub},i} \sim \mathcal{N}(\nu,\ \sigma)
\end{equation}
where $\nu$ and $\sigma$ are the mean and standard deviation of the log lubrication force, shared by all locations along the drive. This formulation allows each location to have its own value of $F_{\text{lub}}$, while still assuming that these values are governed by shared global parameters. The log-space formulation ensures that the lubrication force is strictly positive, consistent with the treatment of the soil parameters in Section \blueeqref{prior}. In this study, we utilize the complete dataset collected along the tunnel drive, including total jacking forces $F_{\text{total}}$ and face pressure $F_{\text{face}}$. These observed quantities provide a basis for estimating the mean and variability of lubrication forces, which are then used to initialize the distributions of $\nu$ and $\sigma$.

The partial pooling assumption provides a balance between model flexibility and regularization. It allows lubrication forces to vary spatially along the drive while still sharing information across segments through a common distribution. Compared to the complete pooling assumption, this approach introduces flexibility while maintaining a coherent probabilistic structure, without assuming full homogeneity. As such, it offers a realistic and promising strategy for modeling latent lubrication effects in microtunneling.

\paragraph{Non-Pooling}
In the non-pooling strategy, the lubrication force in each segment is treated as an independent latent variable, as shown in Fig. \blueeqref{nonpooling}. That is, we assume that the values of $F_{\text{lub},i}$ across the drive are not governed by shared global parameters, in contrast to the partial pooling approach:
\begin{equation}\label{11}
   F_{\text{lub},i} \sim \text{independent for each } i 
\end{equation}
This assumption provides maximum flexibility for capturing localized variations in lubrication behavior and enables the model to fully reflect operational decisions and geotechnical heterogeneity along the drive.

Unlike partial pooling, the non-pooling assumption avoids the shrinkage effect toward a global mean, allowing the data in each segment to be modeled entirely independently. When rich observations are available and strong spatial variability is expected, non-pooling represents a valuable modeling strategy. This flexibility comes without the regularization of shared parameters, and the two strategies are therefore compared using leave-one-out cross-validation in the evaluation. In this study, we introduce non-pooling as an alternative approach to explore the full segment-level variability of latent lubrication effects in microtunneling.

\subsection{Likelihood Function}\label{likehoodfunction}
\begin{figure*}[h]
    \centering
    \includegraphics[width=\linewidth]{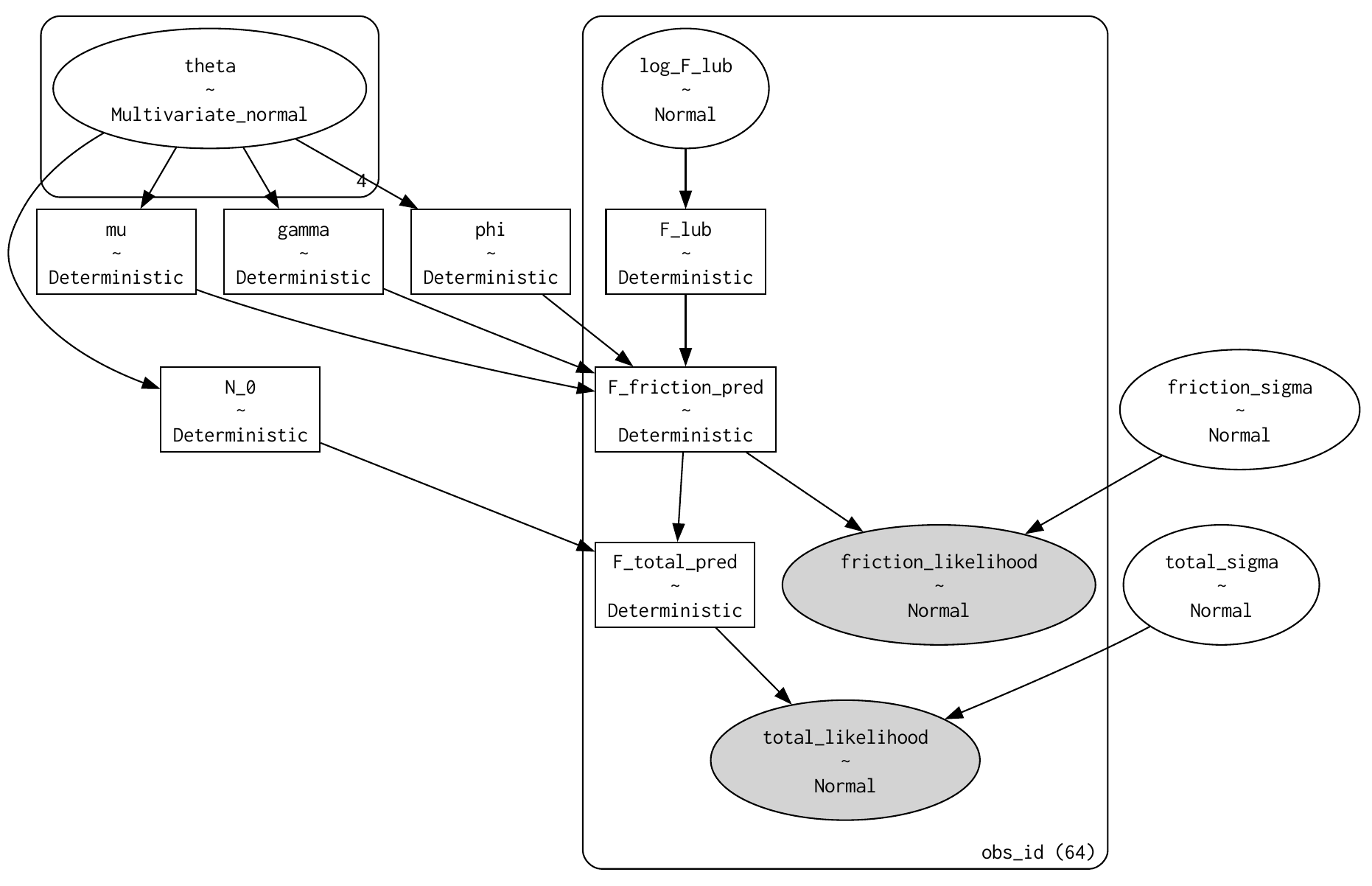}
    \caption{\normalsize \textrm{Graphical representation of the dual-layer likelihood formulation.}}
    \label{likelihood_formulations}
\end{figure*}

We propose a dual-layer likelihood formulation that explicitly incorporates both friction force observations and total jacking force observations into the inference, as shown in Fig. \blueeqref{likelihood_formulations}, where we use Houser Way Tunnel and non-pooling strategy as an example. The friction component is modeled as a function of physical parameters and the latent lubrication force, while the total force is still modeled as a sum of face and friction forces, as shown in Eqs. \blueeqref{12} and \blueeqref{13}. 
\begin{equation}\label{12}
    F_{\text{friction}}' =  F_T - F_{\text{face}}
\end{equation}
\vspace{-0.5cm}
\begin{equation}\label{13}
    F_{\text{friction}} =  F_{\text{friction}}' + F_{\text{lub}}
\end{equation}
where $F_{\text{friction}}'$ is the observed frictional resistance and $F_{\text{friction}}$ is the soil frictional resistance defined in Eq. \blueeqref{5}.

This results in a two-layer structure that provides complementary constraints: the first layer ties $F_{\text{lub}}$ directly to friction observations, enforcing physical consistency and improving identifiability. The updated distribution based on the friction observations is given by:
\begin{equation} \label{14}
P(\psi, F_{\text{lub}} \mid F_{\text{friction}}') =
\frac{
P(F_{\text{friction}}' \mid \psi, F_{\text{lub}})
\cdot
P(\psi) \cdot P(F_{\text{lub}})
}{
P(F_{\text{friction}}')
}
\end{equation}
where $\psi = \{\phi, \mu, \gamma\}$ denotes the subset of soil parameters governing frictional resistance. This updated distribution incorporates both the uncertainty in friction-related parameters and the latent lubrication effects.

The second layer further constrains the combined model output to the total jacking force. The updated distribution based on the total jacking force observations is:
\begin{equation}\label{15}
P(\theta, F_{\text{lub}} \mid F_T) =
\frac{
P(F_T \mid \theta, F_{\text{lub}})
\cdot
P(\theta) \cdot P(F_{\text{lub}})
}{
P(F_T)
}
\end{equation}
Each likelihood term quantifies the discrepancy between observed values and model predictions adjusted for latent lubrication effects. Assuming independence across segments, the likelihoods can be factorized as:
\begin{equation} \label{16}
P(F_{\text{friction}}' \mid \psi, F_{\text{lub}}) = \prod_{i=1}^{n} p(F_{\text{friction}, i}' \mid \psi, F_{\text{lub}, i})
\end{equation}
\vspace{-0.5cm}
\begin{equation} \label{17}
P(F_T \mid \theta, F_{\text{lub}})
= \prod_{i=1}^{n} p\big(F_{T,i} \mid \theta, F_{\text{lub},i}\big)
\end{equation}

By integrating both observational layers within a unified Bayesian model, the dual-layer formulation allows the frictional and total force data to jointly constrain the latent lubrication force. This not only improves the identifiability of $F_{\text{lub}}$ but also enhances the overall reliability and interpretability of the soil parameter inference. The contribution of the friction layer is examined in Appendix~\blueeqref{single_vs_dual_layer} through a comparison with the single-layer likelihood.

\begin{table*}[!htbp]
    \centering
    {\fontfamily{ptm}\selectfont  
    \caption{\normalsize \textrm{Initial distributions of the model parameters for the case studies}}
    \label{prior parameters}
    \renewcommand{\arraystretch}{1.2}
    \begin{tabular}{lcccc}
        \toprule
        Parameter & Clearview Snohomish & Houser Way & Coefficient of Variation & Distribution \\
        \midrule
        \textsuperscript{a} Residual Soil friction angle $\phi$ (\si{\degree}) & 35 & 32 & 0.075 & Lognormal \\
        \textsuperscript{b} Total Soil unit weight $\gamma$ (\si{kN/m^3}) & 21 & 17 & 0.05 & Lognormal \\
        \textsuperscript{c} Empirical face resistance factor $N_0$ & 2.5 & 2.5 & 0.2 & Lognormal \\
        \textsuperscript{d} Residual Interface friction coefficient $\mu$ & 0.59 & 0.58 & 0.86 & Lognormal \\
        \textsuperscript{e} Measurement error standard deviation $\delta_{\epsilon}$ (kN) & 100 & 100 & 0.2 & Normal \\
        \bottomrule
    \end{tabular}

    \vspace{0.5em}
    \begin{minipage}{0.95\textwidth}
    \footnotesize
    \textsuperscript{a,b} Mean values of both cases are from site investigations. COV value is from \citeblue{harr1987reliability,kulhawy1992evaluation}. \\
    \textsuperscript{c} Mean values are from \citeblue{shou2010frictional}. COV from \citeblue{sheil2022prediction}. \\
    \textsuperscript{d} Mean values from site investigations. COV from \citeblue{shou2010frictional}. \\
    \textsuperscript{e} Mean values from \citeblue{o2020interpretation}. COV from \citeblue{sheil2022prediction}.
    \end{minipage}
    } 
\end{table*}
\begin{figure*}[h]
    \centering
    \begin{subfigure}[t]{0.7\linewidth}
        \centering
        \includegraphics[width=\linewidth]{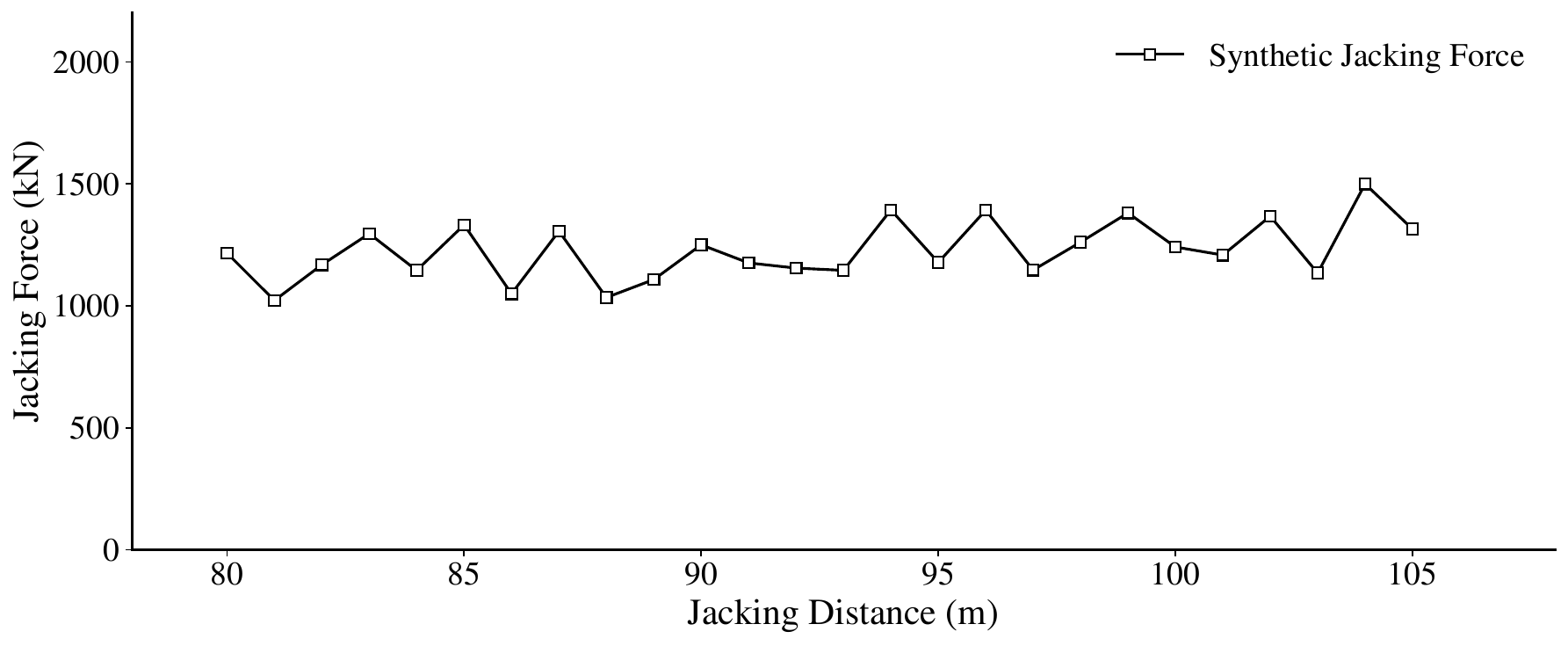}
        \phantomsubcaption
        \label{Synthetic Data}
        {\small \textrm{(a)}}
    \end{subfigure}
    \begin{subfigure}[t]{0.7\linewidth}
        \centering
        \includegraphics[width=\linewidth]{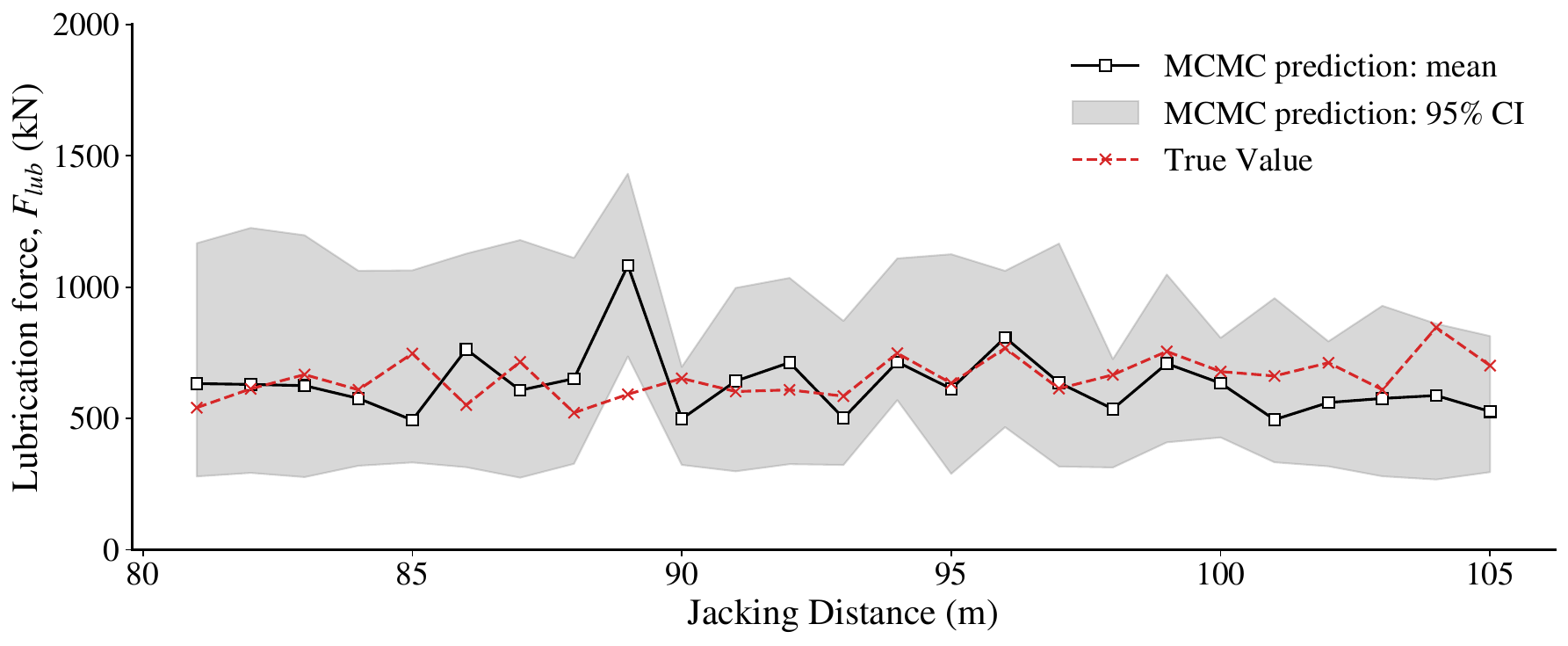}
        \phantomsubcaption
        \label{FlubCoVBand}
        {\small \textrm{(b)}}
    \end{subfigure}

     \vspace{0.5em} 

     \begin{subfigure}[t]{0.39\linewidth}
        \centering
        \includegraphics[width=\linewidth]{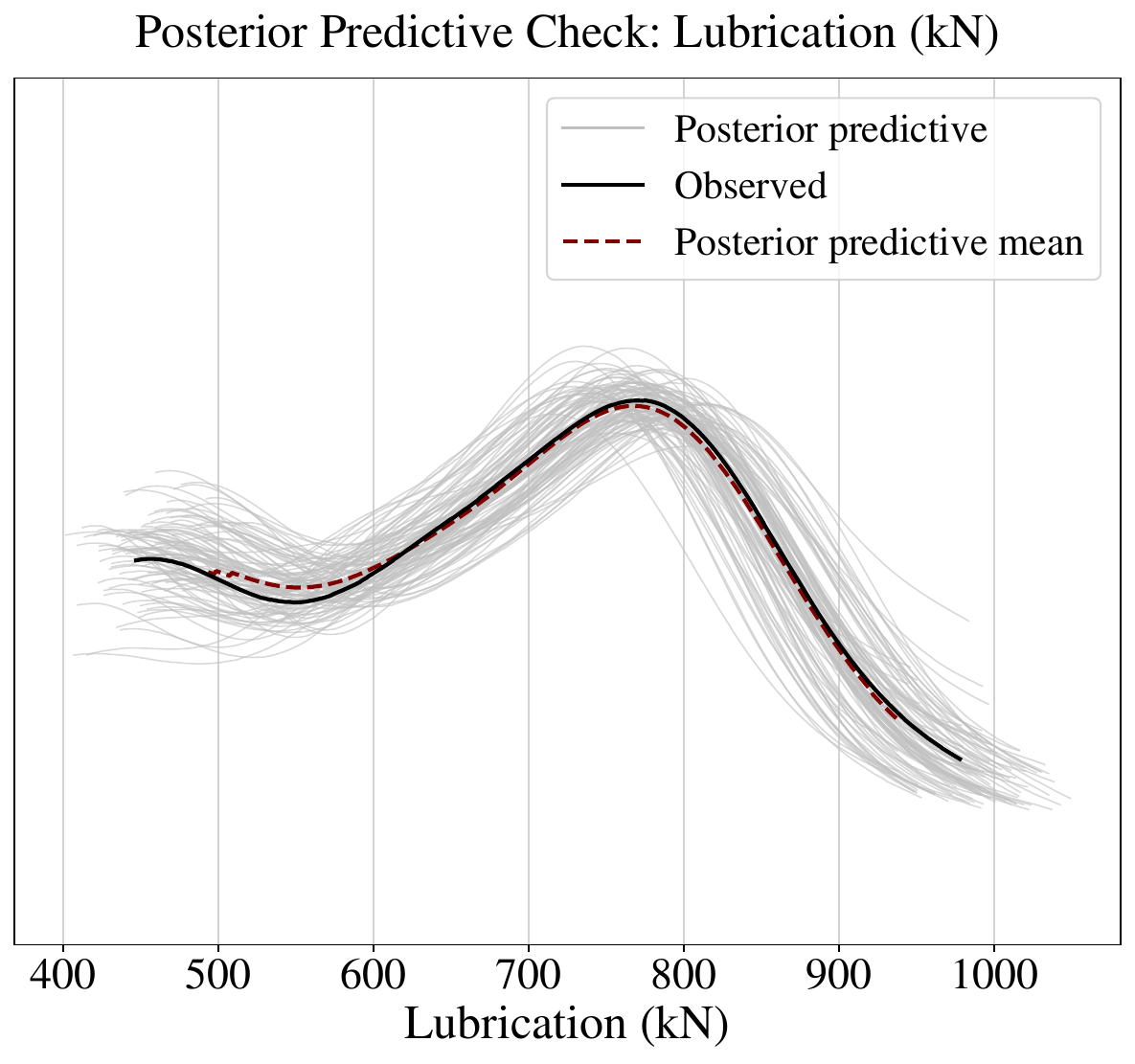}
        \phantomsubcaption
        \label{ppclub}
        {\small \textrm{(c)}}
    \end{subfigure}
    \vspace{0.5em} 
    \begin{subfigure}[t]{0.7\linewidth}
        \centering
        \includegraphics[width=\linewidth]{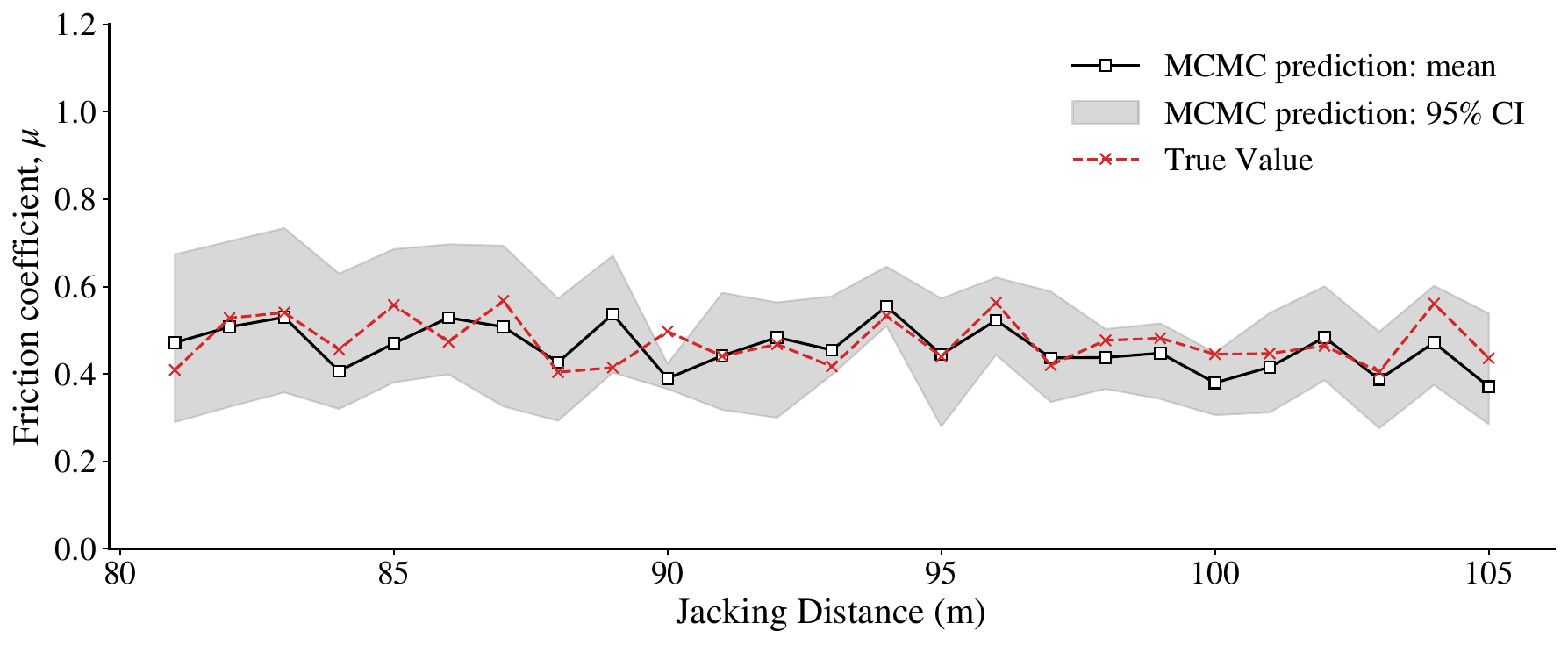}
        \phantomsubcaption
        \label{mu}
        {\small \textrm{(d)}}
    \end{subfigure}
    
   \caption{\normalsize \textrm{Synthetic-data evaluation: (a) total jacking force; (b) estimated and true lubrication force; (c) posterior predictive check of the lubrication force; (d) estimated and true friction coefficient $\mu$.}}
    \label{Synthetic Experimental Results}
\end{figure*}
\begin{figure*}[!t]
    \centering
    \begin{subfigure}[t]{0.485\linewidth}
        \centering
        \includegraphics[width=\linewidth]{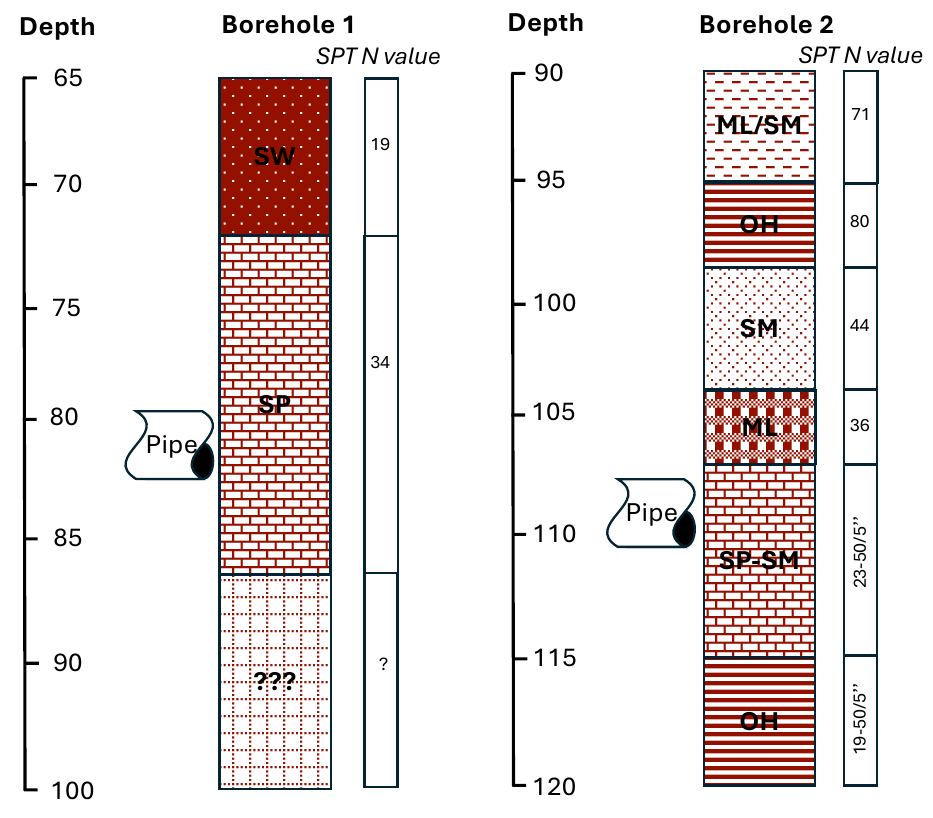}
        \label{CV2001}
        \vspace{2pt}
        {\small \textrm{(a)}}
    \end{subfigure}
    \hfill
    \begin{subfigure}[t]{0.49\linewidth}
        \centering
        \includegraphics[width=\linewidth]{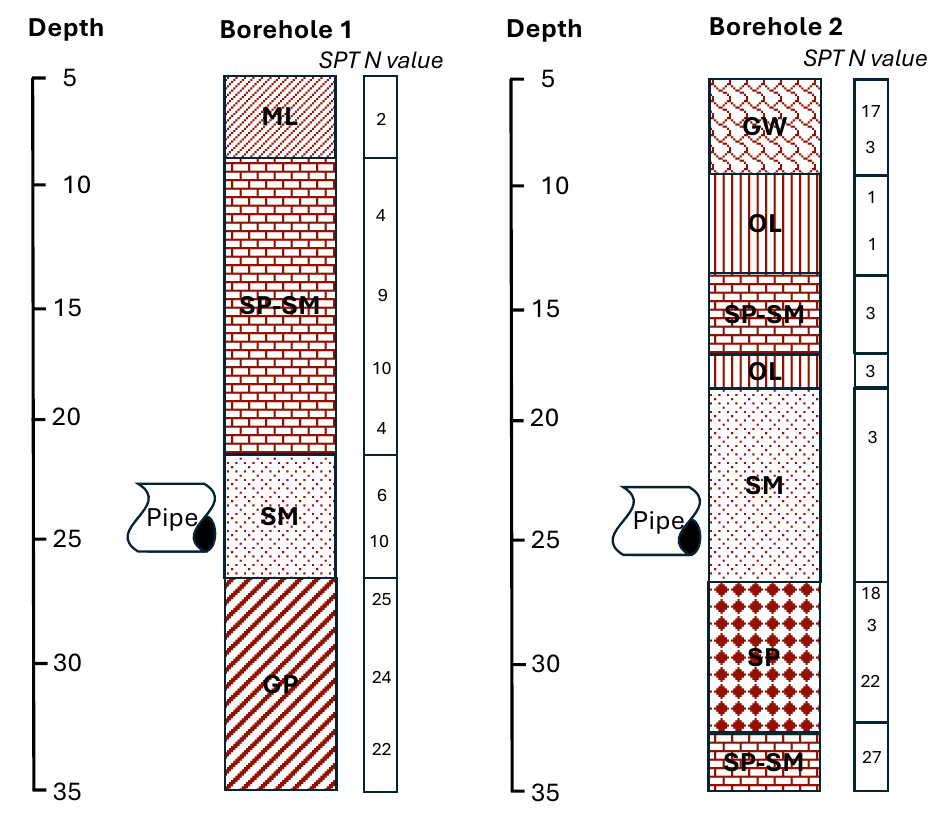}
        \label{ESI_Borehole}
        \vspace{2pt}
        {\small \textrm{(b)}}
    \end{subfigure}
    \caption{\normalsize \textrm{Subsurface stratigraphy from the site investigation boreholes: (a) the Clearview Snohomish River Crossing project; (b) the Houser Way Tunnel project.}}
    \label{Borehole_Combined}
\end{figure*}
\begin{figure*}[!t]
    \centering
    \begin{subfigure}[t]{\linewidth}
        \centering
        \includegraphics[width=\linewidth]{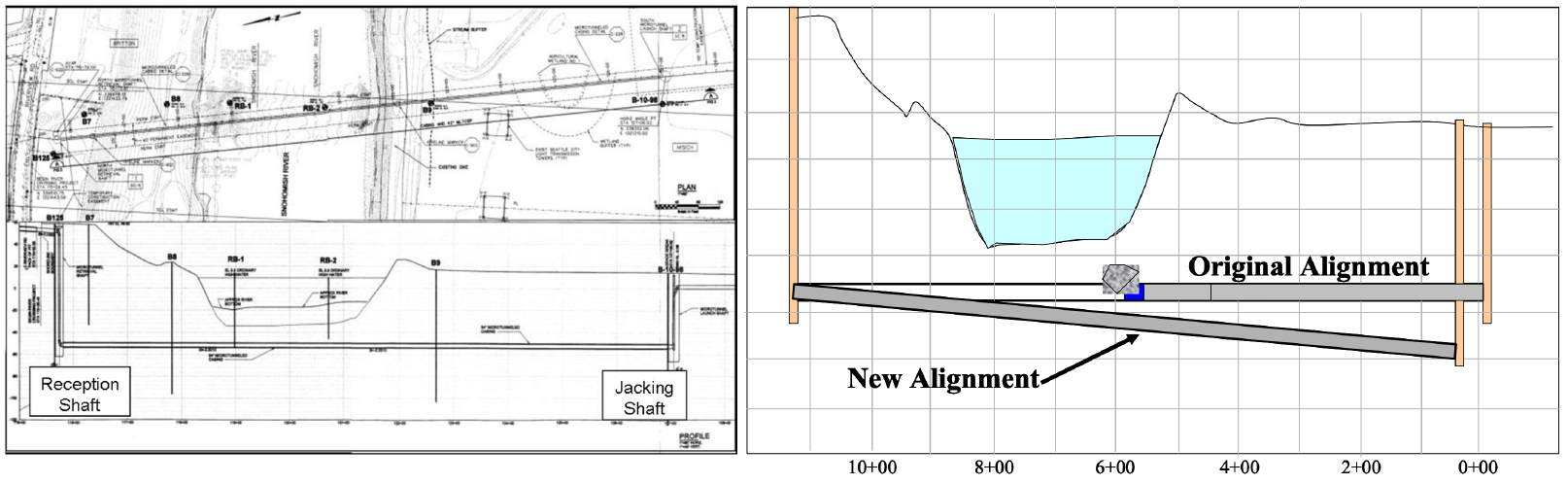}
        \phantomsubcaption
        \label{clearview2001}
        \label{clearview2002}
        {\small \textrm{(a)}}
        \vspace{2pt}
    \end{subfigure}

    \begin{subfigure}[t]{0.65\linewidth}
        \centering
        \includegraphics[width=\linewidth]{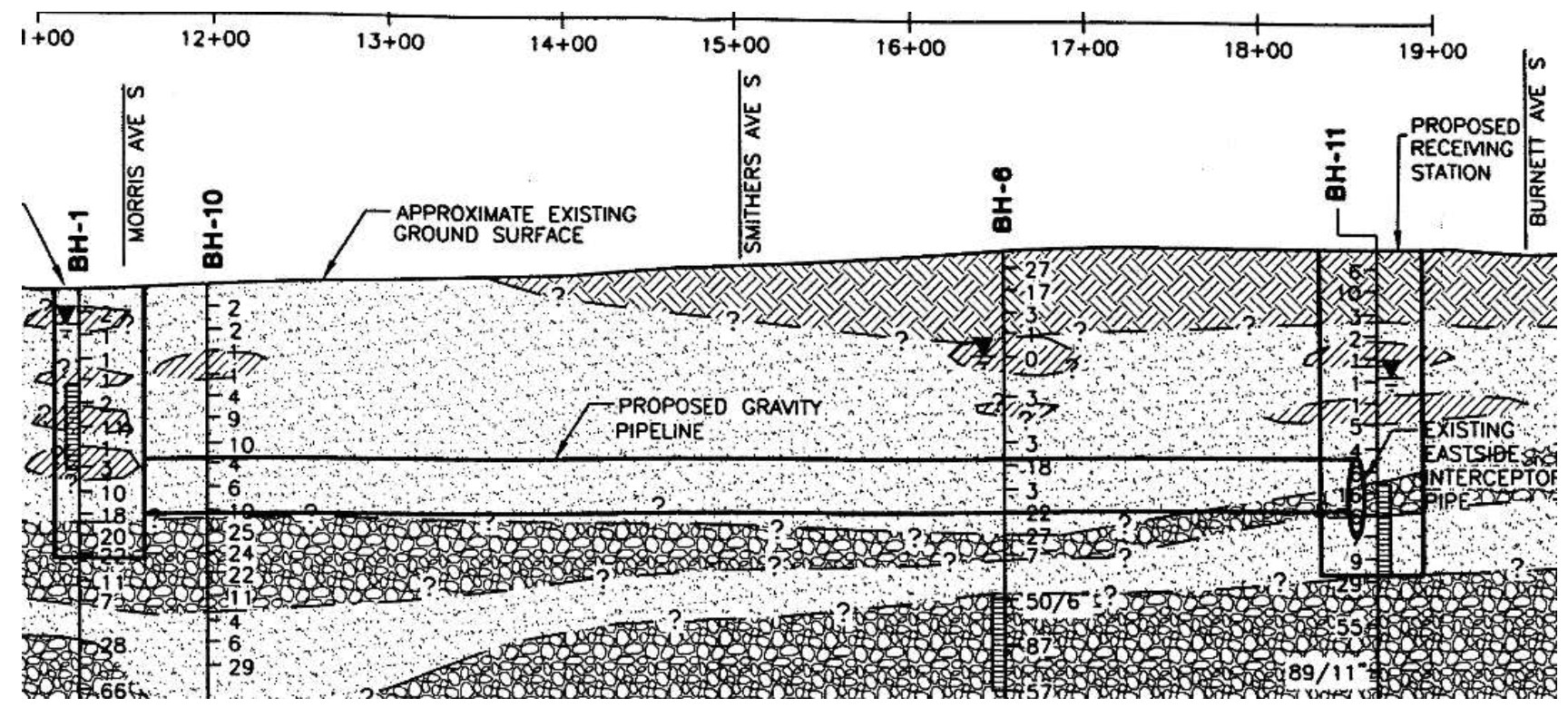}
        \phantomsubcaption
        \label{ESI}
        {\small \textrm{(b)}}
        \vspace{2pt}
    \end{subfigure}

    \caption{\normalsize \textrm{Cross sections along the drives: (a) Clearview Snohomish River Crossing project; (b) Houser Way Tunnel project.}}
    \label{caseprofiles}
\end{figure*}
\subsection{Parameter Distribution Sampling}
The terms \(P(F_{\text{friction}}')\) and \(P(F_T)\) in Eqs. \blueeqref{14} and \blueeqref{15} represent the marginal likelihoods, also known as the model evidence, which serve as normalization constants to ensure that the updated distributions integrate to one. These are defined respectively as:

\begin{equation}\label{18}
\begin{aligned}
P(F_{\text{friction}}') &= \iint P(F_{\text{friction}}' \mid \psi, F_{\text{lub}}) \cdot P(\psi) \\
&\quad \cdot P(F_{\text{lub}}) \, d\psi \, dF_{\text{lub}}
\end{aligned}
\end{equation}
\vspace{-0.4cm}
\begin{equation}\label{19}
P(F_T) = \iint P(F_T \mid \theta, F_{\text{lub}}) \cdot P(\theta) \cdot P(F_{\text{lub}}) \, d\theta \, dF_{\text{lub}}
\end{equation}
In Bayesian inference, when the initial distribution and likelihood form a conjugate pair, the updated distribution can be derived analytically in closed form \citeblue{gelman1995bayesian,murphy2012machine}. However, in this study, the deterministic jacking force model exhibits nonlinear relationships with the parameters and does not yield a conjugate form, and thus, the updated distribution lacks an analytical solution. Moreover, evaluating the marginal likelihoods in Eqs. \blueeqref{18} and \blueeqref{19} involves integrating the product of the initial distributions and likelihood over a high-dimensional parameter space, which is computationally intractable for geotechnical inverse problems. To address these challenges, we employ Markov chain Monte Carlo (MCMC) methods to generate samples from the updated distribution and approximate its shape without requiring closed-form solutions \citeblue{van2018simple}. MCMC constructs a Markov chain whose stationary distribution corresponds to the target distribution, enabling the generation of representative samples through iterative updates \citeblue{gamerman2006markov,gilks1995markov}.
Given the high dimensionality of the parameter space and the presence of strong correlations among parameters, we adopt the No-U-Turn Sampler (NUTS), a gradient-based extension of Hamiltonian Monte Carlo (HMC) that improves sampling efficiency and convergence for complex, high-dimensional distributions \citeblue{hoffman2014no}.

\section{Evaluation on Synthetic Data}\label{synthetic}
We first evaluate the inverse inference of the proposed dual-layer framework on synthetic data to examine its ability to recover known soil parameters and to disentangle latent lubrication effects from observed forces.
The synthetic dataset is generated with the deterministic forward model of Section \blueeqref{deterministic}. All soil parameters, $\theta = [N_0,\ \phi,\ \mu,\ \gamma]$, are jointly sampled from the multivariate normal (MVN) distribution, with the coefficients of variation (COV) adopted from established literature and summarized in Table \blueeqref{prior parameters}. The simulated tunnel drive spans a length of 25 meters, starting at 80 meters along the tunnel alignment, and synthetic data are generated at 1 meter intervals. The resulting synthetic dataset includes total jacking forces, frictional forces, lubrication forces, and the corresponding ground-truth soil parameters at each position along the drive.

Figure \blueeqref{Synthetic Data} shows an example of the synthesized total jacking force profile used in the evaluation. Figure \blueeqref{FlubCoVBand} presents the evolutionary inference results for lubrication forces, and Fig. \blueeqref{ppclub} presents posterior predictive check (PPC) for lubrication-force inference. For the synthetic study, the true lubrication force at each location is available from the data-generation process and is used only for evaluation. In the inference model, lubrication is treated as a latent variable, reflecting field conditions where $F_{\text{lub}}$ is not directly observed, and its initial distribution is specified using only summary statistics (mean and COV) derived from residual-based estimates. This synthetic setup therefore evaluates the dual-layer model under the same information constraints encountered in practice, while still allowing comparison against known ground truth.

As shown in Fig. \blueeqref{FlubCoVBand}, the inferred lubrication forces follow the true lubrication profile along the drive, and the true values lie within the 95\% credible interval at nearly all locations. The uncertainty is larger at the early stages of the drive, reflecting limited data availability, and narrows as additional observations are incorporated. The posterior predictive check in Fig. \blueeqref{ppclub} further shows that simulated lubrication forces reproduce the observed distribution well, indicating that the model captures the statistical characteristics of lubrication behavior.

Figure \blueeqref{mu} presents the evolutionary inference of the friction coefficient $\mu$, which is used as a representative example to evaluate soil-parameter recovery. Both the lubrication force and $\mu$ act on the frictional and total jacking forces, which makes their separation the central difficulty of inference in lubricated drives. The dual-layer framework separates the two: the inferred $\mu$ closely follows the true values along the drive, with a credible interval that narrows as the drive advances, while the lubrication force is inferred at the same time. This demonstrates that the soil parameters are recovered in the presence of latent lubrication effects.

\section{Lubricated Case Studies}\label{casestudies}
In this section, we apply the proposed dual-layer Bayesian inverse inference framework to two well-documented microtunneling projects: the Clearview Snohomish River Crossing tunnel and the Houser Way tunnel. The analysis focuses on the lubricated drive segments of both projects, which extend from approximately 35 m to 245 m along the drive for the Clearview Snohomish River Crossing and from approximately 80 m to 200 m for the Houser Way tunnel.

Based on the subsurface stratigraphy from the site investigation boreholes in Fig. \blueeqref{Borehole_Combined} and the cross sections along the drives in Fig. \blueeqref{caseprofiles}, the soil layers within these segments are confirmed to be relatively homogeneous, and both projects were constructed entirely below the groundwater table, providing consistent hydrogeological conditions across the analyzed sections. As introduced in Section \blueeqref{latent}, the proposed dual-layer framework is implemented using two modeling strategies: a non-pooling approach that treats each observation location independently, and a partial pooling approach that allows shared statistical information across the drive while retaining location-specific variability within the lubricated segment.

\subsection{Clearview Snohomish River Crossing}
The Clearview Snohomish River Crossing project involved installation of a 1.07-meter-diameter force main using microtunneling beneath the Snohomish River in Washington. The pipeline was installed within a 1.52-meter-diameter Permalok steel casing over a length of approximately 351 meters. Two tunneling attempts were undertaken due to failure of the first drive. At the pipeline elevation, the subsurface material was characterized as poorly graded sand with silt. Based on this classification, an empirical face resistance factor of $N_0 = 2.5$ was adopted as the initial value, consistent with recommended values for sandy soils \citeblue{japan2000pipe,shou2010frictional}.

\paragraph{First Attempt}
The tunneling operation employed an Iseki Unclemole microtunneling machine equipped with a soft-ground cutting head and an outer diameter of 1.57 meters, including an intentional overcut of 0.02 meters. Tunnel advancement proceeded smoothly at the beginning of the drive. However, at approximately 177 meters, the machine encountered native material containing gravel, cobbles, and crushed granite, resulting in sudden excavation difficulties. Concurrent increases in jacking force, MTBM torque, and vertical misalignment indicated that the machine was being forced upward against a large obstruction.
Subsequently, crushing noises diminished and damage to the carbide cutter bits was confirmed. Torque surges and loud cutter impacts were followed by loss of audio signals and recovery of carbide fragments in the slurry. It was inferred that the machine had encountered a boulder located above the cutter chamber, likely beyond the reach of the crushing tools. Repeated attempts to steer the machine downward and advance past the obstruction were unsuccessful, even with a 5,340 kN jacking station. The drive was ultimately abandoned.

\paragraph{Second Attempt} To complete the crossing, a second microtunnel was designed adjacent to the original alignment. To minimize permitting delays, the new tunnel remained within the same right-of-way and use of the existing shafts was initially considered. However, the presence of buried wood and the risk of additional obstructions at higher elevations led to a decision to lower the tunnel elevation by 6.09 meters. A new jacking shaft was constructed approximately 24.8 meters north and 12.2 meters east of the original shaft. The new alignment passed within 1.83 meters of the abandoned machine and the obstructing boulder. The reception shaft remained unchanged, as shown in Fig. \blueeqref{clearview2002}. Permalok steel casing was again used, with an outer diameter of 1.52 meters and a wall thickness of 0.02 meters. A 1.57-meter Lovat MTS microtunneling machine was selected for the second attempt and equipped with a combination rock cutter head to accommodate potential boulders and other obstructions. As with the first attempt, the machine was launched through the caisson wall and tunneled through concrete before entering native soil, eliminating the need for pre-stabilization. The data analyzed in this study were recorded during this second attempt.

\begingroup
\figstarpos{t}
\begin{figure*}[!t]
    \centering
    \includegraphics[width=0.9\linewidth]{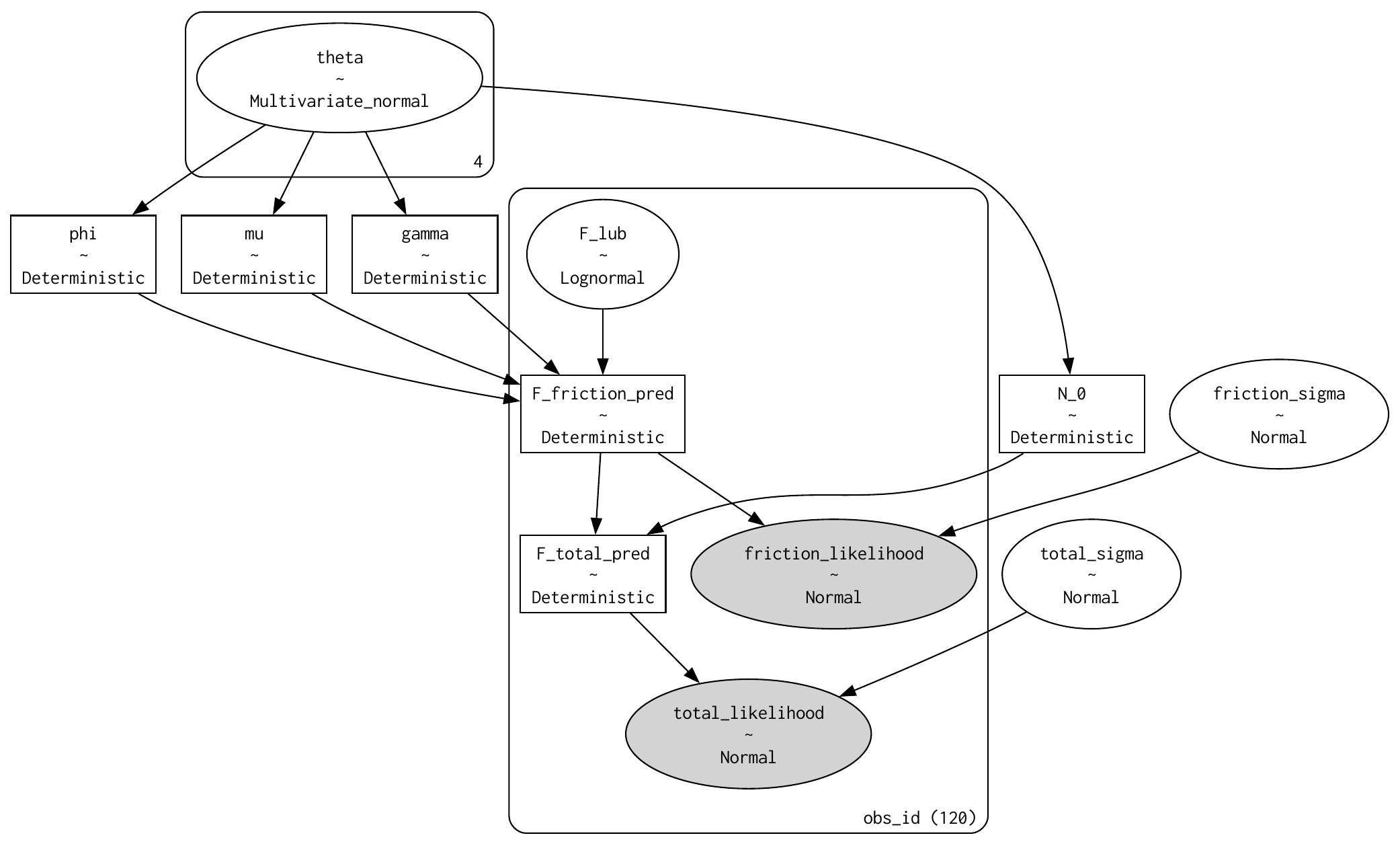}
    \caption{\normalsize \textrm{Graphical representation of the dual-layer model under the non-pooling strategy for the Clearview Snohomish River Crossing project.}}
    \label{dual_layer_nonpooling}
\end{figure*}
\endgroup
\begin{figure}[!t]
    \centering
    \includegraphics[width=\linewidth]{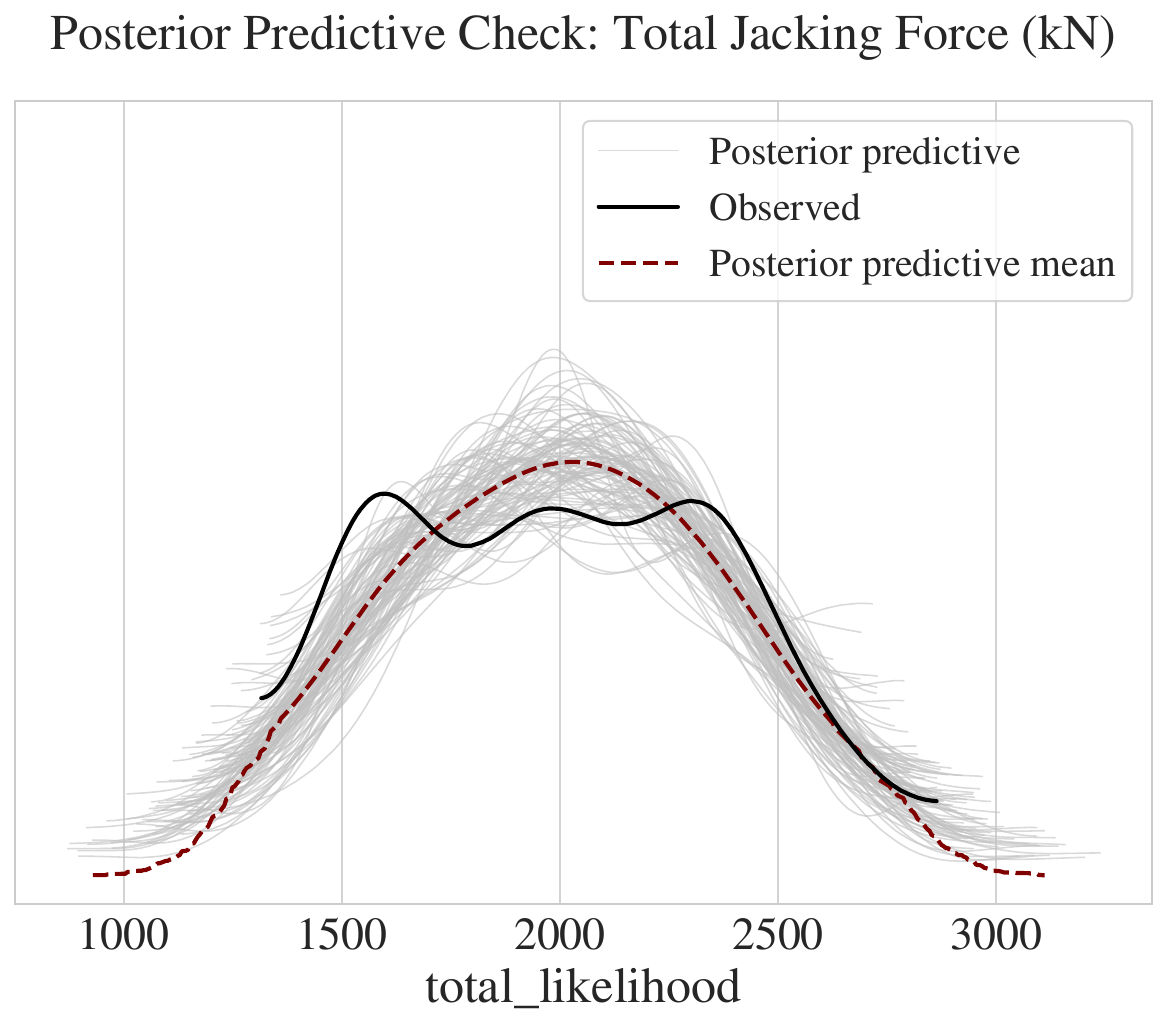}
    \caption{\normalsize \textrm{Posterior predictive check (PPC) of the total jacking force for the Clearview Snohomish River Crossing project under the non-pooling strategy.}}
    \label{PPC_Non_Total_CV}
\end{figure}
\begingroup
\figstarpos{p}
\begin{figure*}[h]
    \centering
    \begin{subfigure}[t]{0.78\linewidth}
        \centering
        \includegraphics[width=\linewidth]{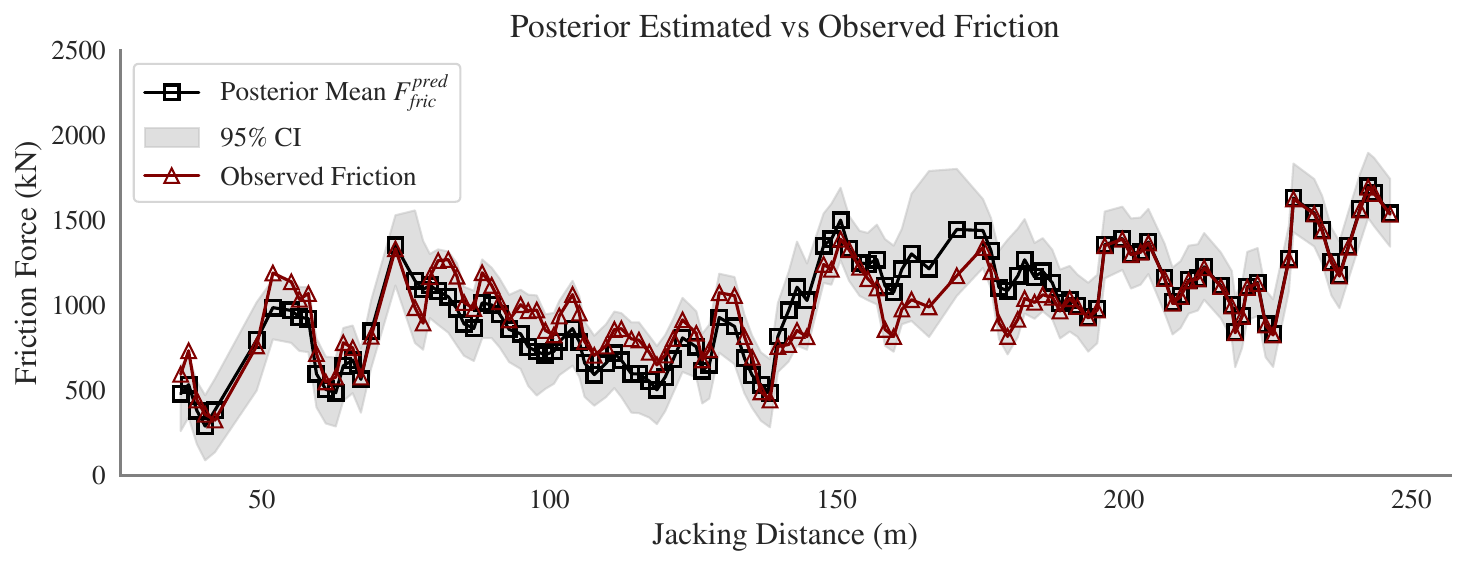}
        \phantomsubcaption
        \label{friction_non_cv}
        {\small \textrm{(a)}  }
    \end{subfigure}
    \begin{subfigure}[t]{0.78\linewidth}
        \centering
        \includegraphics[width=\linewidth]{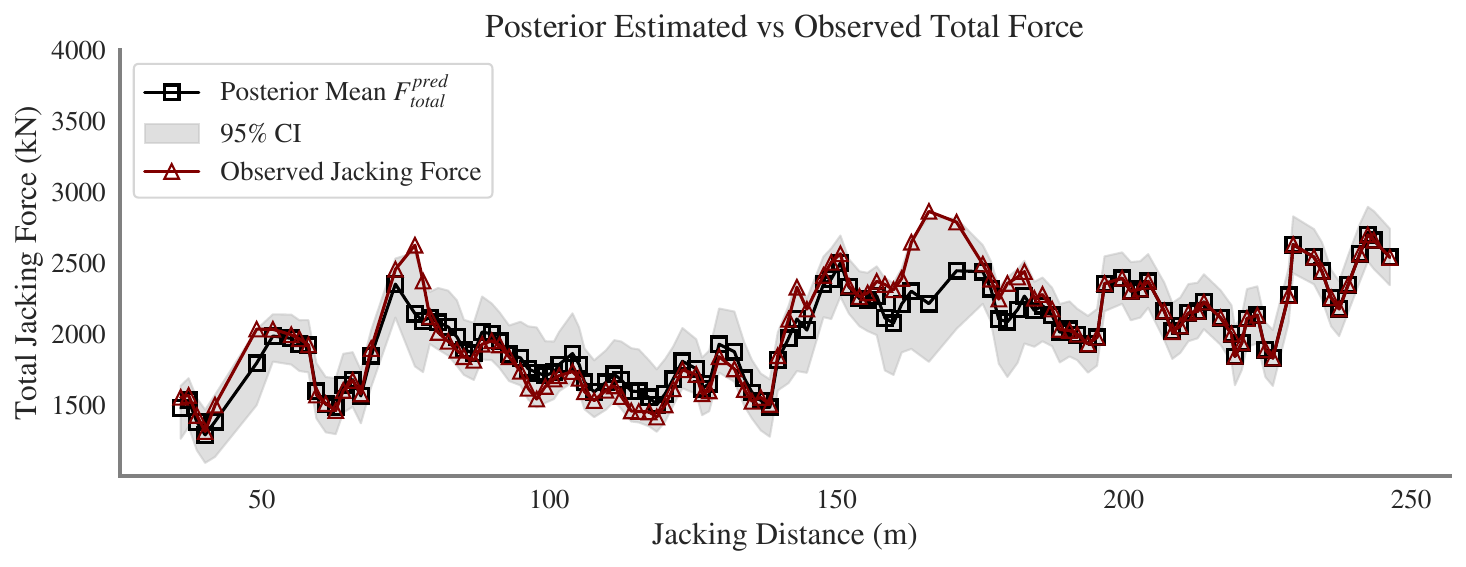}
        \phantomsubcaption
        \label{jacking_non_cv}
        {\small \textrm{(b)}}
    \end{subfigure}
    \caption{\normalsize \textrm{Estimated forces and observed forces in the Clearview Snohomish River Crossing project under the non-pooling strategy: (a) friction force; (b) total jacking force.}}
    \label{posterior_estimation_non_cv}
\end{figure*}
\begin{figure*}[!t]
    \centering
    \includegraphics[width=0.88\linewidth]{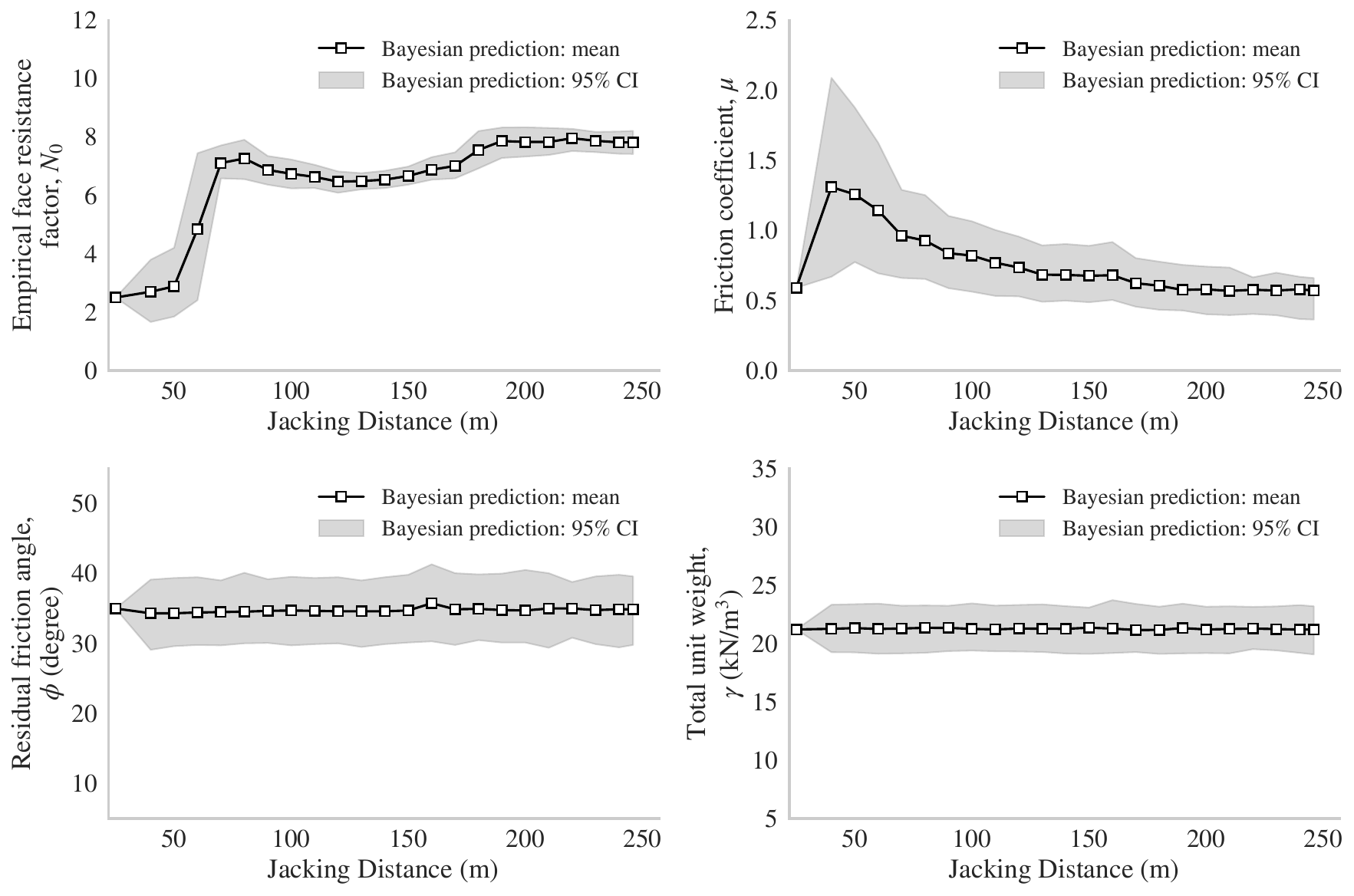}
    \caption{\normalsize \textrm{Evolution of the parameter estimates along the jacking distance for the Clearview Snohomish River Crossing project under the non-pooling strategy.}}
    \label{Evolution_CV_Nonpooling}
\end{figure*}
\endgroup

\subsubsection{Non-pooling Strategy}\label{nonpoolingcv_project}
As shown in Fig. \blueeqref{dual_layer_nonpooling}, the non-pooling strategy infers the lubrication force at each observation location independently. Figure \blueeqref{posterior_estimation_non_cv} compares the model predictions with the observations for both likelihood layers over the full drive length, using the estimated mean and 95\% credible interval. The predicted friction force (Fig. \blueeqref{friction_non_cv}) and total jacking force (Fig. \blueeqref{jacking_non_cv}) both follow the observed data across different ground conditions and drive segments. For the total jacking force, the model achieves an nRMSE of 5.3\% and an $R^2$ value of 95.6\%, indicating strong predictive performance and the ability to capture the spatial variability of jacking forces. To further evaluate model performance, the posterior predictive check in Fig. \blueeqref{PPC_Non_Total_CV} compares the distribution of simulated total jacking forces with the observations. The observed density curve is well captured within the predictive ensemble, and the predictive mean closely follows the empirical distribution, indicating that the model reproduces both pointwise behavior and overall distributional characteristics.

\begingroup
\figstarpos{t}
\begin{figure*}[!t]
    \centering
    \includegraphics[width=0.98\linewidth]{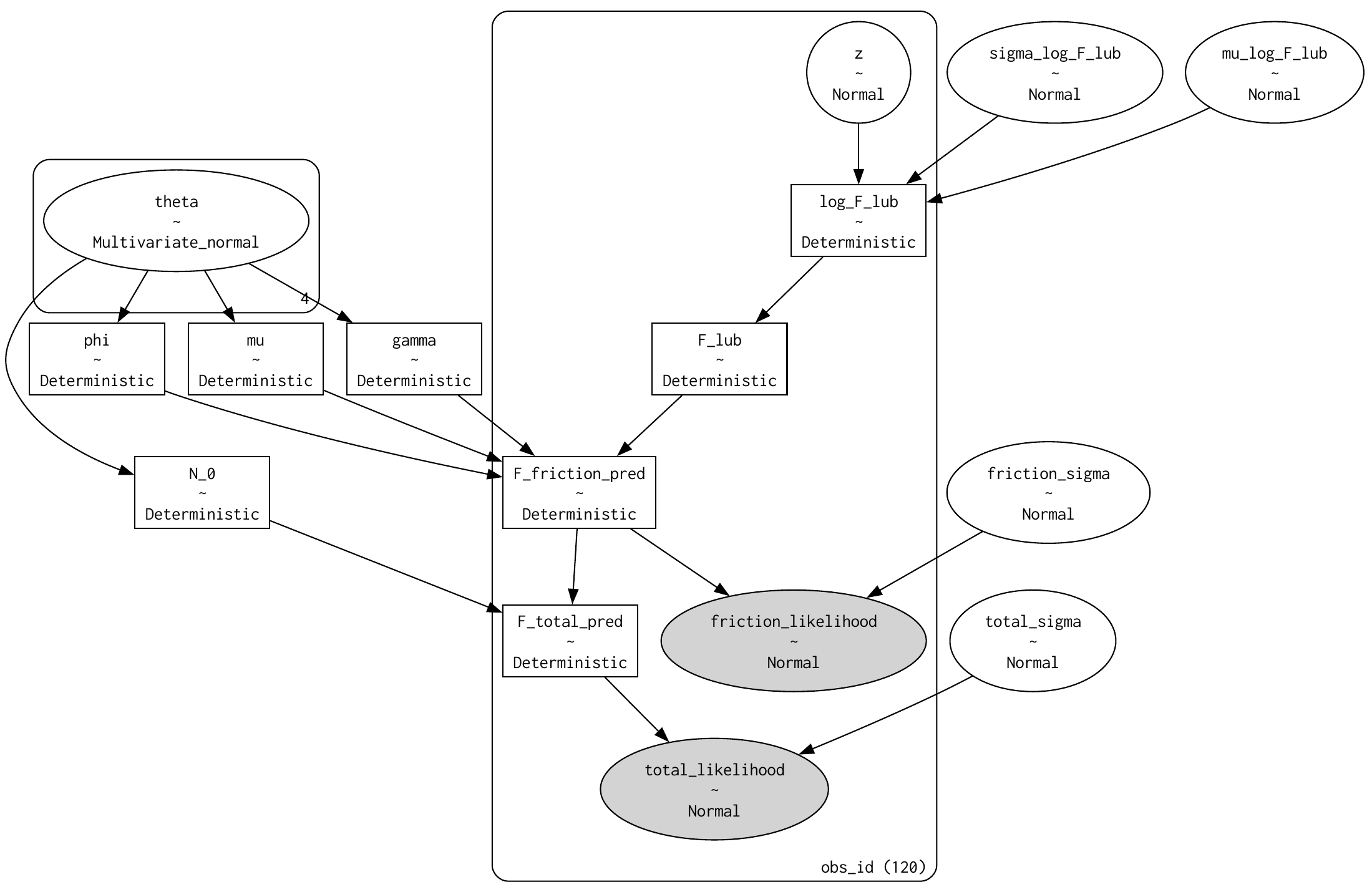}
    \caption{\normalsize \textrm{Graphical representation of the dual-layer model under the partial pooling strategy for the Clearview Snohomish River Crossing project.}}
    \label{dual_layer_partialpooling}
\end{figure*}
\endgroup
\begin{figure}[!t]
    \centering
    \includegraphics[width=\linewidth]{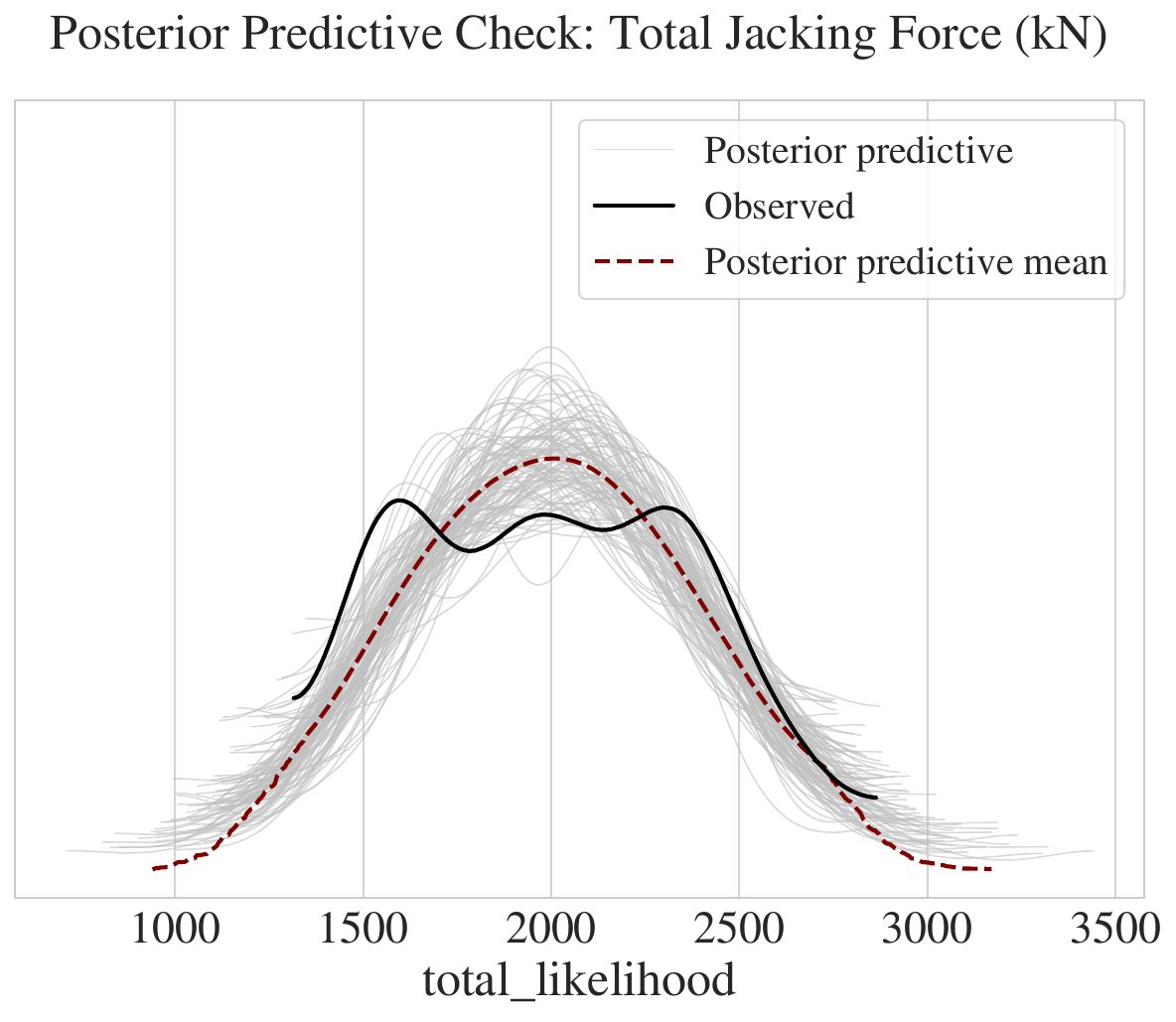}
    \caption{\normalsize \textrm{Posterior predictive check (PPC) of the total jacking force for the Clearview Snohomish River Crossing project under the partial pooling strategy.}}
    \label{PPC_Partial_Total_CV}
\end{figure}
\begingroup
\figstarpos{p}
\begin{figure*}[h]
    \centering

    \begin{subfigure}[t]{0.78\linewidth}
        \centering
        \includegraphics[width=\linewidth]{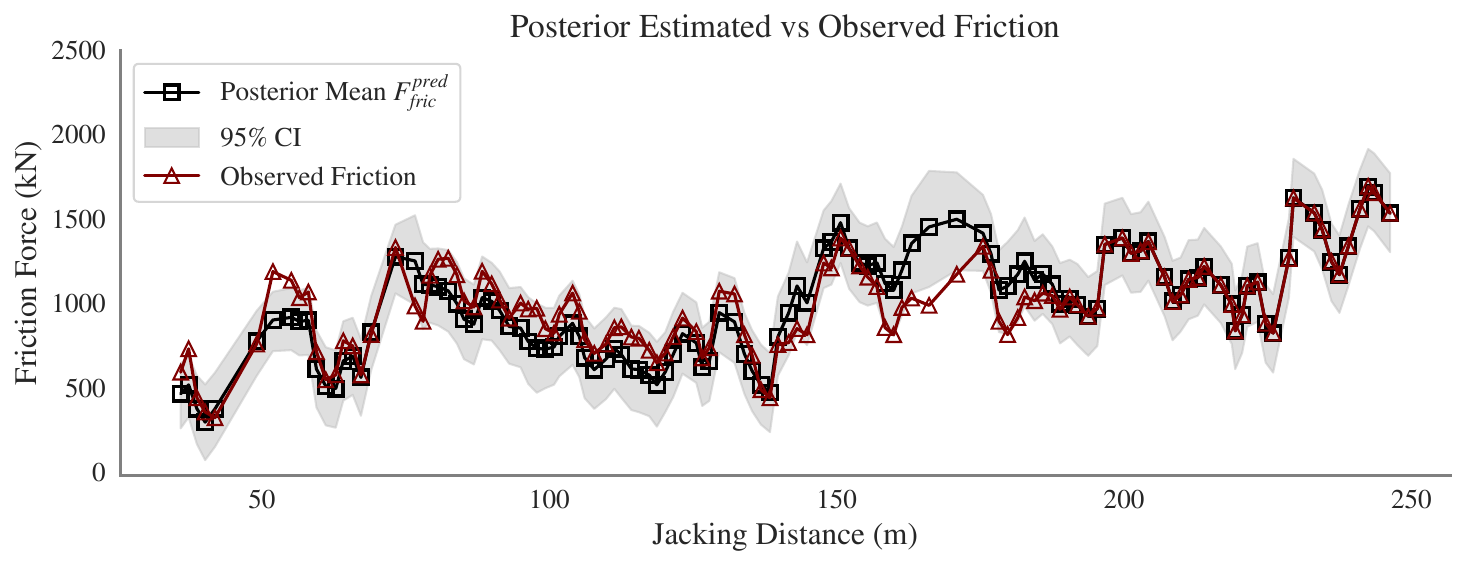}
        \phantomsubcaption
        \label{friction_partial_cv}
        {\small \textrm{(a)} }
    \end{subfigure}
    \begin{subfigure}[t]{0.78\linewidth}
        \centering
        \includegraphics[width=\linewidth]{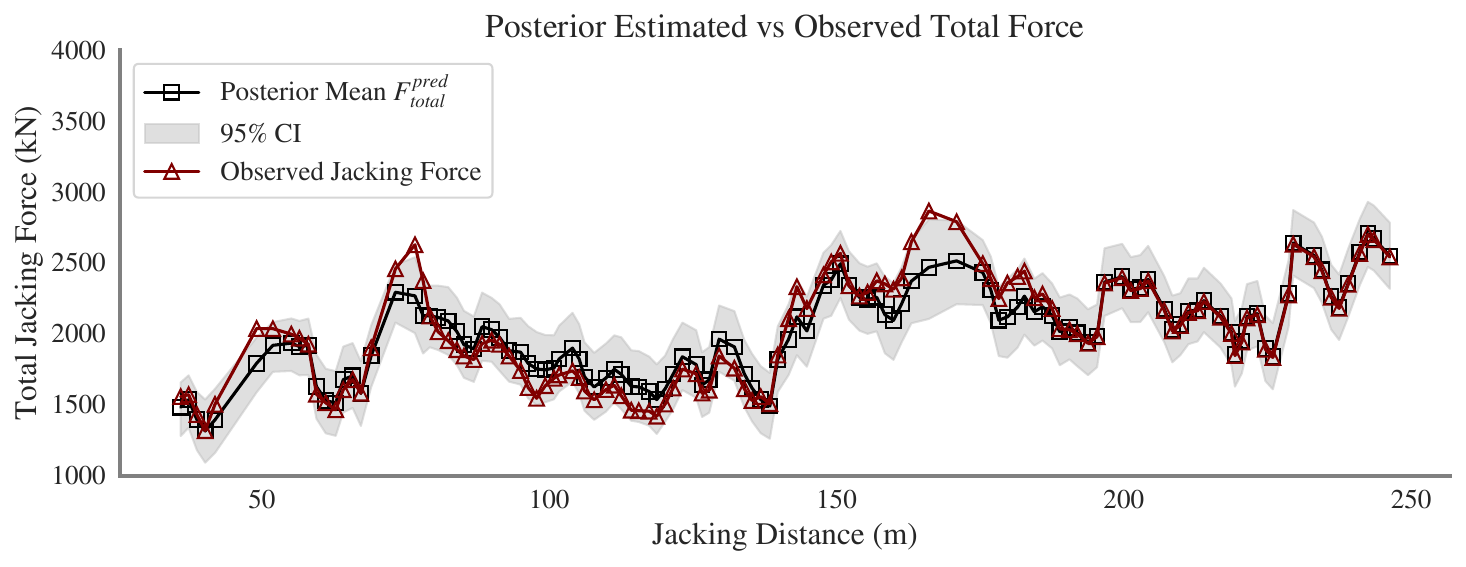}
        \phantomsubcaption
        \label{jacking_partial_cv}
        {\small \textrm{(b)} }
    \end{subfigure}

    \caption{\normalsize \textrm{Estimated forces and observed forces in the Clearview Snohomish River Crossing project under the partial pooling strategy: (a) friction force; (b) total jacking force.}}
    \label{posterior_estimation_partial_cv}
\end{figure*}
\begin{figure*}[!t]
    \centering
    \includegraphics[width=0.88
    \linewidth]{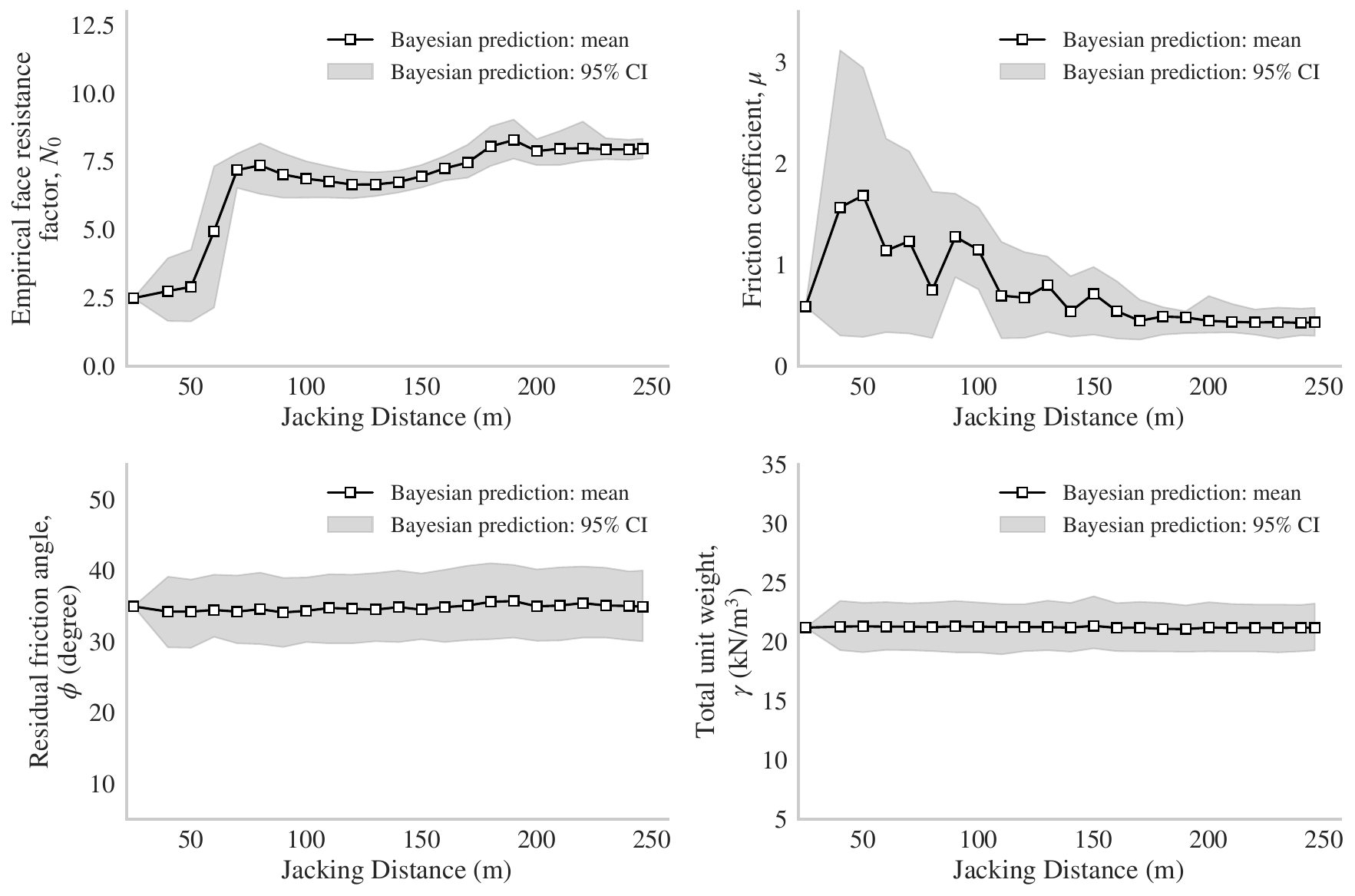}
    \caption{\normalsize \textrm{Evolution of the parameter estimates along the jacking distance for the Clearview Snohomish River Crossing project under the partial pooling strategy.}}
    \label{Evolution_CV_Partialpooling}
\end{figure*}
\endgroup
\begingroup
\figstarpos{t}
\begin{figure*}
    \begin{minipage}[t]{\columnwidth}
        \centering
        \figcapwidth{\linewidth}
        \includegraphics[height=0.855\linewidth]{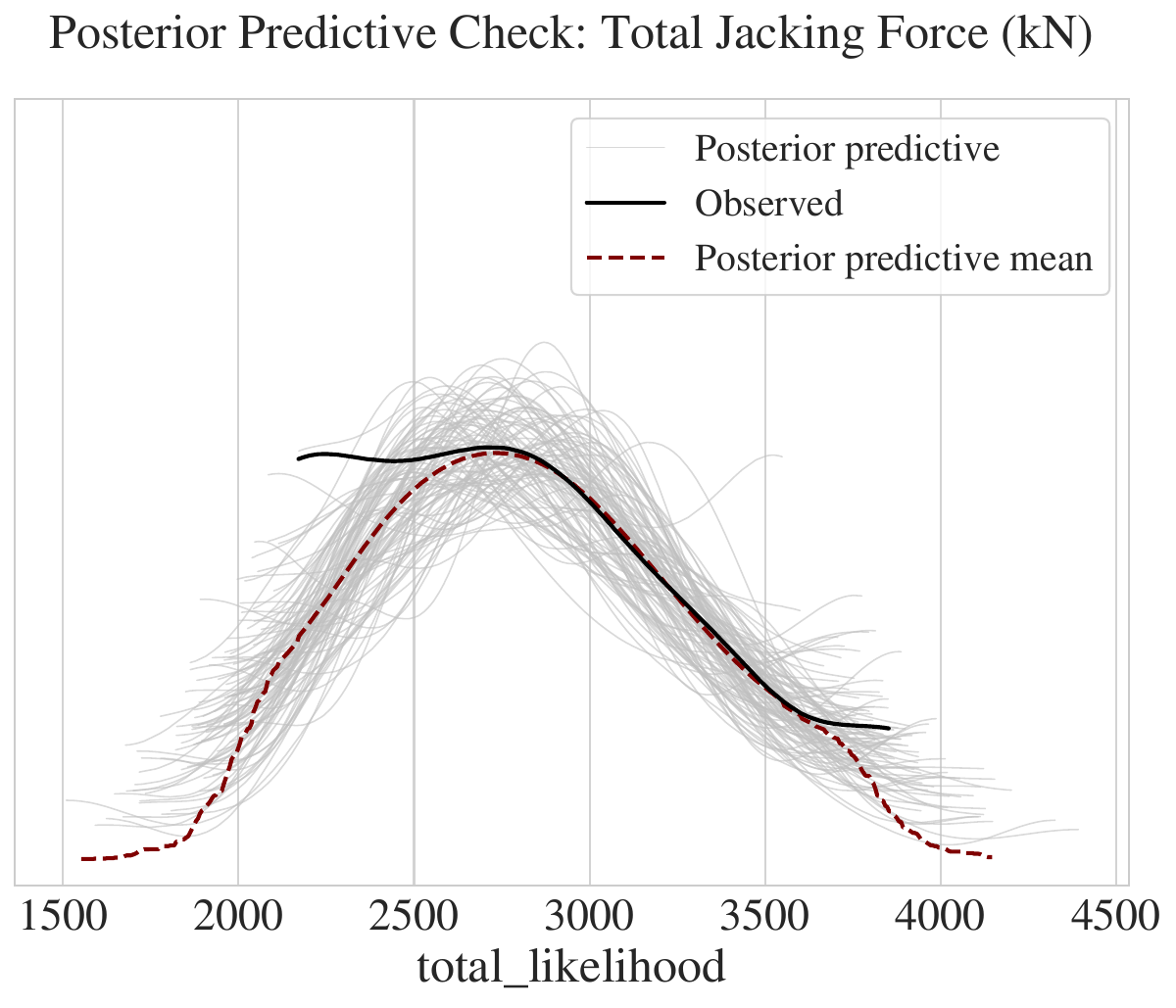}
        \caption{\normalsize \textrm{Posterior predictive check (PPC) of the total jacking force for the Houser Way Tunnel project under the non-pooling strategy.}}
        \label{PPC_Non_Total_ESI}
    \end{minipage}\hfill
    \begin{minipage}[t]{\columnwidth}
        \centering
        \figcapwidth{\linewidth}
        \includegraphics[height=0.855\linewidth]{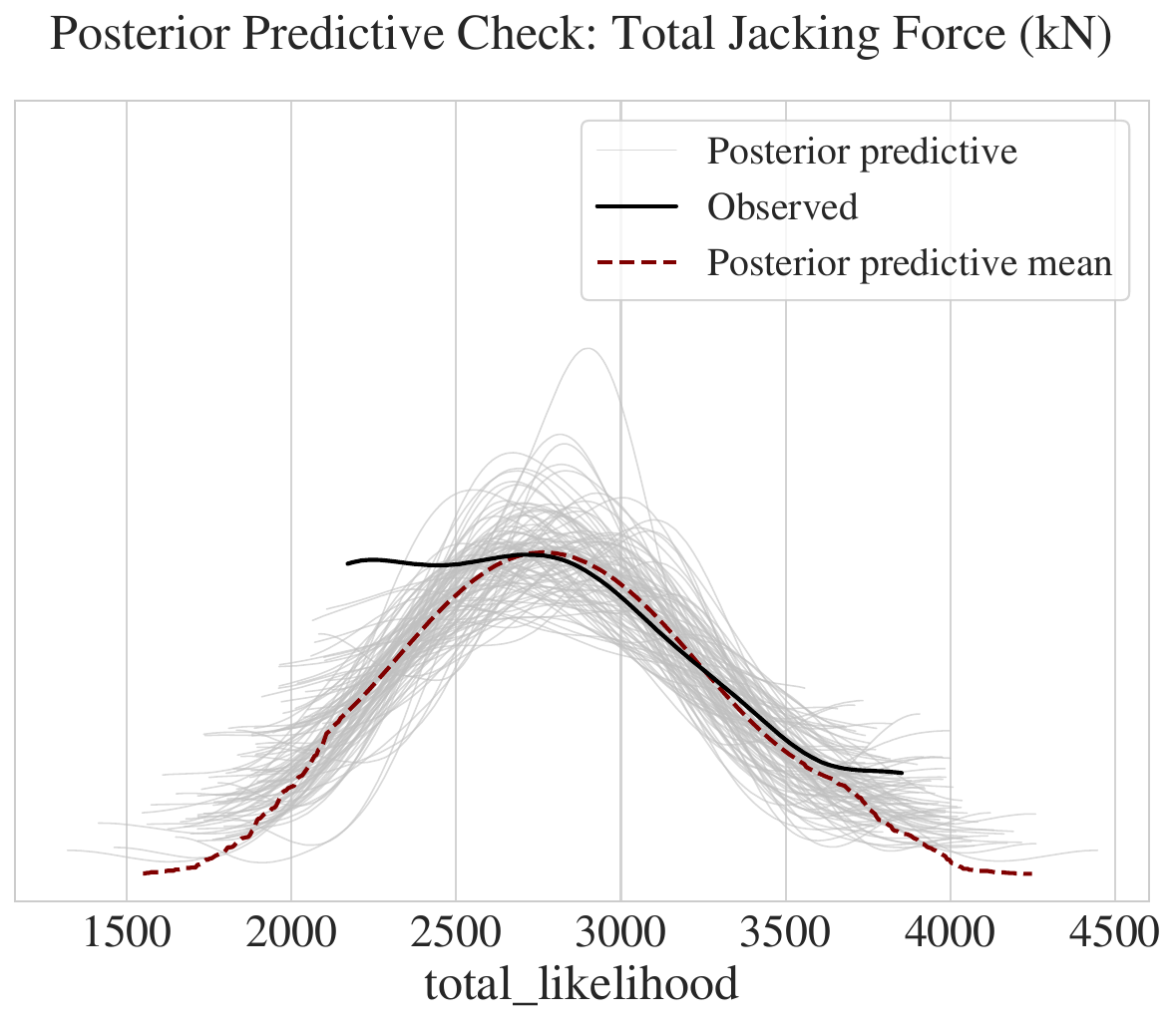}
        \caption{\normalsize \textrm{Posterior predictive check (PPC) of the total jacking force for the Houser Way Tunnel project under the partial pooling strategy.}}
        \label{PPC_Partial_Total_ESI}
    \end{minipage}
\end{figure*}
\endgroup
\begingroup
\figstarpos{p}
\begin{figure*}[h]
    \centering

    \begin{subfigure}[t]{0.78\linewidth}
        \centering
        \includegraphics[width=\linewidth]{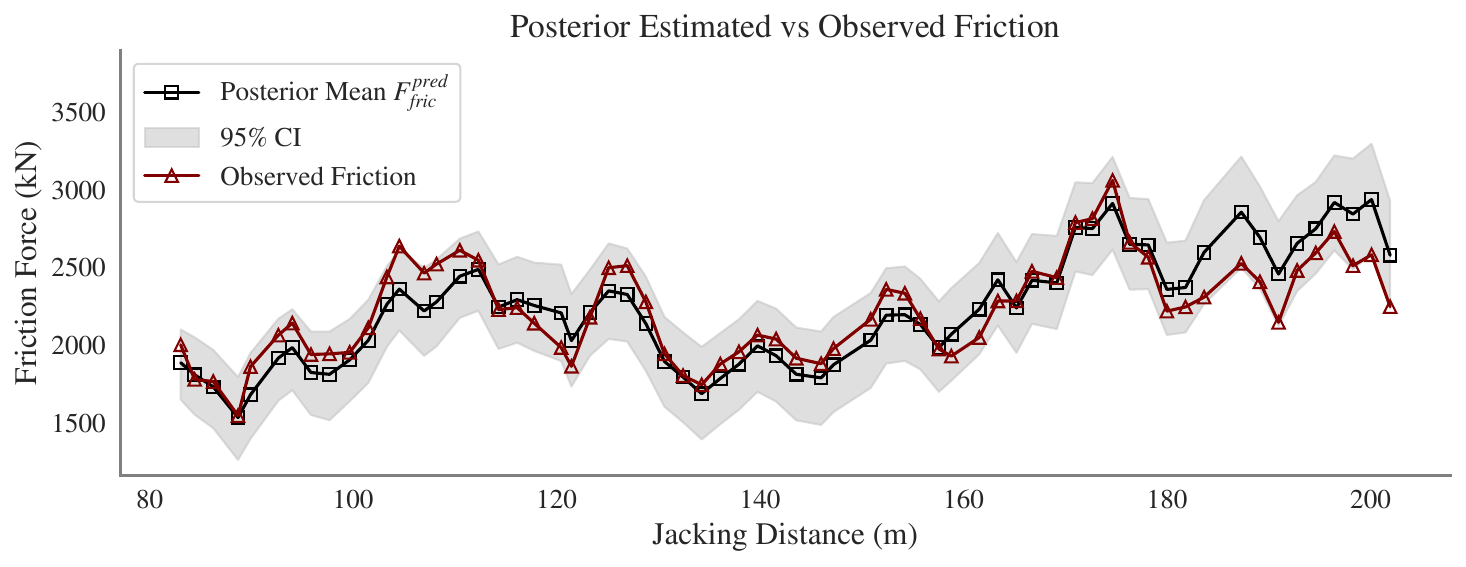}
        \phantomsubcaption
        \label{friction_non_ESI}
        {\small \textrm{(a)}}
    \end{subfigure}


    \begin{subfigure}[t]{0.78\linewidth}
        \centering
        \includegraphics[width=\linewidth]{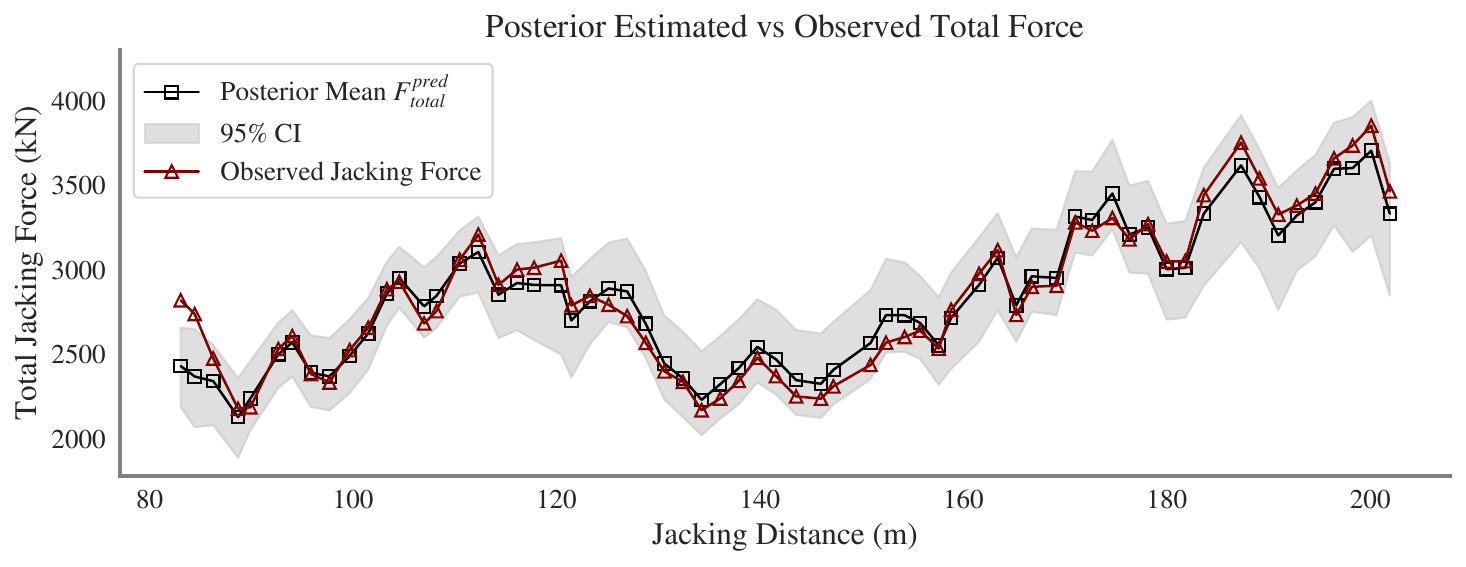}
        \phantomsubcaption
        \label{jacking_non_ESI}
        {\small \textrm{(b)}}
    \end{subfigure}

    \caption{\normalsize \textrm{Estimated forces and observed forces in the Houser Way Tunnel project under the non-pooling strategy: (a) friction force; (b) total jacking force.}}
    \label{posterior_estimation_non_ESI}
\end{figure*}
\begin{figure*}[!t]
    \centering
    \includegraphics[width=0.88 \linewidth]{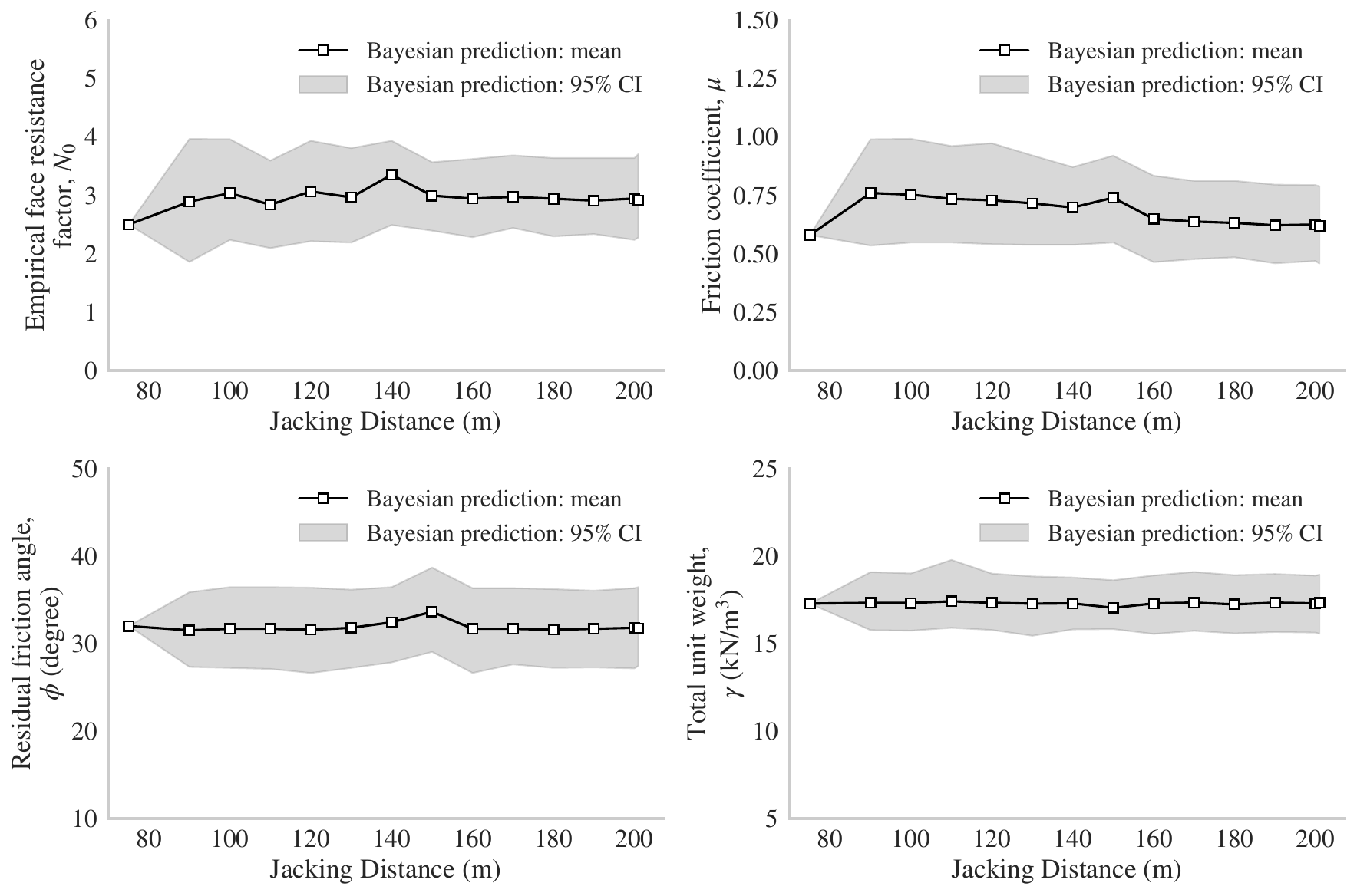}
    \caption{\normalsize \textrm{Evolution of the parameter estimates along the jacking distance for the Houser Way Tunnel project under the non-pooling strategy.}}
    \label{Evolution_ESI_Nonpooling}
\end{figure*}
\endgroup
\begingroup
\figstarpos{p}
\begin{figure*}[h]
    \centering

    \begin{subfigure}[t]{0.78\linewidth}
        \centering
        \includegraphics[width=\linewidth]{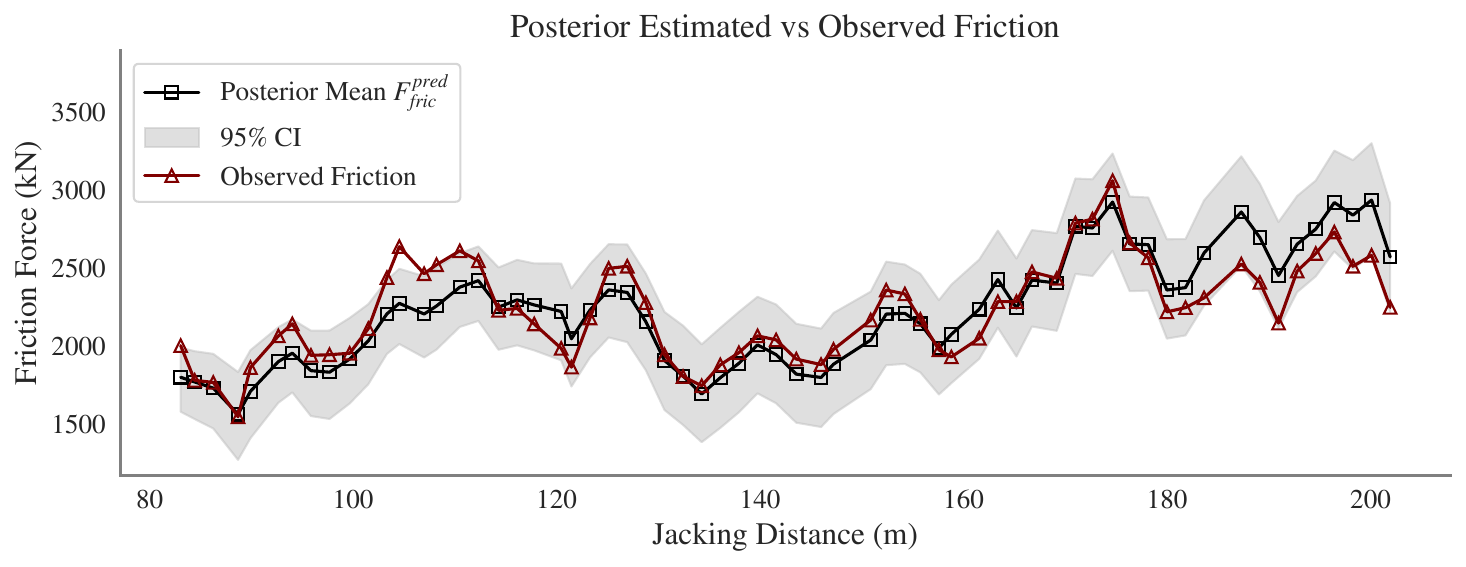}
        \phantomsubcaption
        \label{friction_partial_ESI}
        {\small \textrm{(a)}}
    \end{subfigure}


    \begin{subfigure}[t]{0.78\linewidth}
        \centering
        \includegraphics[width=\linewidth]{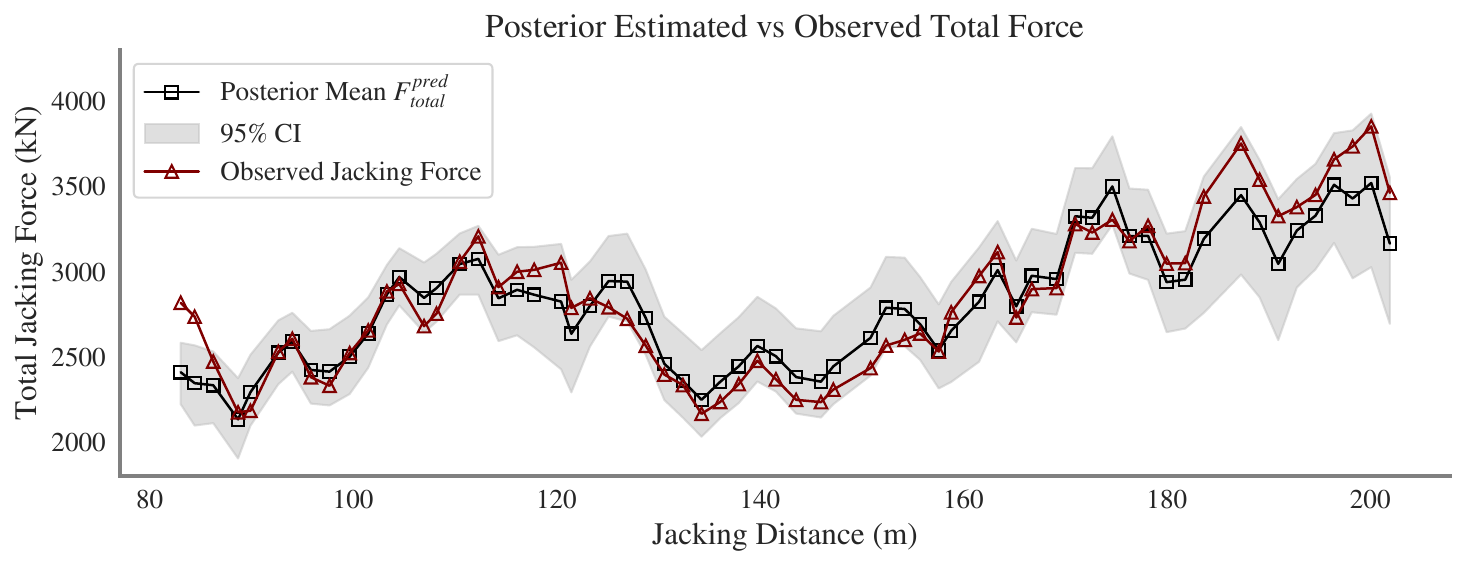}
        \phantomsubcaption
        \label{jacking_partial_ESI}
        {\small \textrm{(b)} }
    \end{subfigure}

    \caption{\normalsize \textrm{Estimated forces and observed forces in the Houser Way Tunnel project under the partial pooling strategy: (a) friction force; (b) total jacking force.}}
    \label{posterior_estimation_partial_ESI}
\end{figure*}
\begin{figure*}[!t]
    \centering
    \includegraphics[width=0.88\linewidth]{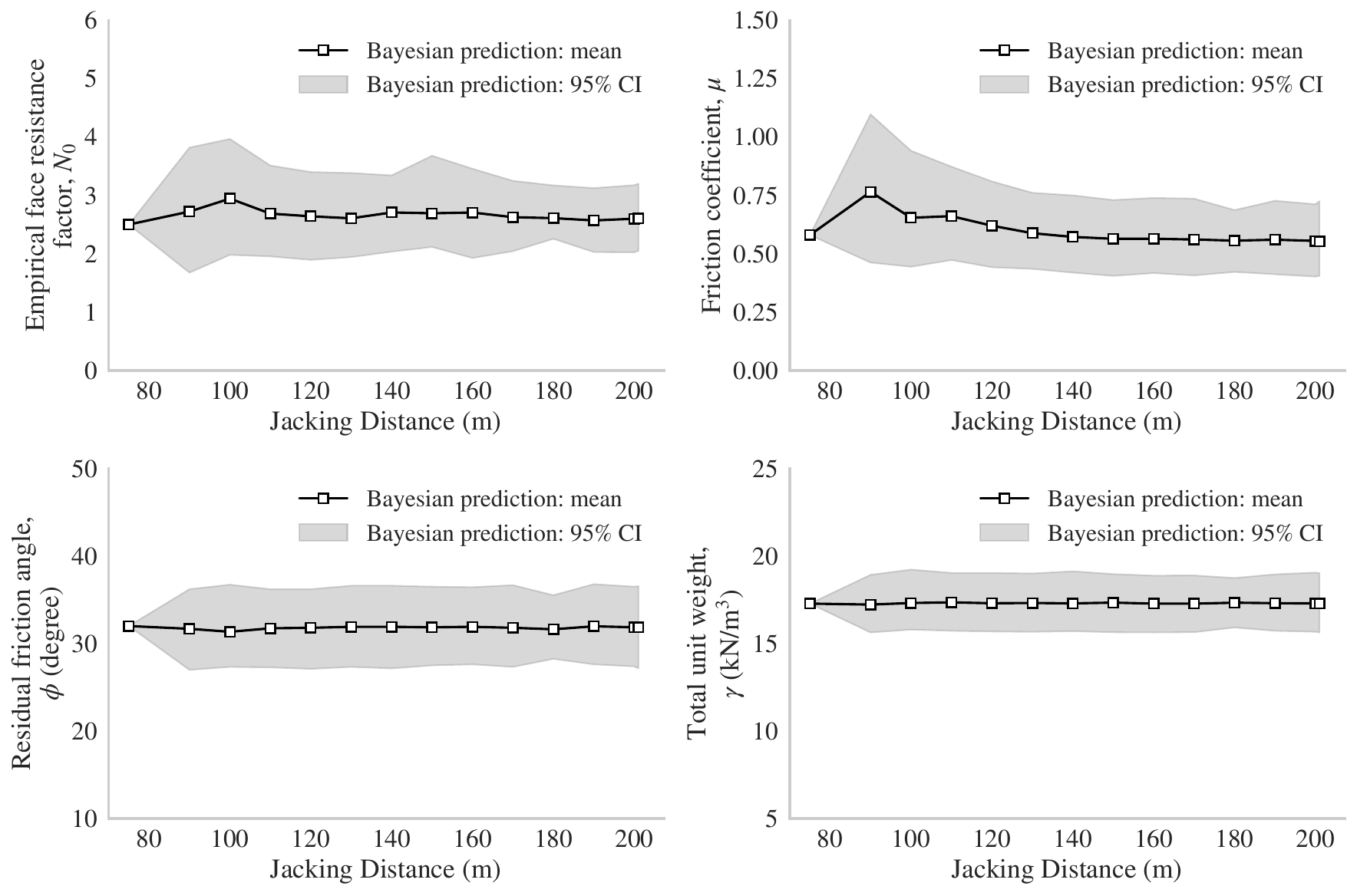}
    \caption{\normalsize \textrm{Evolution of the parameter estimates along the jacking distance for the Houser Way Tunnel project using the partial pooling strategy.}}
    \label{Evolution_ESI_Partialpooling}
\end{figure*}
\endgroup
Figure \blueeqref{Evolution_CV_Nonpooling} shows the inferred evolution of the empirical face resistance factor $N_0$ with increasing jacking distance. Estimates start from the initial value of 2.5 and progressively stabilize around 8.0. As described in Section \blueeqref{deterministic}, the empirical formulation in Eq. \blueeqref{4} was derived for horizontal drives and relates $N_0$ to soil type alone, with typical values of approximately 1.0 for clayey soils, 2.5 for sandy soils, and 3.0 for gravelly soils \citeblue{stein1989microtunnelling,japan2000pipe,shou2010frictional}. In the Clearview Snohomish River Crossing project, however, the second drive was realigned at an inclined angle to avoid boulders and wood debris encountered during the failed first attempt (Fig. \blueeqref{clearview2002}). This result indicates that standard empirical factors require additional calibration to account for alignment effects. For the residual friction coefficient $\mu$, the inferred values exhibit an initial increase followed by a gradual decrease and eventual stabilization around 0.58, close to the site investigation value of 0.59, with an overall trend of narrowing 95\% credible intervals as more data become available. A localized widening of the credible interval is observed near 180 meters, which coincides with the sudden change in total jacking forces at that location (Fig. \blueeqref{jacking_non_cv}). This behavior demonstrates that the Bayesian framework not only refines parameter estimates and reduces uncertainty as information accumulates, but is also sensitive to abrupt variations along the drive. The residual friction angle $\phi$ and total unit weight $\gamma$ remain stable and consistent with the site investigation values of approximately 35$^\circ$ and 21 kN/m$^3$ throughout the inference process, respectively (Fig. \blueeqref{Evolution_CV_Nonpooling}). Within the joint multivariate normal formulation in log space, the updates of the four soil parameters are coupled through the covariance, and the much smaller COVs of $\phi$ and $\gamma$ (0.075 and 0.05) relative to $\mu$ (0.86) and $N_0$ (0.2) keep their inference stable throughout the drive.



\subsubsection{Partial Pooling Strategy}
As shown in Fig. \blueeqref{dual_layer_partialpooling}, the partial pooling strategy models the lubrication forces at all locations as samples drawn from a common distribution, which allows localized variability while sharing information across the entire drive. Figure \blueeqref{posterior_estimation_partial_cv} compares the model predictions with the observations for both likelihood layers over the full drive length, using the estimated mean and 95\% credible interval. The predicted friction force (Fig. \blueeqref{friction_partial_cv}) and total jacking force (Fig. \blueeqref{jacking_partial_cv}) both follow the field measurements and capture the overall trends and key fluctuations, with moderate smoothing introduced by the shared statistical structure. For the total jacking force, the model achieves an nRMSE of 7.8\% and an $R^2$ value of 92.3\%, indicating that it effectively captures variations in the observed jacking forces. The posterior predictive check in Fig. \blueeqref{PPC_Partial_Total_CV} further shows that the model reproduces the distributional shape of the jacking force data, with the predictive mean closely tracking the empirical density and the predictive ensemble covering the observations.

\begingroup
\tableinfigureorder
\begin{table*}[!t]
    \centering
    {\fontfamily{ptm}\selectfont
    \caption{\normalsize \textrm{Initial values and inferred estimates under the non-pooling and partial pooling strategies for the two projects}}
    \label{Table1}\label{Table2}
    \renewcommand{\arraystretch}{1.2}
    \begin{adjustbox}{max width=\textwidth}
    \begin{tabular}{lcccccc}
        \toprule
        & \multicolumn{3}{c}{\textbf{Clearview}} & \multicolumn{3}{c}{\textbf{Houser Way}} \\
        \cmidrule(lr){2-4} \cmidrule(lr){5-7}
        \textbf{Parameter}
            & \textbf{Initial} & \textbf{Non-pooling} & \textbf{Partial pooling}
            & \textbf{Initial} & \textbf{Non-pooling} & \textbf{Partial pooling} \\
        \midrule
        Residual friction angle $\phi$ (\si{\degree})
            & 35.0 & 35.5 & 35.5 & 32.0 & 31.7 & 31.8 \\
        Total unit weight $\gamma$ (\si{kN/m^3})
            & 21.2 & 21.3 & 21.4 & 17.2 & 17.3 & 17.4 \\
        Empirical face resistance factor $N_0$
            & 2.5 & 8.0 & 7.9 & 2.5 & 2.6 & 2.8 \\
        Interface friction coefficient $\mu$
            & 0.59 & 0.58 & 0.43 & 0.58 & 0.59 & 0.55 \\
        Model and measurement error $\epsilon$ (kN)
            & 100 & 112 & 170 & 100 & 120 & 150 \\
        $R^2$ (total jacking force)
            & -- & 95.6\% & 92.3\% & -- & 93.9\% & 86.3\% \\
        nRMSE (total jacking force)
            & -- & 5.3\% & 7.8\% & -- & 2.9\% & 4.5\% \\
        \bottomrule
    \end{tabular}
    \end{adjustbox}
    }
\end{table*}
\endgroup

Figure \blueeqref{Evolution_CV_Partialpooling} shows the inferred evolution of the empirical face resistance factor $N_0$ under the partial pooling strategy. The estimates start from the initial value of 2.5 and gradually increase, stabilizing around 7.9. This trend is consistent with the non-pooling results (Fig. \blueeqref{Evolution_CV_Nonpooling}) and supports the robustness of the inference. The upward adjustment of $N_0$ is attributed to the inclined alignment of the second drive, as discussed in Section \blueeqref{nonpoolingcv_project}.
The inferred residual friction coefficient $\mu$ exhibits initial oscillations under the partial pooling strategy, which we attribute to the global distribution that distinguishes partial pooling from the non-pooling strategy (Fig. \blueeqref{Evolution_CV_Nonpooling}). At the early stage of the drive, the limited data likely do not provide enough information, and the observations drive the estimate in one direction while the global distribution pulls it back. As the jacking distance increases and additional observations are incorporated, the estimates become progressively more stable and converge toward approximately 0.43, 
which suggests that the accumulated observations come to dominate the inference over the initial distribution. The associated 95\% credible interval narrows with increasing data, indicating improved confidence in the estimate. The residual friction angle $\phi$ and total unit weight $\gamma$ remain stable and consistent with the site investigation values of approximately 35$^\circ$ and 21 kN/m$^3$, respectively, throughout the inference process, as in the non-pooling results.

\subsection{Houser Way Tunnel}
The Houser Way project was part of a wastewater pipeline replacement initiative commissioned by the Department of Natural Resources Wastewater Treatment Division of King County, Washington. Located in Renton along the south shore of Lake Washington, the project was undertaken to replace a sewer pipeline damaged during the 1954 earthquake due to liquefiable soils in the area, and the Houser Way segment involved installation of approximately 206 meters of pipeline using microtunneling in a single drive. The tunnel was constructed with Packerhead concrete pipe with an outer diameter of 2.22 meters. A Lovat MTS microtunneling machine with a shield diameter of 2.25 meters was used, resulting in an intentional overcut of 0.03 meters. Subsurface conditions at tunnel elevation, based on the site investigation boreholes (Fig. \blueeqref{Borehole_Combined}), indicate predominantly sandy soils, and an empirical face resistance factor of $N_0 = 2.5$ was accordingly adopted as the initial value for this case study.

\subsubsection{Non-pooling Strategy}

Figure \blueeqref{posterior_estimation_non_ESI} compares the model predictions with the observations for both likelihood layers. The predicted friction force (Fig. \blueeqref{friction_non_ESI}) and total jacking force (Fig. \blueeqref{jacking_non_ESI}) closely follow the observed measurements throughout the drive. This agreement is further supported by the posterior predictive check in Fig. \blueeqref{PPC_Non_Total_ESI}, which shows that the distribution of model-predicted total jacking forces captures the observed distribution. Quantitatively, the model achieves an $R^2$ value of 93.9\% and an nRMSE of 2.9\% for the total jacking force, demonstrating the ability of the dual-layer framework to reproduce observed variability while maintaining low prediction error.

Figure \blueeqref{Evolution_ESI_Nonpooling} presents the inferred evolution of the model parameters under the non-pooling strategy. The empirical face resistance factor $N_0$ exhibits a gradual increase with minor fluctuations between approximately 100 meters and 140 meters, before stabilizing around 2.6. The interface friction coefficient $\mu$ increases slightly at the beginning of the drive and then decreases as additional data are incorporated, converging near 0.59 after approximately 160 meters. Both the residual friction angle $\phi$ and the total unit weight $\gamma$ remain stable throughout the drive and consistent with the site investigation values. Notably, small shifts in multiple parameter trajectories are observed near 140 m, coinciding with the increase in jacking forces shown in Fig. \blueeqref{jacking_non_ESI}, which highlights the model's sensitivity to localized changes in tunneling conditions.

\subsubsection{Partial Pooling Strategy}
Figure \blueeqref{posterior_estimation_partial_ESI} compares the model predictions with the observations for both likelihood layers under the partial pooling strategy. The predicted friction force (Fig. \blueeqref{friction_partial_ESI}) and total jacking force (Fig. \blueeqref{jacking_partial_ESI}) follow the observed measurements along the drive, with larger deviations than under the non-pooling strategy. For the total jacking force, the model achieves an $R^2$ value of 86.3\% and an nRMSE of 4.5\%. The posterior predictive check in Fig. \blueeqref{PPC_Partial_Total_ESI} further shows that the observed distribution lies within the spread of simulated outcomes, indicating that the model captures the overall trend and variability of the data. The broader predictive spread and slight misalignment in the density tails suggest that partial pooling introduces additional smoothing, which reduces sensitivity to localized variations along the drive.

Figure \blueeqref{Evolution_ESI_Partialpooling} presents the inferred parameter evolution under the partial pooling strategy. The empirical face resistance factor $N_0$ and the residual friction coefficient $\mu$ both exhibit slight increases at the beginning of the drive and gradually converge as more observations are incorporated, stabilizing around 2.8 and 0.55, respectively. The residual friction angle $\phi$ and the total unit weight $\gamma$ remain stable throughout the drive and consistent with the site investigation values.

\begingroup
\figstarpos{t}
\begin{figure*}[!t]
    \centering
    \begin{subfigure}[t]{0.8\linewidth}
        \centering
        \includegraphics[width=\linewidth]{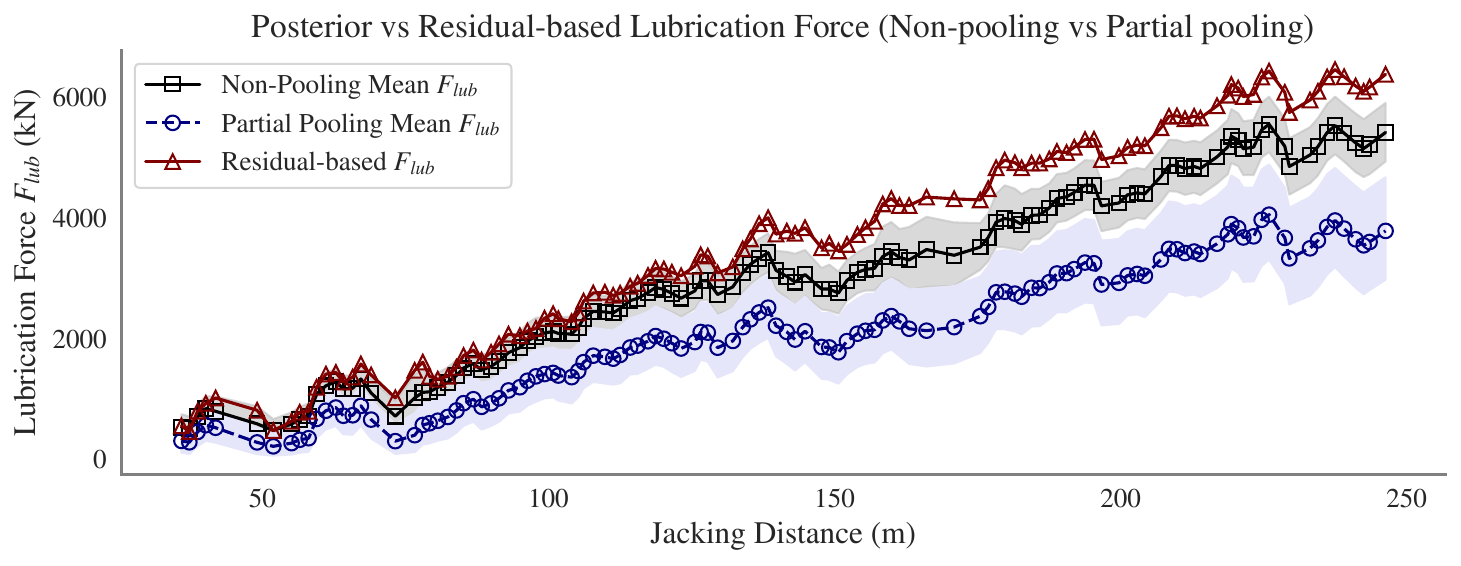}
        \phantomsubcaption
        \label{lubrication_estimation_comparison_cv}
        {\small \textrm{(a)}}
    \end{subfigure}

    \begin{subfigure}[t]{0.8\linewidth}
        \centering
        \includegraphics[width=\linewidth]{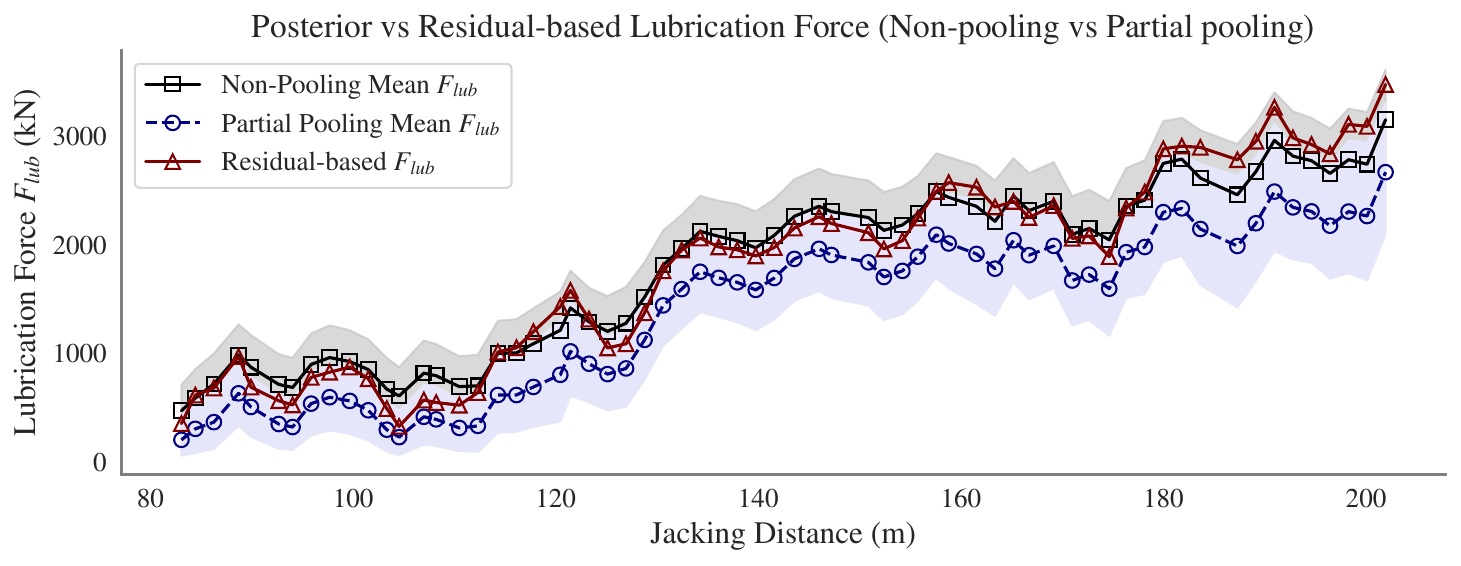}
        \phantomsubcaption
        \label{lubrication_estimation_comparison_ESI}
        {\small \textrm{(b)}}
    \end{subfigure}

    \caption{\normalsize \textrm{Estimated lubrication forces under the non-pooling and partial pooling strategies, compared against residual-based estimates: (a) Clearview Snohomish River Crossing project; (b) Houser Way Tunnel project.}}
    \label{lubrication_estimation_comparison}
\end{figure*}
\endgroup
\begingroup
\figstarpos{t}
\begin{figure*}[!t]
    \centering
    \begin{subfigure}[t]{0.49\linewidth}
        \centering
        \includegraphics[width=\linewidth]{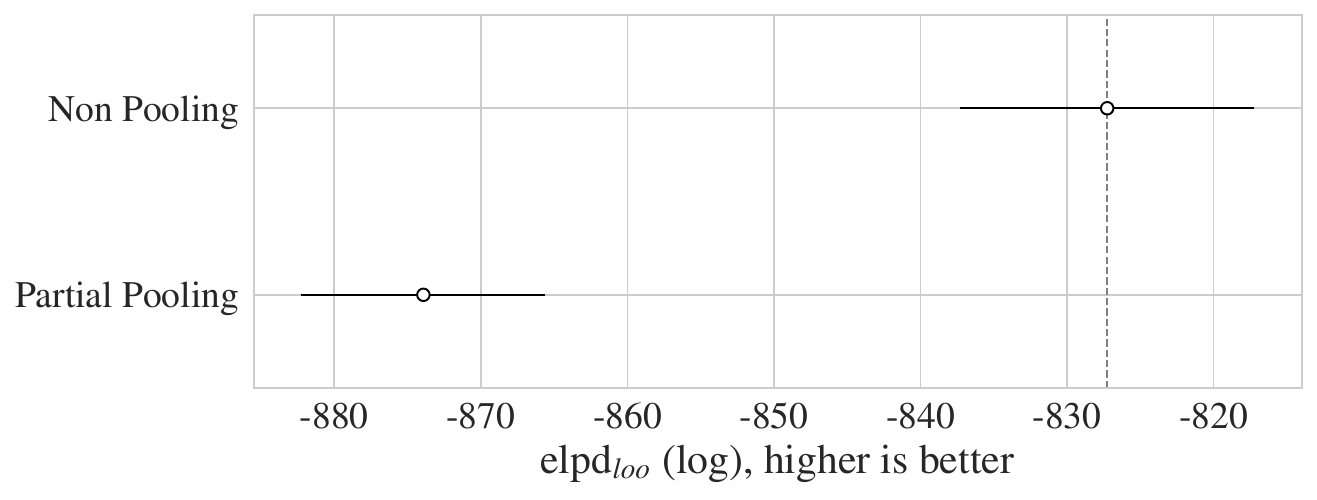}
        \phantomsubcaption
        \label{model_comparison_cv}
        \vspace{2pt}
        {\small \textrm{(a)}}
    \end{subfigure}
    \hfill
    \begin{subfigure}[t]{0.49\linewidth}
        \centering
        \includegraphics[width=\linewidth]{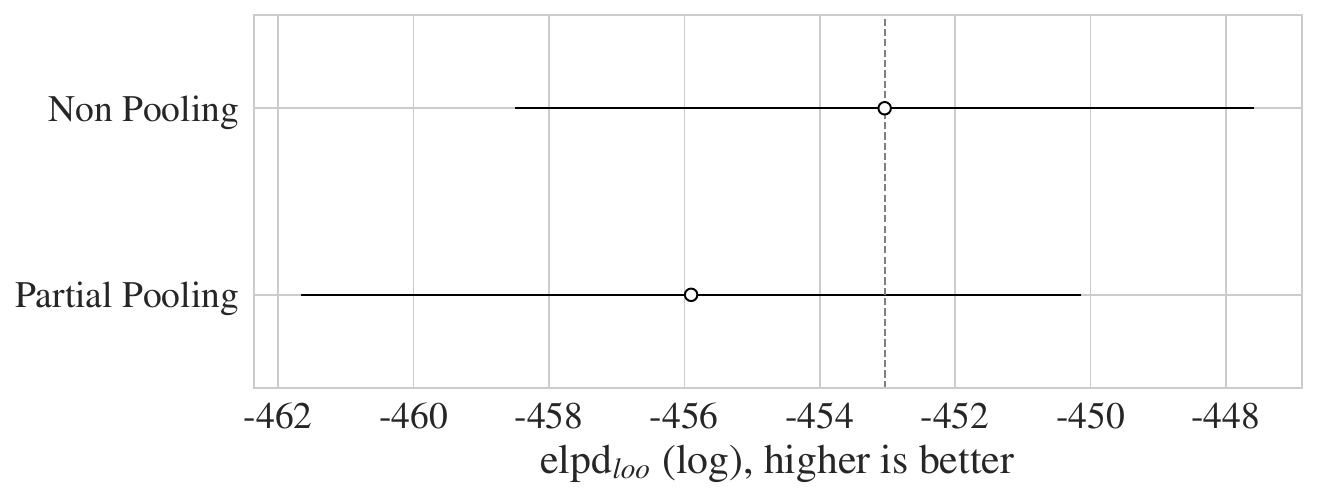}
        \phantomsubcaption
        \label{model_comparison_ESI}
        \vspace{2pt}
        {\small \textrm{(b)}}
    \end{subfigure}
    \caption{\normalsize \textrm{Model comparison using leave-one-out cross-validation (LOO): (a) Clearview Snohomish River Crossing project; (b) Houser Way Tunnel project.}}
    \label{model_comparison}
\end{figure*}
\endgroup

\subsection{Comparison of Pooling Strategies}\label{modelcomparison}
The two pooling strategies implemented within the dual-layer framework, non-pooling and partial pooling, both exhibit strong predictive capability in the two projects. As shown in Figs. \blueeqref{posterior_estimation_non_cv} and \blueeqref{posterior_estimation_partial_cv} for the Clearview project and Figs. \blueeqref{posterior_estimation_non_ESI} and \blueeqref{posterior_estimation_partial_ESI} for the Houser Way project, the predicted total jacking forces and friction components align well with the observed measurements, with estimated means closely tracking the field data and 95\% credible intervals providing appropriate uncertainty bounds. In addition, the posterior predictive checks indicate that both models reproduce the overall distribution of the observed total jacking forces, supporting their reliability in capturing global trends.

Differences between the two strategies become more apparent when examining the evolution of inferred parameters. In the Clearview project, the two strategies agree on the face resistance factor $N_0$, the residual friction angle $\phi$ and the total unit weight $\gamma$, and the difference is concentrated in the residual friction coefficient $\mu$ (Figs. \blueeqref{Evolution_CV_Nonpooling} and \blueeqref{Evolution_CV_Partialpooling}). This concentration is attributed to the large COV of $\mu$, which dominates the frictional resistance compared with $\phi$ and $\gamma$ and is more affected by lubrication than $N_0$ in the face resistance. Under the non-pooling strategy, $\mu$ rises at the start of the drive and then decreases gradually toward a stable value. Under the partial pooling strategy, it exhibits greater oscillation between approximately 50 meters and 170 meters of drive length. We attribute this difference to the global distribution in the partial pooling formulation, which the non-pooling strategy does not contain. Over this part of the drive, the data likely do not yet provide enough information, and the observations drive the estimate in one direction while the global distribution pulls it back. The same structure introduces additional regularization and can dampen the model's responsiveness to localized variations. The lower $R^2$ value obtained with partial pooling further supports this interpretation, as it indicates reduced ability to capture local fluctuations compared to the non-pooling model.
A similar pattern appears in the Houser Way project. The non-pooling model captures localized variations in jacking forces, such as the changes observed near 140 m along the drive, whereas the partial pooling formulation produces smoother and less responsive parameter trajectories, consistent with its regularizing structure (Figs. \blueeqref{Evolution_ESI_Nonpooling} and \blueeqref{Evolution_ESI_Partialpooling}). This behavior is reflected in the posterior predictive checks, where broader density tails under partial pooling indicate additional smoothing and reduced sensitivity to local fluctuations.

Accurate estimation of latent lubrication forces is a central objective of this study, which makes the differences in lubrication inference particularly important. As shown in Figs. \blueeqref{lubrication_estimation_comparison_cv} and \blueeqref{lubrication_estimation_comparison_ESI}, the non-pooling strategy produces lubrication force estimates that align more closely with the residual-based lubrication estimates in both projects, whereas the partial pooling model underestimates them. We attribute this to the flexibility of the non-pooling strategy, which infers the lubrication force at each location independently and can follow local variations in lubrication along the drive, whereas the regularization in partial pooling constrains these variations. These differences are confirmed quantitatively. As summarized in Table \blueeqref{Table1}, the non-pooling model achieves higher $R^2$ values and lower nRMSE than the partial pooling strategy in both projects, indicating improved predictive accuracy and stronger capability to capture variations. The full distributions of the inferred parameters are shown in Appendix~\blueeqref{parameter_distributions}.
Model comparison based on leave-one-out cross-validation (LOO), shown in Fig. \blueeqref{model_comparison}, further indicates that the non-pooling approach attains higher expected log pointwise predictive density ($elpd_{\text{loo}}$), where larger values correspond to better out-of-sample predictive performance. The advantage is more evident in the Clearview project, which likely reflects the inclined alignment of that drive, as indicated by the inferred $N_0$.

Both strategies are effective for modeling the latent lubrication force within the dual-layer framework. In the two projects studied here, the non-pooling model exhibits superior performance relative to the partial pooling approach, which we attribute to two main factors. First, as discussed above, the non-pooling strategy estimates each location independently and has the flexibility to capture localized behavior driven by operator actions, construction practices, and site-specific geotechnical conditions, whereas the regularization in partial pooling can impose excessive smoothing. Second, partial pooling imposes an additional hierarchical layer, in which the estimates at individual locations are constrained by a global distribution whose mean and variance are also unknown and estimated from the same data, and it likely introduces additional uncertainty to the lubrication forces. However, when observations are sparse or noisy, the independent estimates of the non-pooling strategy have no shared structure to stabilize them and can follow the noise, and the regularization of partial pooling becomes an advantage.

\section{Discussion}\label{discussion}
In this study, lubrication is introduced as a latent variable within a dual-layer Bayesian inverse inference framework, which enables native soil properties to be inferred from MTBM data for subsurface characterization in lubricated drives. The dual-layer structure incorporates two likelihood components: frictional resistance and total jacking forces (Eqs. \blueeqref{14} and \blueeqref{15}). By explicitly including frictional resistance as an additional observational constraint, the dual-layer formulation separates soil–pipe interaction, face resistance, and lubrication contributions, which constrains the ill-posed inverse problem and supports parameter identifiability and physically consistent inference. In the synthetic evaluation, the inferred lubrication forces and friction coefficient follow their true values along the drive (Figs. \blueeqref{FlubCoVBand} and \blueeqref{mu}). In the two field projects, the framework reproduces the measured total jacking forces with high accuracy and yields stable and physically consistent parameter estimates under both strategies (Table \blueeqref{Table1}).

In our dual-layer framework, the inference is informed by the observations, which is supported by a sensitivity check on the initial distributions in Appendix~\blueeqref{sensitivity}. In the Clearview project, the face resistance factor $N_0$ starts from the initial value of 2.5 and moves to approximately 8 under both strategies, far beyond the range covered by its initial distribution (Table \blueeqref{Table1}), which demonstrates that the accumulated observations dominate the inference. For practice, this result indicates that standard empirical factors require additional calibration to account for alignment effects, as the empirical values of $N_0$ were derived for horizontal drives and relate $N_0$ to soil type alone, whereas the second Clearview drive was realigned at an inclined angle.

Two latent-variable assumptions, non-pooling and partial pooling, are proposed in this study to model the unobserved lubrication force, and both are effective within the dual-layer framework. In the two projects, the non-pooling formulation achieves better performance, as evidenced by higher $R^2$, lower nRMSE, and higher $elpd_{\text{loo}}$ values (Table \blueeqref{Table1} and Fig. \blueeqref{model_comparison}), and the advantage is more evident in the inclined Clearview drive. As discussed in Section \blueeqref{modelcomparison}, the non-pooling strategy infers the lubrication force at each location independently, which gives it the flexibility to capture localized variability associated with operator behavior, construction practices, and site-specific geotechnical conditions. The partial pooling strategy constrains the estimates at individual locations through a global distribution whose mean and variance are estimated from the same data, which introduces regularization and likely adds uncertainty to the lubrication forces in these two drives. This regularization becomes an advantage when observations are sparse or noisy, where it stabilizes the estimates. The choice between the two strategies should therefore follow the conditions of the drive and the data available.

The proposed framework is generalizable across microtunneling projects. It is built on the force components common to every drive, the face resistance and the pipe–soil friction, and project-specific information enters only through the drive geometry and the initial distributions. The same formulation was applied to the Clearview and Houser Way projects, which differ in pipe diameter, pipe material, alignment, and lubricated length, and it performed consistently in both. The formulation also covers unlubricated drives, for which the lubrication force is set to zero and the framework reduces to the unlubricated formulation in Eq. \blueeqref{1} \citeblue{peng2025mwd,peng2026sequential}.

The proposed framework has several limitations. First, hybrid drives that contain both lubricated and unlubricated segments remain challenging. The lubrication force is modeled as strictly positive at every location, which assigns lubrication to the unlubricated segments, and such a drive needs to be divided into segments in advance. Second, the framework requires measurements of frictional resistance and steering pressures in addition to total jacking forces, and without them it reduces to a single-layer formulation and loses the constraint provided by the friction layer (Appendix~\blueeqref{single_vs_dual_layer}). Third, the initial distributions of the lubrication force are estimated from early-stage data and cannot be reliably specified at the very beginning of a project. Fourth, the Bayesian inference relies on MCMC sampling, which is computationally expensive and limits rapid real-time use. Finally, the estimates oscillate during the early part of a drive before they stabilize, and these oscillations may obscure or mimic genuine anomalies.

These limitations motivate future work in several directions. (1) \textit{Anomaly detection.} The framework shows potential for anomaly detection \citeblue{zhang2026adverse}, since sudden changes in ground conditions or equipment behavior can manifest as shifts in inferred parameters. (2) \textit{Surrogate models with physics-informed constraints for real-time inference.} Physics-informed machine learning approaches, such as PINNs and multiphysics probabilistic models, offer a means to embed physical constraints directly into the inference process, improving robustness and identifiability \citeblue{raissi2019physics,mccabe2023multiple,physicsdataTBMattitude}, and surrogate models built on these approaches support real-time use and the extension to hybrid drives. (3) \textit{LLM-based forecasting.} Large language models (LLMs) may serve as reasoning engines to support forecasting and real-time interpretation of MTBM operational data and adaptive specification of initial distributions at the start of a project \citeblue{brown2020language,vaswani2017attention,erfani2026multimodal}. Integrating these emerging techniques with the proposed Bayesian framework could further expand its applicability and support more comprehensive decision-making in microtunneling operations.

\section{Conclusions}\label{conclusions}
In this paper, we present a generalizable dual-layer Bayesian inverse inference framework using latent variable modeling to characterize subsurface conditions through the inference of geotechnical properties in lubricated microtunneling. The framework explicitly models lubrication forces as latent variables using two strategies: non-pooling and partial pooling. It incorporates both total jacking forces and frictional resistance to formulate dual likelihood functions, which enables separation of soil resistance from bentonite effects and provides physically consistent inference of the soil properties that govern the face resistance and the pipe–soil friction under lubricated conditions.

On synthetic data, the framework recovers the known soil parameters and lubrication forces when lubrication is treated as unobserved. The field evaluations on two documented microtunneling projects demonstrate that the dual-layer framework is able to infer stable and physically consistent soil properties informed by the observations and to reproduce the observed jacking forces accurately. We also examine the limitations of the framework and propose future directions on anomaly detection, surrogate models with physics-informed constraints for real-time inference, and LLM-based forecasting.

\section*{Data availability}
\noindent
The field monitoring records and site-investigation data used in this study were obtained from industry project partners and are subject to confidentiality
restrictions, so they cannot be made publicly available. The synthetic datasets and inference code are available from the corresponding author on reasonable request.
\section*{CRediT authorship contribution statement}
\noindent
\textbf{Honglai Peng:} Conceptualization, Methodology, Software, Formal analysis,
Investigation, Data curation, Visualization, Writing -- original draft.
\textbf{Rodrigo Borela:} Conceptualization, Validation, Supervision, Writing -- review \& editing.
\textbf{Kimberlie Staheli:} Resources, Data curation, Writing -- review \& editing.
\textbf{J. David Frost:} Conceptualization, Supervision, Funding acquisition,
Project administration, Writing -- review \& editing.

\section*{Acknowledgements}
\noindent
The findings presented in this manuscript are based on work supported in part by the US National Science Foundation through PTE Federal Award No. EEC-1449501. Any opinions, findings, and conclusions or recommendations expressed in this material are those of the authors and do not necessarily reflect the views of the National Science Foundation. Additional funding was provided by the Elizabeth and Bill Higginbotham Professorship in the School of Civil and Environmental Engineering at Georgia Tech.

\section*{Declaration of generative AI and AI-assisted technologies in the manuscript preparation process}
\noindent
During the preparation of this work, the authors used ChatGPT and Claude to assist with rephrasing and to improve the clarity and readability of the manuscript. After using these tools, the authors reviewed and edited the content as needed and take full responsibility for the content of the published article.

\clearpage
\onecolumn
\appendix

\setcounter{figure}{0}   \renewcommand{\thefigure}{A\arabic{figure}}
\setcounter{table}{0}    \renewcommand{\thetable}{A\arabic{table}}
\setcounter{equation}{0} \renewcommand{\theequation}{A\arabic{equation}}

\section{Ablation Studies}
\label{ablation}

\subsection{Sensitivity Check on the Initial Distributions}
\label{sensitivity}
\begin{figure}[!htbp]
    \centering
    \includegraphics[width=0.9\textwidth]{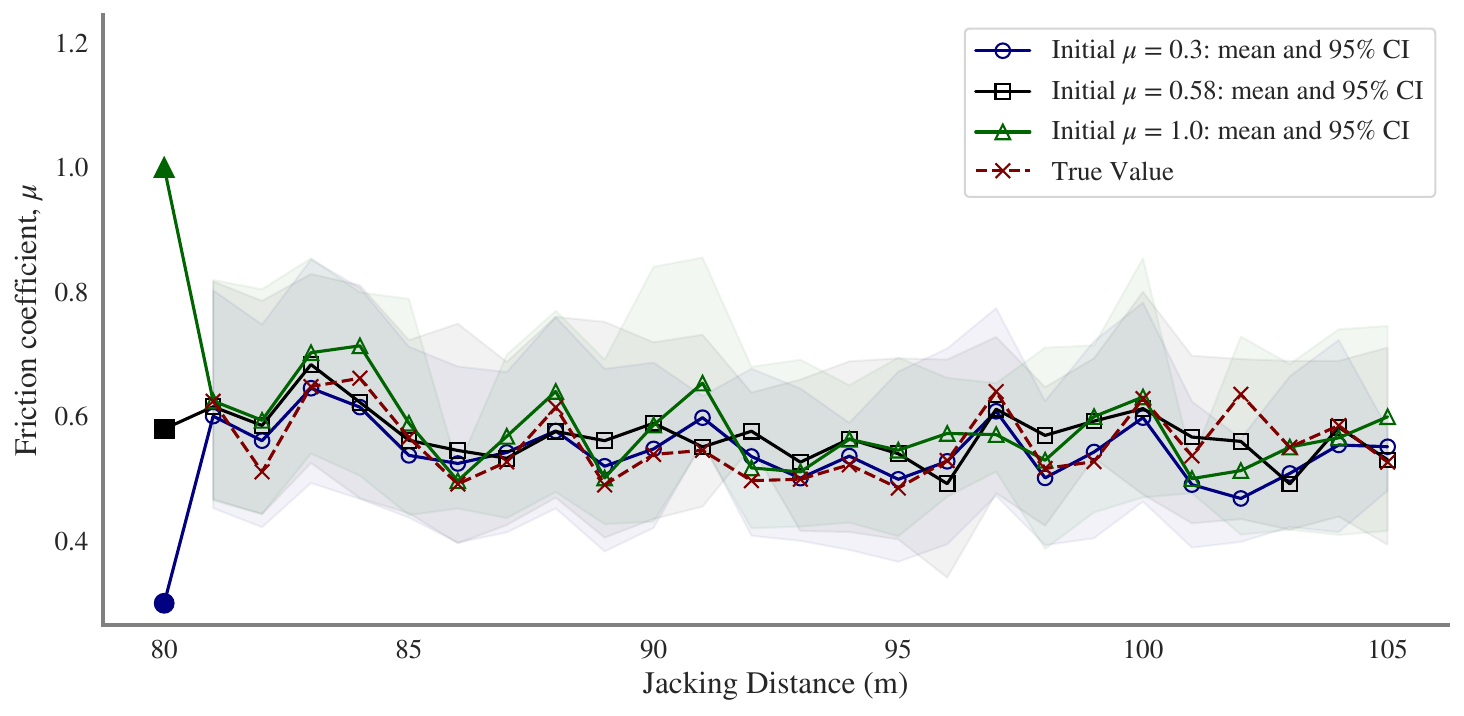}
    \caption{\normalsize \textrm{Evolution of the inferred $\mu$ along the jacking distance for initial means of $0.3$, $0.58$, and $1.0$.}}
    \label{sensitivity_mu}
\end{figure}

\noindent
This sensitivity check evaluates whether the inferred soil properties depend on the choice of the initial distributions, with $\mu$ taken as the representative parameter. Three runs are performed on synthetic data, with the initial mean of $\mu$ set to $0.3$, $0.58$, and $1.0$ and all other settings unchanged. As shown in Fig.~\blueeqref{sensitivity_mu}, the observations drive the inference in all three runs, where the estimates follow the true value along the drive and their $95\%$ intervals overlap. This demonstrates the robustness of the inference to the initial distributions.

\subsection{Effect of the Dual-Layer Likelihood}
\label{single_vs_dual_layer}
\begin{figure}[!htbp]
    \centering
    \begin{subfigure}[t]{0.95\linewidth}
        \centering
        \includegraphics[width=\linewidth]{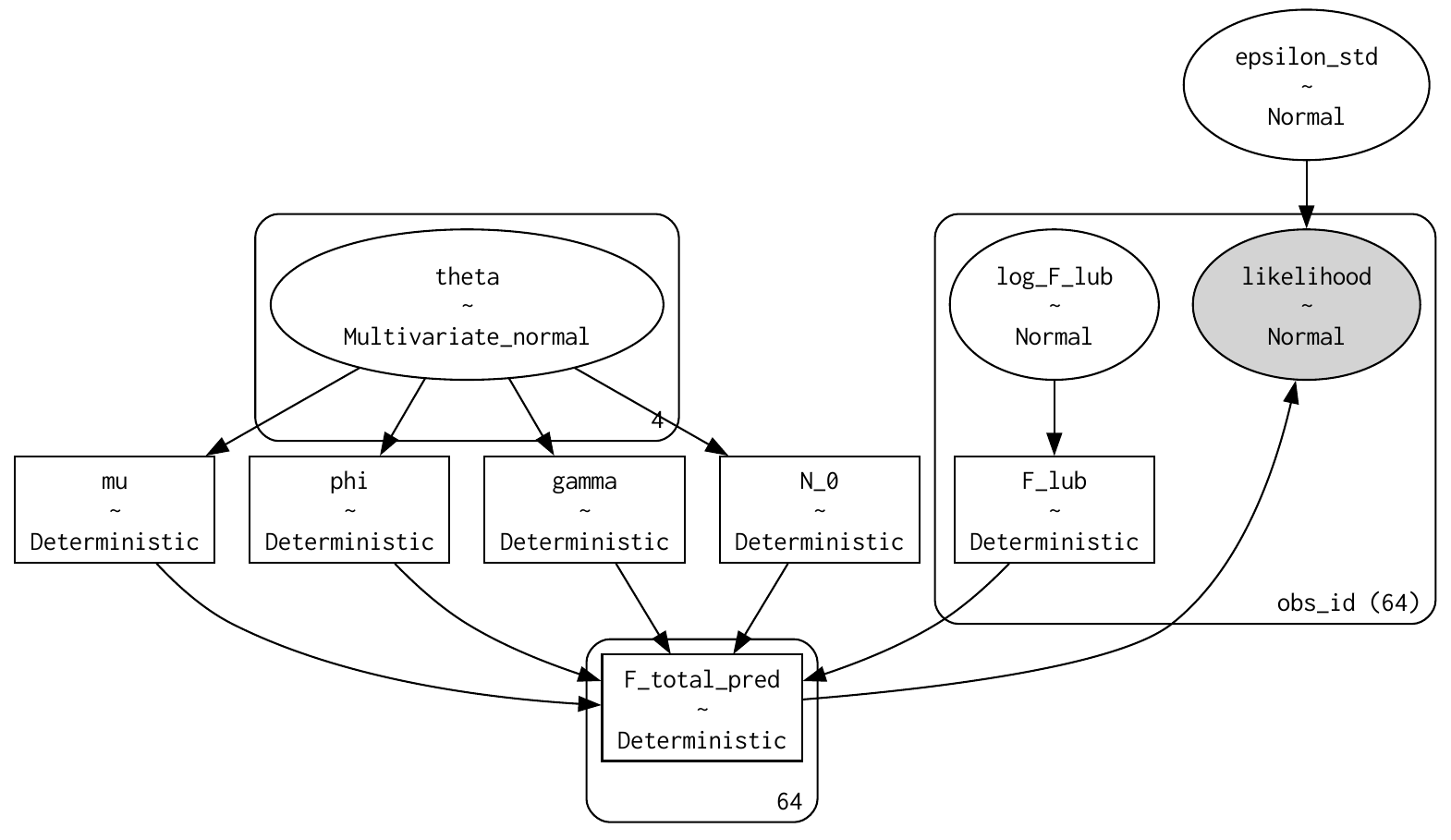}
        \phantomsubcaption
        \label{single_layer_graph}
        {\small \textrm{(a)}}
    \end{subfigure}

    \vspace{2em}
    
    \begin{subfigure}[t]{0.95\linewidth}
        \centering
        \includegraphics[width=\linewidth]{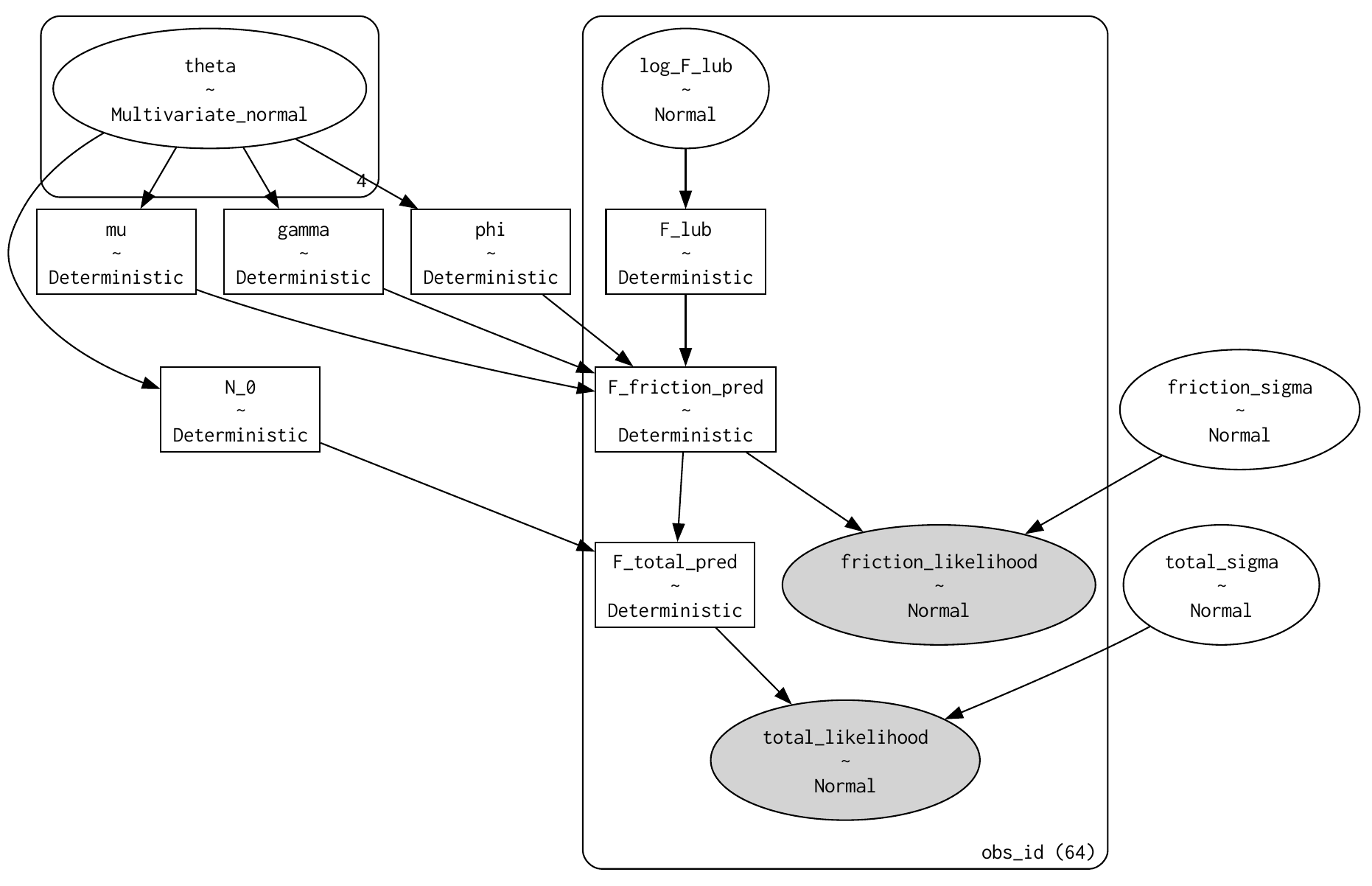}
        \phantomsubcaption
        \label{dual_layer_graph}
        {\small \textrm{(b)}}
    \end{subfigure}
    \caption{\normalsize \textrm{Graphical representation of the likelihood formulations: (a) single-layer; (b) dual-layer.}}
    \label{single_dual_layer_graphs}
\end{figure}

\noindent This ablation study compares the dual-layer likelihood with the single-layer likelihood on the Houser Way Tunnel project. The single-layer model follows the likelihood of our sequential inference framework \citeblue{peng2026sequential}, extended here with latent variable modeling of the lubrication force. It keeps only the total jacking force layer of Eq.~\blueeqref{15}, restated as:
\begin{equation}\label{total_force_layer_appendix}
P(\theta, F_{\text{lub}} \mid F_T) =
\frac{P(F_T \mid \theta, F_{\text{lub}}) \cdot P(\theta) \cdot P(F_{\text{lub}})}{P(F_T)}
\end{equation}
The dual-layer model adds the friction layer of Eq.~\blueeqref{14}, restated as:
\begin{equation}\label{friction_layer_appendix}
P(\psi, F_{\text{lub}} \mid F_{\text{friction}}') =
\frac{P(F_{\text{friction}}' \mid \psi, F_{\text{lub}}) \cdot P(\psi) \cdot P(F_{\text{lub}})}{P(F_{\text{friction}}')}
\end{equation}
where $\theta = [N_0,\ \phi,\ \mu,\ \gamma]$ is the vector of soil parameters, $\psi = \{\phi, \mu, \gamma\}$ is the subset governing frictional resistance, $F_T$ is the measured total jacking force, and $F_{\text{friction}}'$ is the observed frictional resistance. The two model structures are shown in Figs.~\blueeqref{single_layer_graph} and \blueeqref{dual_layer_graph}. The two models use the non-pooling strategy, the same data, the same initial distributions, and the same sampler configuration.

\begin{figure}[!htbp]
    \centering
    \begin{subfigure}[t]{0.78\linewidth}
        \centering
        \includegraphics[width=\linewidth]{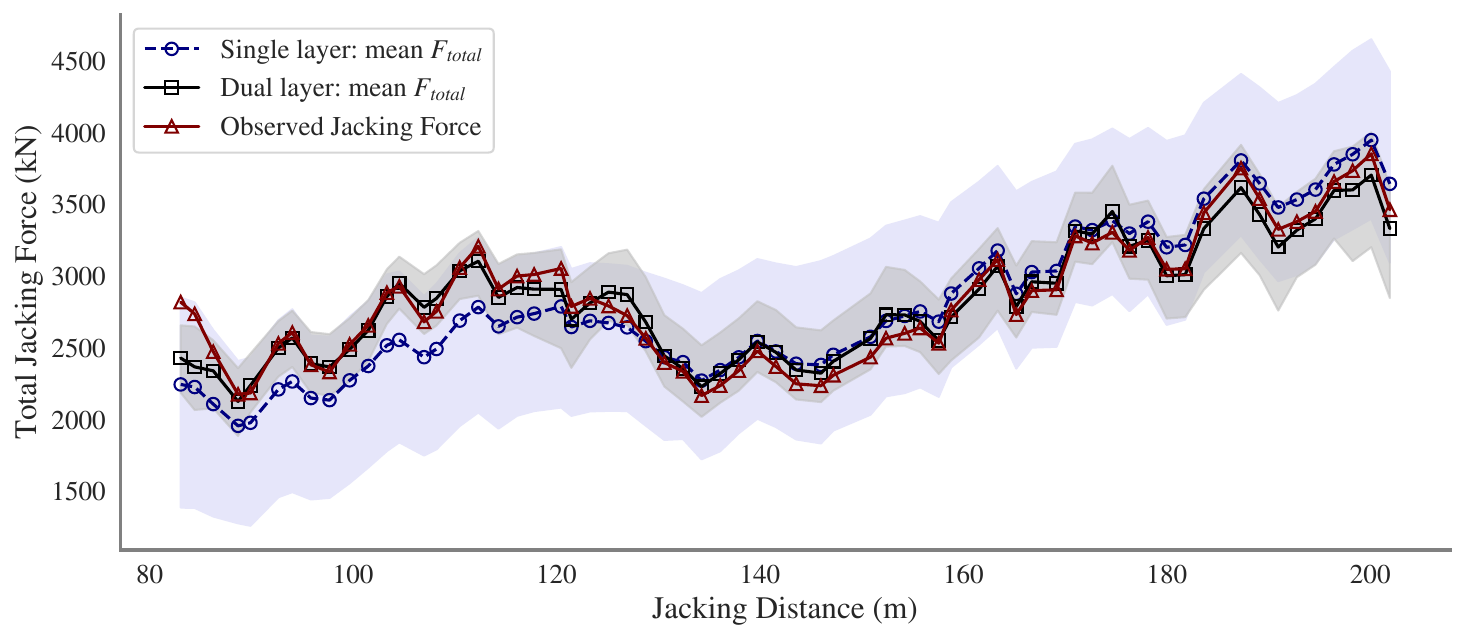}
        \phantomsubcaption
        \label{single_vs_dual_total}
        {\small \textrm{(a)}}
    \end{subfigure}

    \begin{subfigure}[t]{0.78\linewidth}
        \centering
        \includegraphics[width=\linewidth]{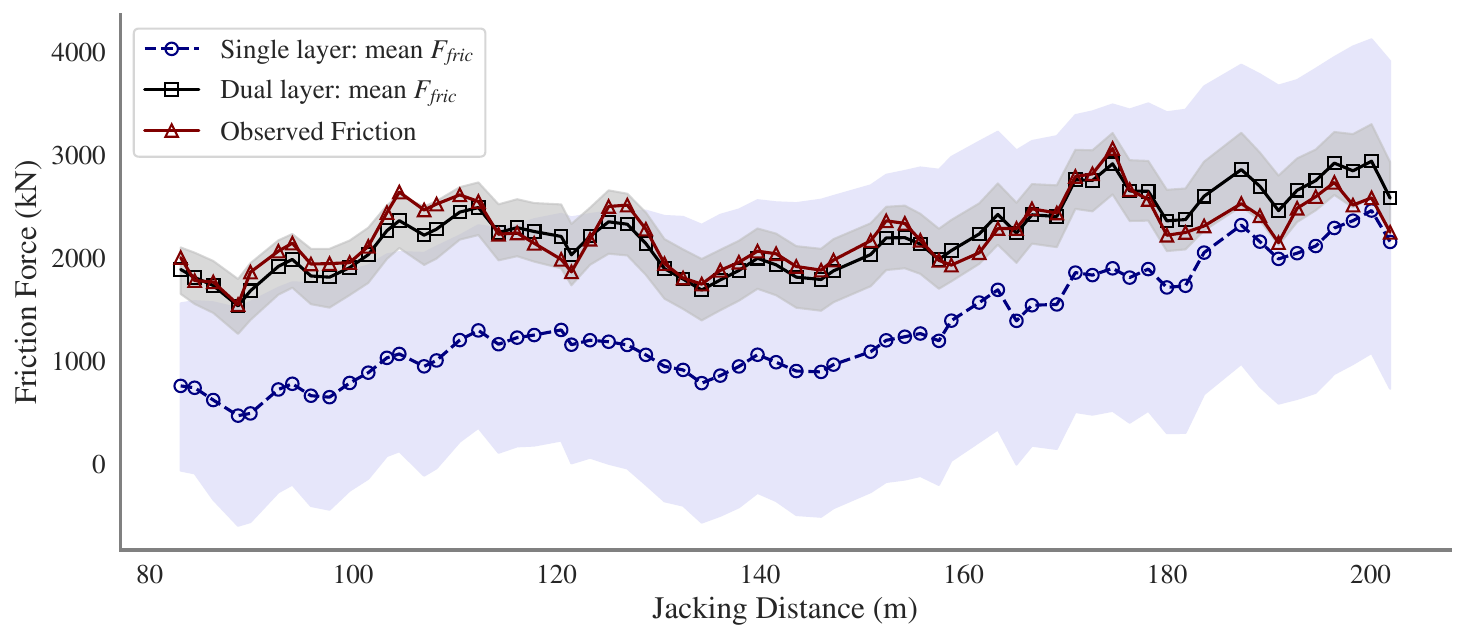}
        \phantomsubcaption
        \label{single_vs_dual_friction}
        {\small \textrm{(b)}}
    \end{subfigure}

    \begin{subfigure}[t]{0.78\linewidth}
        \centering
        \includegraphics[width=\linewidth]{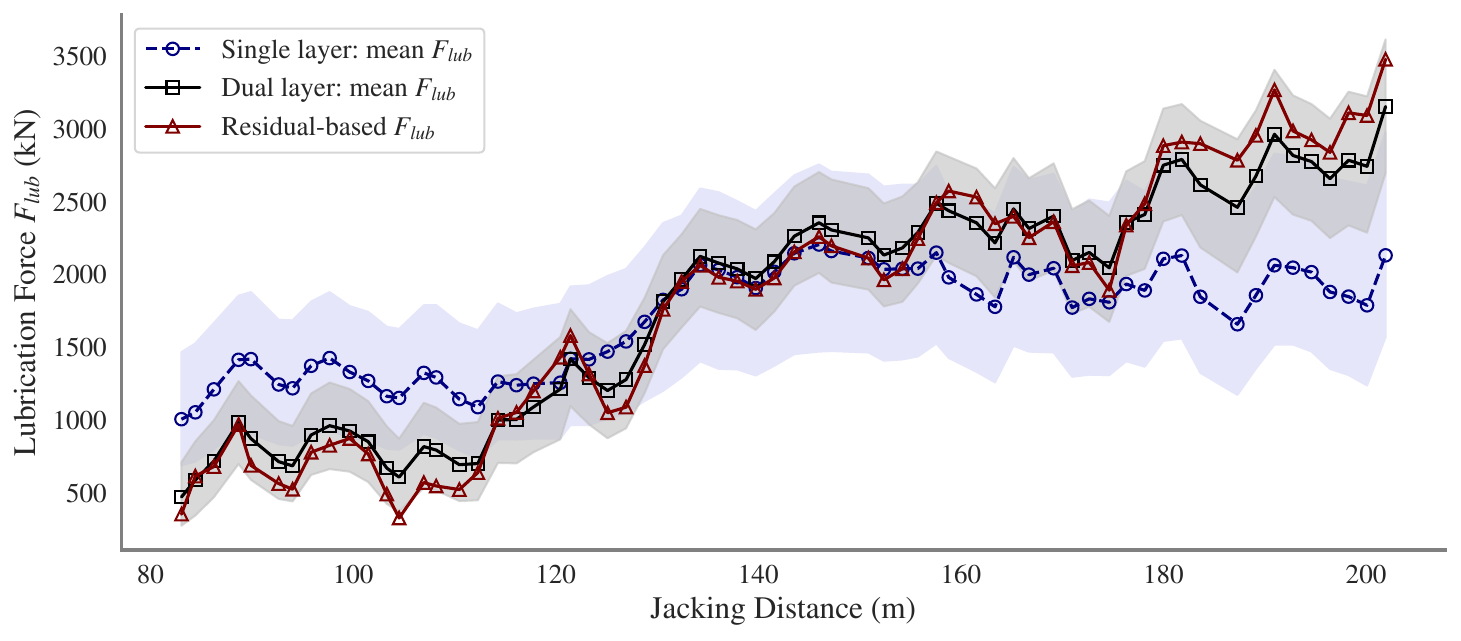}
        \phantomsubcaption
        \label{single_vs_dual_lub}
        {\small \textrm{(c)}}
    \end{subfigure}
    \caption{\normalsize \textrm{Estimated forces under the single-layer and dual-layer likelihoods for the Houser Way Tunnel project: (a) total jacking force; (b) friction force, which is not used as an observation in the single-layer model; (c) lubrication force, compared against the residual-based estimates.}}
    \label{single_vs_dual_forces}
\end{figure}

\begin{figure}[!htbp]
    \centering
    \includegraphics[width=0.98\textwidth]{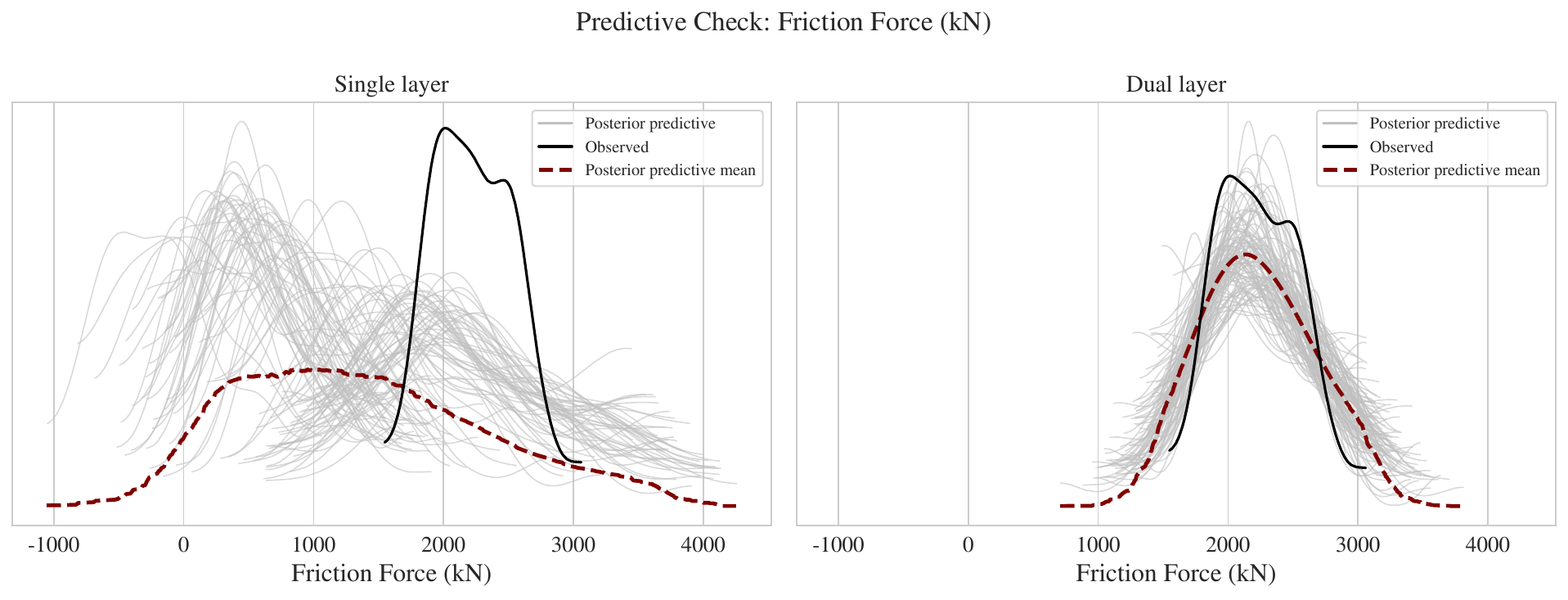}
    \caption{\normalsize \textrm{Predictive check of the friction force for the Houser Way Tunnel project under the single-layer (left) and dual-layer (right) likelihoods.}}
    \label{single_layer_ppc}
\end{figure}

Both models reconstruct the observed total jacking force, with an $R^2$ of $93.9\%$ for the dual-layer model and $76.0\%$ for the single-layer model (Fig.~\blueeqref{single_vs_dual_total}). The essential difference between the two models lies in the friction force and the lubrication force, whose separation is the central task of the inference in lubricated drives. Lubrication is applied at the pipe--soil interface, which directly affects the pipe--soil interaction and couples the two forces physically. With the total jacking force as the only observation, the single-layer model fails to capture the latent lubrication force and the friction force, as shown in Figs.~\blueeqref{single_vs_dual_friction} and \blueeqref{single_vs_dual_lub} and in the predictive check of Fig.~\blueeqref{single_layer_ppc}. The friction layer of the dual-layer likelihood constrains this coupling with the friction observations, and the dual-layer model follows both the observed friction force and the residual-based lubrication force. This comparison shows the non-uniqueness of the inverse problem in lubricated drives, where the total jacking force alone admits different combinations of friction and lubrication, and the friction layer reduces this non-uniqueness.

\clearpage
\subsection{Effect of the Pooling Strategy}
\label{pooling_comparison}
\noindent This ablation study compares the complete pooling strategy with the non-pooling and partial pooling strategies on the Houser Way Tunnel project. Under complete pooling, the lubrication force of Eq.~\blueeqref{9} is defined as:
\begin{equation}\label{complete_pooling_appendix}
F_{\text{lub}} = \beta X
\end{equation}
where $\beta$ is a single lubrication coefficient and $X$ is the jacking distance. The three strategies use the dual-layer likelihood, the same data, the same initial distributions, and the same sampler configuration.

\begin{figure}[!htbp]
    \centering
    \begin{subfigure}[t]{0.95\linewidth}
        \centering
        \includegraphics[width=\linewidth]{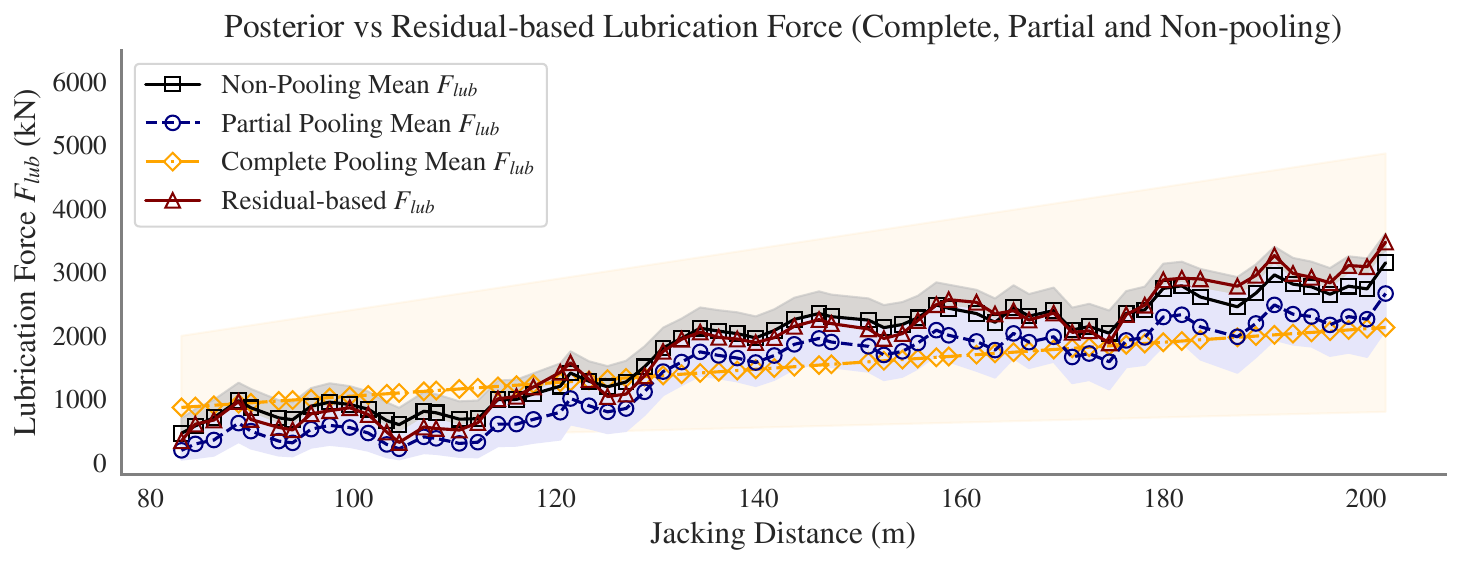}
        \phantomsubcaption
        \label{lubrication_three_pooling_lub}
        {\small \textrm{(a)}}
    \end{subfigure}

    \vspace{0.5 cm}

    \begin{subfigure}[t]{0.95\linewidth}
        \centering
        \includegraphics[width=\linewidth]{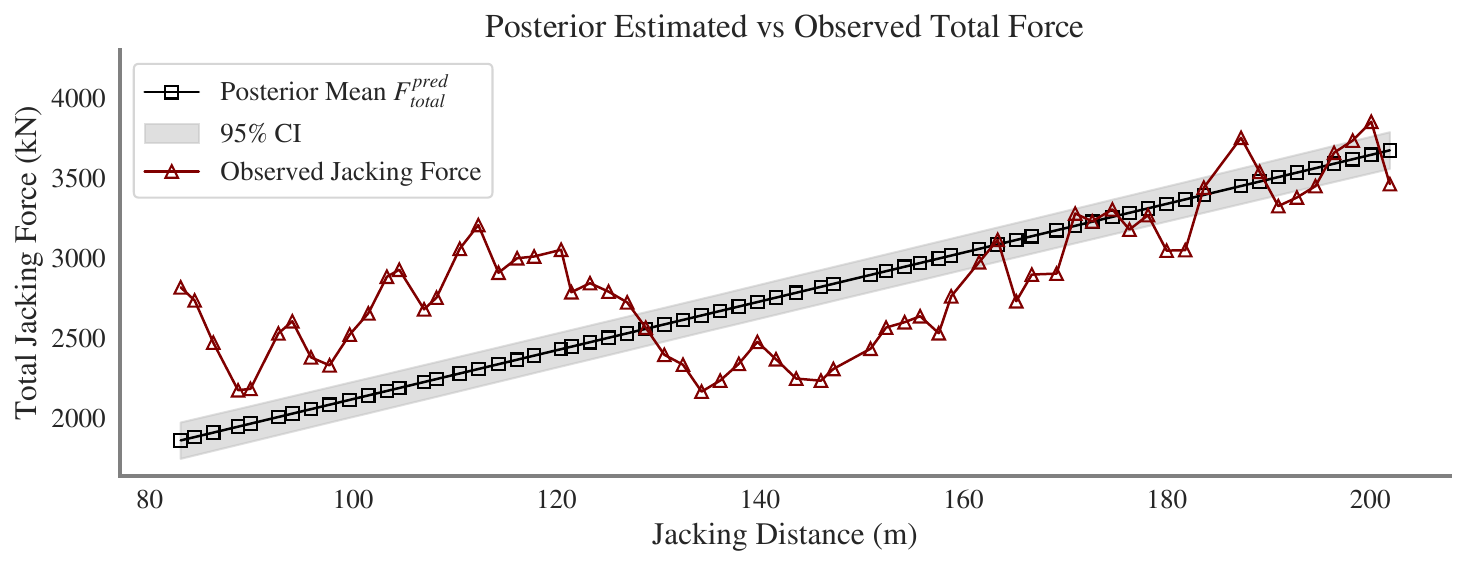}
        \phantomsubcaption
        \label{complete_pooling_total}
        {\small \textrm{(b)}}
    \end{subfigure}
    \caption{\normalsize \textrm{Complete pooling strategy for the Houser Way Tunnel project: (a) lubrication forces under the complete pooling, non-pooling, and partial pooling strategies, compared against the residual-based estimates; (b) estimated and observed total jacking force under the complete pooling strategy.}}
    \label{lubrication_three_pooling}
\end{figure}

As shown in Fig.~\blueeqref{lubrication_three_pooling_lub}, the complete pooling lubrication force is constrained to increase linearly with the jacking distance and fails to capture the variation of the lubrication effects, which the non-pooling and partial pooling strategies follow along the drive. The total jacking force inherits the same linear trend and loses the local variation of the observed jacking force (Fig.~\blueeqref{complete_pooling_total}). These results confirm the argument of Section~\blueeqref{latent} that the lubrication effects vary along the drive with the operator's control of the injection, the discrete injection ports, and the ground conditions that govern the spread of the lubricant, which a single global coefficient $\beta$ cannot capture. The complete pooling assumption is therefore inappropriate for modeling the lubrication force, and the non-pooling and partial pooling strategies are adopted in this study.

\clearpage
\section{Inferred Parameter Distributions}
\label{parameter_distributions}
\begin{figure}[!htbp]
    \centering
    \begin{subfigure}[t]{0.92\linewidth}
        \centering
        \includegraphics[width=\linewidth]{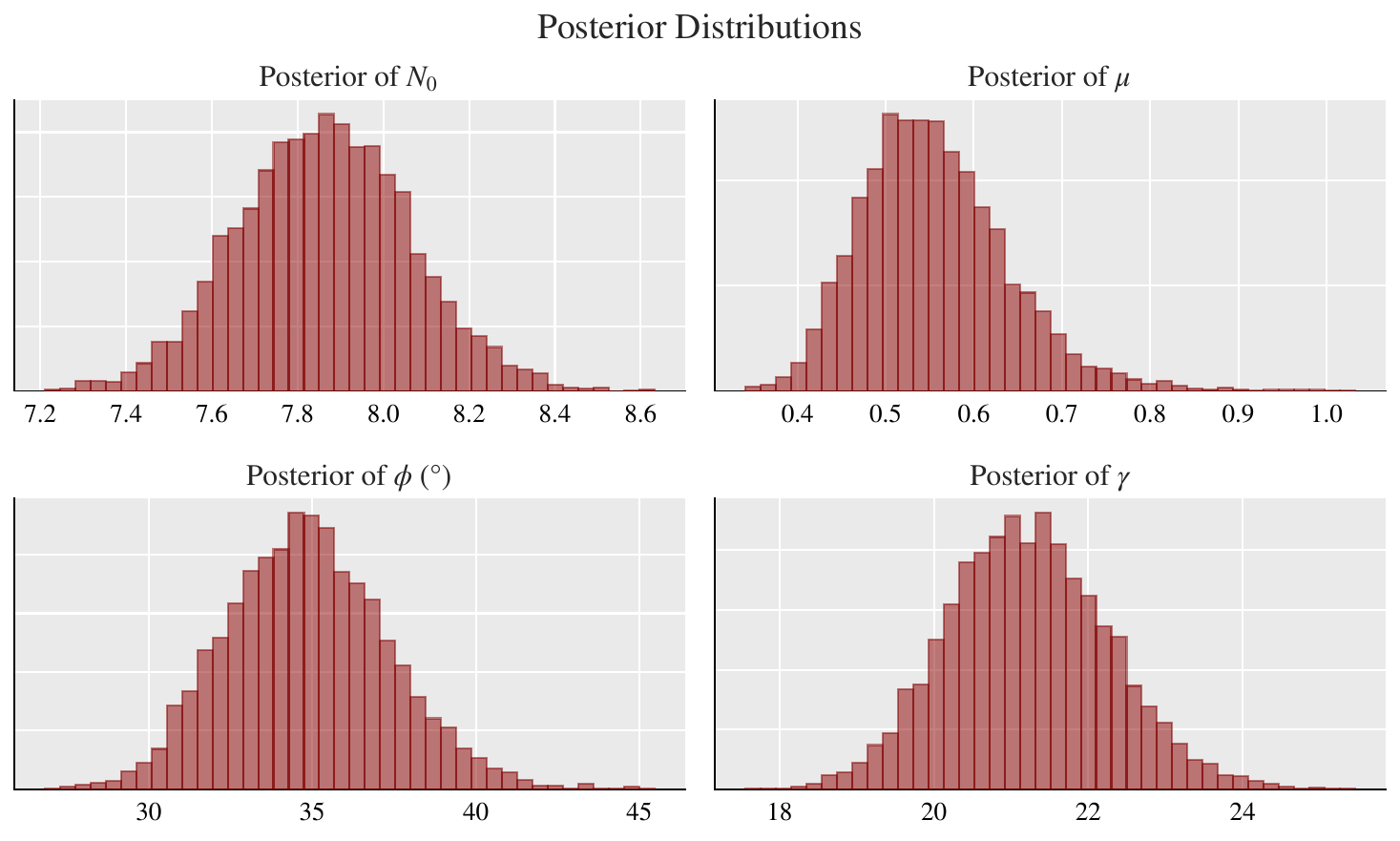}
        \phantomsubcaption
        \label{distribution_CV_nonpooling}
        {\small \textrm{(a)}}
    \end{subfigure}

    \vspace{0.5 cm}

    \begin{subfigure}[t]{0.92\linewidth}
        \centering
        \includegraphics[width=\linewidth]{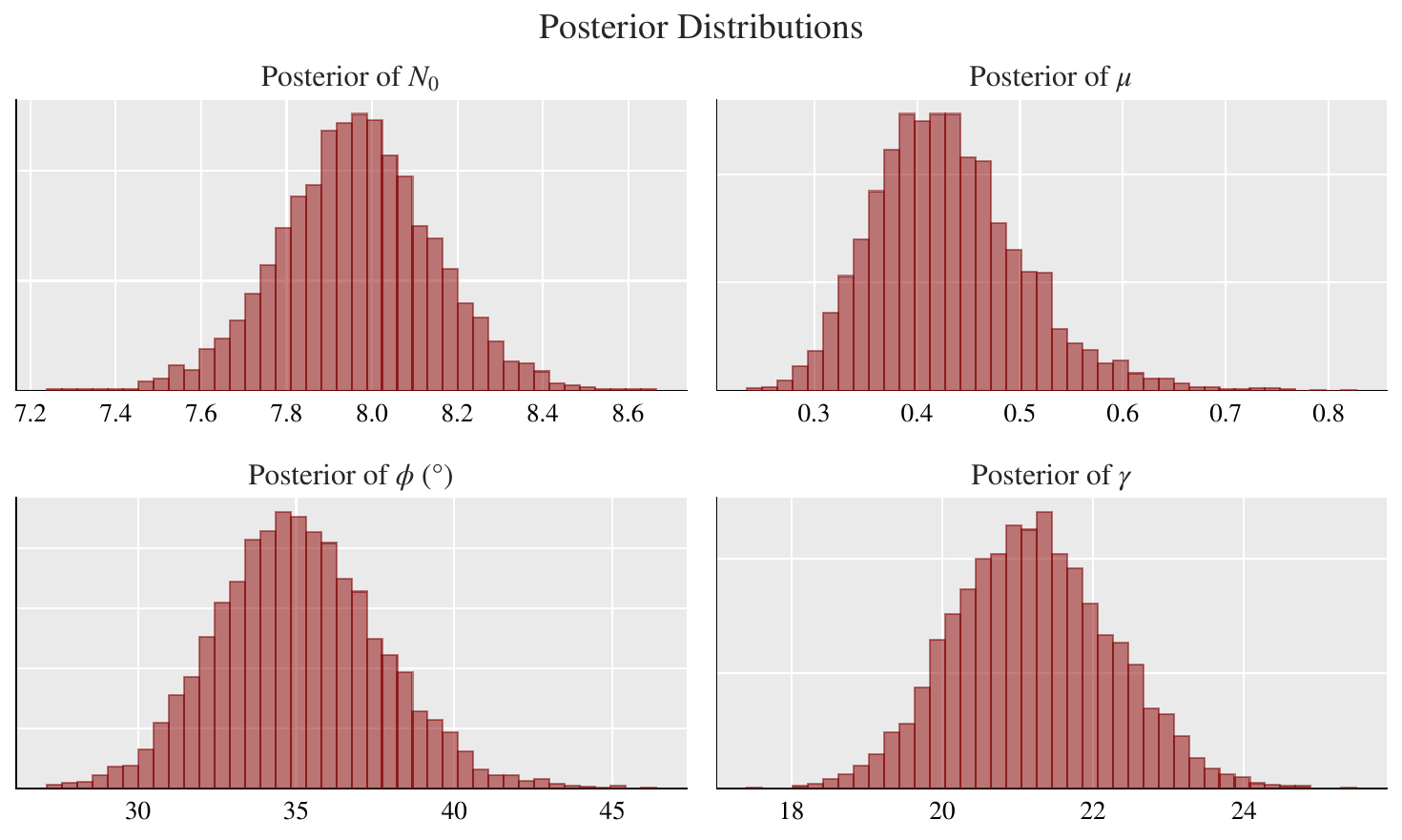}
        \phantomsubcaption
        \label{distribution_CV_partialpooling}
        {\small \textrm{(b)}}
    \end{subfigure}
    \caption{\normalsize \textrm{Inferred parameter distributions for the Clearview Snohomish River Crossing project: (a) non-pooling strategy; (b) partial pooling strategy.}}
    \label{distribution_CV}
\end{figure}

\begin{figure}[!htbp]
    \centering
    \begin{subfigure}[t]{0.92\linewidth}
        \centering
        \includegraphics[width=\linewidth]{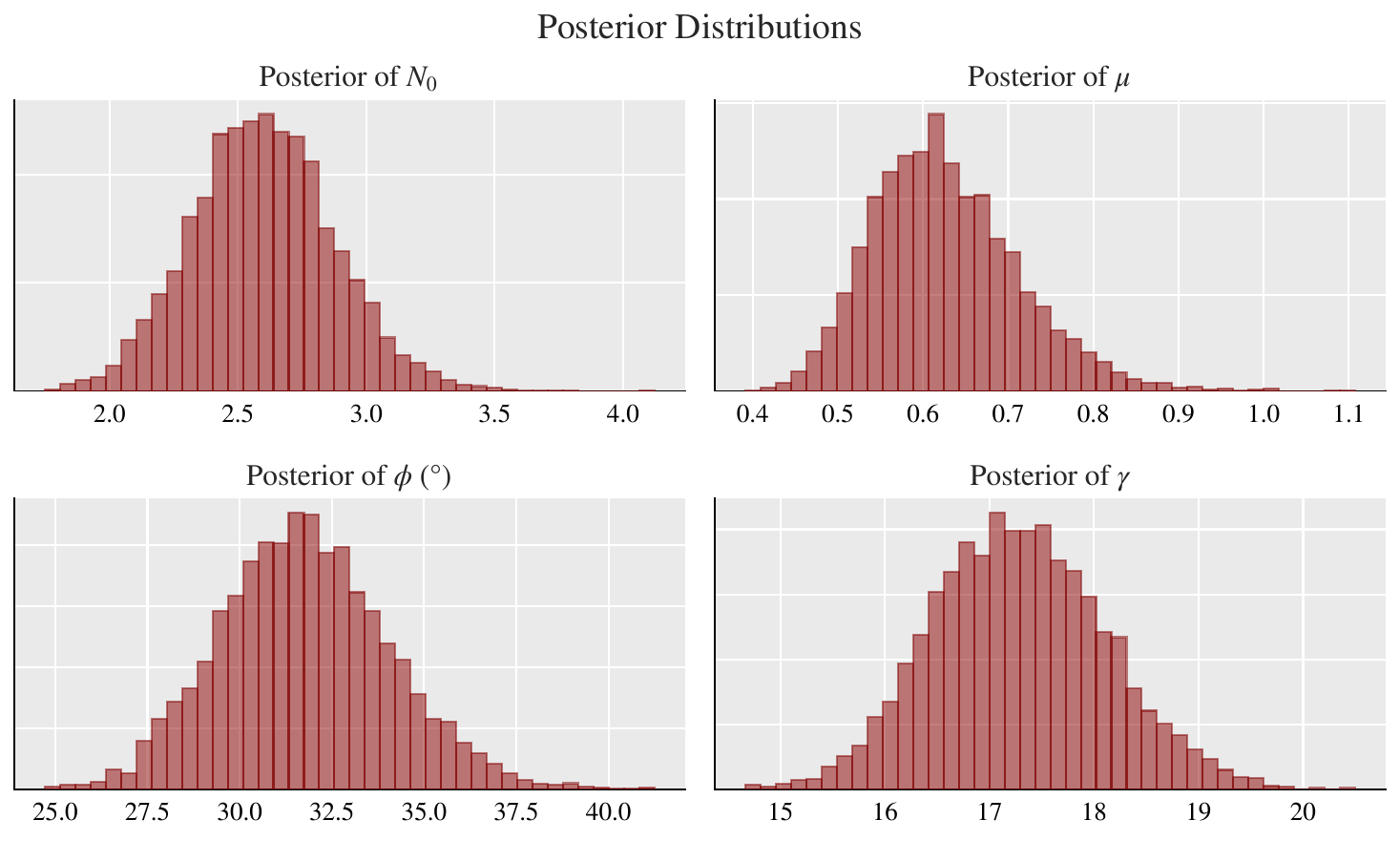}
        \phantomsubcaption
        \label{distribution_ESI_nonpooling}
        {\small \textrm{(a)}}
    \end{subfigure}

    \vspace{0.5cm}

    \begin{subfigure}[t]{0.92\linewidth}
        \centering
        \includegraphics[width=\linewidth]{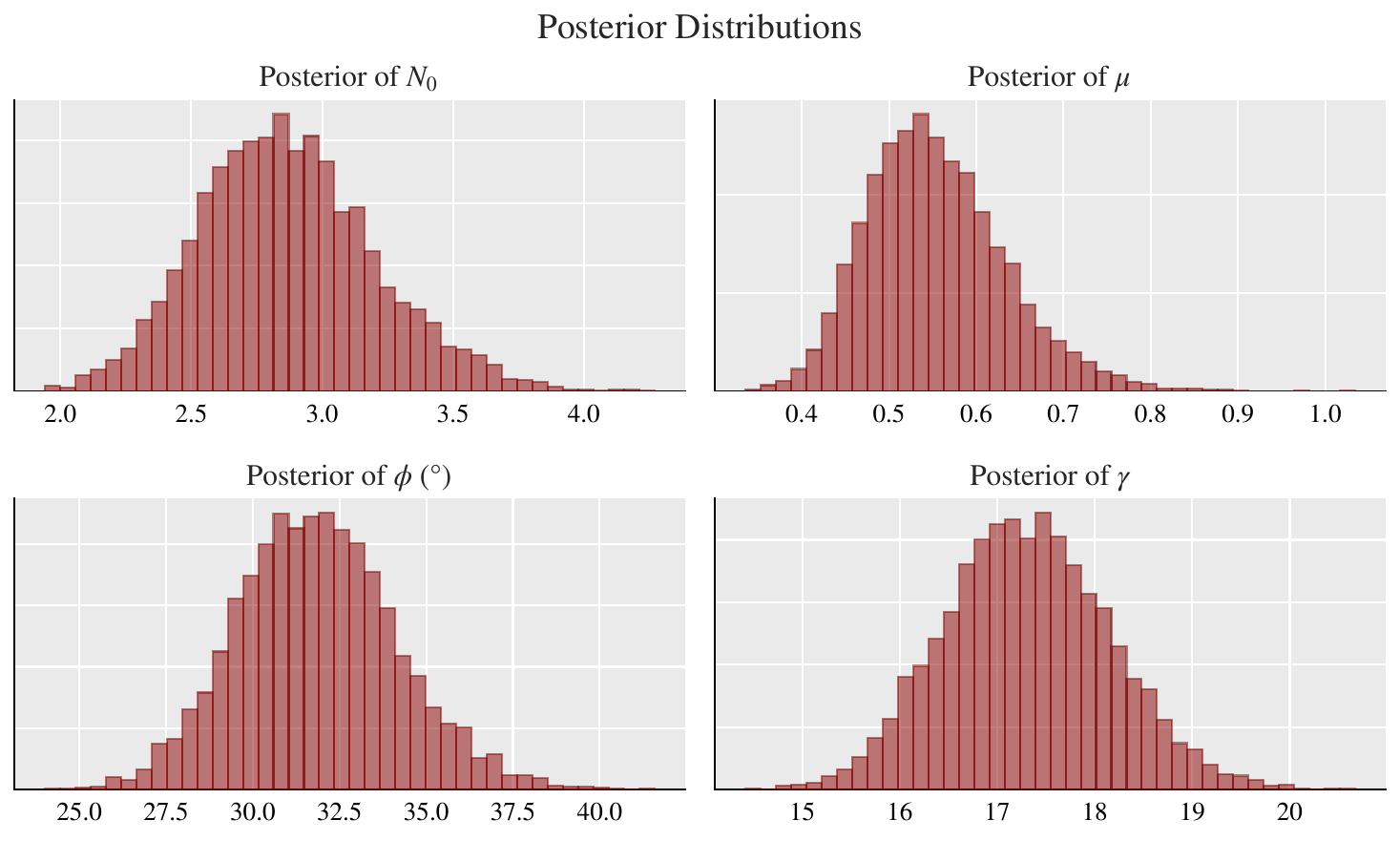}
        \phantomsubcaption
        \label{distribution_ESI_partialpooling}
        {\small \textrm{(b)}}
    \end{subfigure}
    \caption{\normalsize \textrm{Inferred parameter distributions for the Houser Way Tunnel project: (a) non-pooling strategy; (b) partial pooling strategy.}}
    \label{distribution_ESI}
\end{figure}

\noindent
\noindent
Figs.~\blueeqref{distribution_CV} and \blueeqref{distribution_ESI} show the distributions of the four inferred soil parameters at the end of each drive, for the Clearview Snohomish River Crossing and Houser Way Tunnel projects under the non-pooling and partial pooling strategies. These distributions complement the estimates reported in Table~\blueeqref{Table2} with the uncertainty of each parameter.

\clearpage
\twocolumn

\renewcommand{\bibfont}{\normalsize} 
\renewcommand\refname{\MakeUppercase{References}}
\clearpage
\printbibliography
\end{document}